\documentclass[11pt]{article}
\usepackage{xcolor}
\usepackage{graphicx}
\usepackage{amsfonts,amsmath,amssymb,amsthm,mathtools, mathrsfs, esint}
\usepackage{stmaryrd}
\usepackage{wasysym}
\usepackage{todonotes}
\usepackage{cancel}
\usepackage{comment}
\usepackage{accents}
\usepackage{braket}
\usepackage{tikz-cd}
\usepackage[all]{xy}
\usepackage{bclogo}
\usepackage{subcaption}
\usepackage{slashed}
\usepackage{authblk}
\usepackage{longtable}
\usepackage{hyperref}
\usepackage[
backend=biber,
style=alphabetic,
maxnames=10,
citestyle=ieee-alphabetic
]{biblatex}
 \usepackage{array}
 \usepackage{booktabs}
\numberwithin{equation}{section}
\usepackage[left=25mm,right=25mm, top=25mm, bottom=25mm]{geometry}
\newcommand{\defeq}{\doteq}
\newcommand{\re}{\mathbb{R}}
\newcommand{\co}{\mathbb{C}}
\newcommand{\integ}{\mathbb{Z}}

\newcommand{\curv}{\textnormal{curv}\,}
\newcommand{\cov}{\textnormal{cov}\,}
\newcommand{\charcl}{\textnormal{char}\,}
\newcommand{\supp}{\textnormal{supp}\,}
 
\newcommand{\man}{\mathcal{M}}
\newcommand{\subman}{\mathcal{X}}

\newcommand{\di}{\mathrm{d}}
\newcommand{\unit}{\mathrm{U}(1)}
\newcommand{\codi}{\delta}
\newcommand{\interior}[1]{{#1}^{\circ}}

\newcommand{\tr}{\mathsf t}

\newcommand{\HH}{\mathcal H}
\newcommand{\VV}{\mathcal V}
\newcommand{\hodge}[1]{\ast_{\scriptscriptstyle #1}}

\newcommand{\submant}{{\widetilde{\mathcal{X}}}}
\newcommand\dottedcircle{\tikz \draw [line cap=round, line width=0.15ex, dash pattern=on 0pt off 2pt] (0,0) circle [radius=0.75ex]; \,}

\newcommand{\ie}{\textit{i.e. }}
\newcommand{\cf}{\textit{cf. }}
\newcommand{\eg}{\textit{e.g. }}

\newcommand{\nor}[1]{\mathsf{n}_{#1}}

\newcommand{\Ocal}{\mathcal{O}}
\newcommand{\fA}{\mathfrak{A}}

\DeclareMathOperator{\ima}{Im}

\DeclareMathOperator{\glue}{\textnormal{\descnode}}

\renewcommand{\Im}{\operatorname{Im}}
\renewcommand{\ker}{\operatorname{Ker}}
\renewcommand{\hom}{\operatorname{Hom}}

\makeatletter
\newcommand{\dalembertian}{\mathop{\mathpalette\dalembertian@\relax}}
\newcommand{\dalembertian@}[2]{%
  \begingroup
  \sbox\z@{$\m@th#1\square$}%
  \dimen0=\fontdimen8
    \ifx#1\displaystyle\textfont\else
    \ifx#1\textstyle\textfont\else
    \ifx#1\scriptstyle\scriptfont\else
    \scriptscriptfont\fi\fi\fi3
  \makebox[\wd\z@]{%
    \hbox to \ht\z@{%
      \vrule width \dimen0
      \kern-\dimen0
      \vbox to \ht\z@{
        \hrule height \dimen0 width \ht\z@
        \vss
        \hrule height 2\dimen0
      }%
      \kern-2.5\dimen0
      \vrule width 2.5\dimen0
    }%
  }%
  \endgroup
}
\makeatother

\theoremstyle{plain}
\newtheorem{theorem}{Theorem}[section]
\newtheorem{lemma}[theorem]{Lemma}
\newtheorem{corollary}[theorem]{Corollary}
\newtheorem{proposition}[theorem]{Proposition}

\theoremstyle{definition}
\newtheorem{definition}[theorem]{Definition}

\newtheorem{example}[theorem]{Example}
\newtheorem{remark}[theorem]{Remark}

\theoremstyle{remark}

 \title{Electromagnetism with timelike boundaries: edge modes and gluing via differential cohomology}
\author[1,2]{Daan W.\ Janssen}
\author[3]{Filippo Nava}
\author[3]{Kasia Rejzner}

\affil[1]{Department of Mathematics and Data Science,
  Vrije Universiteit Brussel,
  Pleinlaan 2, 1050 Brussels, Belgium\\
 \href{mailto:science@daanwjanssen.nl}{science@daanwjanssen.nl}
}
\affil[2]{Research Foundation Flanders (FWO), Leuvenseweg 38, 1000 Brussels, Belgium.
}

\affil[3]{Department of Mathematics, University of York,\\
 Deramore Ln, York YO10 5GH, United Kingdom\\
 \href{mailto:filippo.nava@york.ac.uk}{filippo.nava@york.ac.uk}
\href{mailto:kasia.rejzner@york.ac.uk}{kasia.rejzner@york.ac.uk}
}

\date{\today}

\begin{document}
\maketitle
\begin{abstract}
We study electromagnetism and higher $\unit$ gauge theories on spacetimes with timelike boundary, focusing on the problem of cutting and gluing of configurations and observables, using a formulation where the edge modes naturally occur on the boundary.
   We describe gauge equivalence classes of fields by relative Cheeger-Simons differential characters, \ie principal $\unit$-bundles with connection together with a trivialisation over a gluing interface. 
 On our field configurations, we impose Robin-type dynamical boundary condition (rDEM) interpolating between perfectly magnetic and electric conducting boundary conditions and quantise the resulting theory. Among the symmetries of the action, we identify an important class (which we call \emph{flat symmetries}), generalizing electric higher-form symmetries. Flat observables are central and give superselection sectors labelled by relative magnetic fluxes.
We prove an off-shell gluing theorem, both classically and in algebraic quantum field theory setting. Finally, thickening the interface gives an action of Stueckelberg type, which is a limiting case of scalar electrodynamics. At a technical level, we further develop the theory of relative differential characters.

\end{abstract}
\tableofcontents
\section{Introduction}
\label{sec:intro}
This paper presents a new perspective on constructing algebras of observables for electromagnetism associated to spacetimes (or spacetime regions) with boundary and on gluing such structures together, at the level of field configurations and of the generators of these algebras. It fits into a more general programme of going beyond locality in the algebraic approach to quantum field theory (QFT).
	
Locality is at the foundations of algebraic quantum field theory (AQFT, also known as \emph{local quantum physics}), as formulated by Araki, Haag and Kastler \cite{Araki:1963klf, Haag:1963dh, Haag:1996hvx}. There are different aspects of locality and different meanings of this word. One is just the fact that one assigns algebras of observables ($C^*$ or von Neumann algebras in the original formulation) to bounded regions of Minkowski spacetime. All physics should be determined by how these algebras fit together, \ie by a \emph{local-to-global property}. In the original framework of AQFT, this is achieved through the \emph{isotony axiom}, which means that if $\Ocal_1\subset \Ocal_2$, then there is an inclusion of the corresponding operator algebras $\fA(\Ocal_1)\subset \fA(\Ocal_2)$. Going beyond Minkowski spacetime \cite{Dimock:1980zds, Brunetti:2001dx, Fewster:2011pe, Fewster:2015kua} and beyond topologically trivial regions, one might have to weaken this axiom \cite{Dappiaggi_2012, Sanders:2012sf, Benini:2013tra, Benini_2014, Fewster_2015, Becker_2017}. This is not seen for scalar fields, but becomes apparent in gauge theories, as already observed in \cite{Fredenhagen:1982xv}. The reason is topological. Aharonov-Bohm configurations, \ie flat connections with non-trivial holonomy, classified by $H^1(\man;\unit)$, and magnetic monopole sectors, classified by $H^2(\man;\integ)$, are invisible to topologically trivial subregions \cite{Aharonov1959, Dappiaggi_2020}. In abelian gauge theory, the global field configurations and observables can be recovered from those on contractible regions by means of homotopy colimits \cite{Benini:2015hta}, one of the motivations for homotopical refinements of algebraic QFT \cite{Benini:2019uge, Benini:2019hoc}.

One could look for alternative local-to-global properties. For example, in the functorial approach of Atiyah and Segal \cite{Atiyah:1989vu, Segal:2002ei}, it takes the form of a gluing law: the theory on a manifold obtained by gluing two manifolds along a common boundary component is determined by the theories on the two pieces. Imposing the same requirement in all codimensions leads to extended field theories, in which corners, \ie boundaries of boundaries, carry data of their own \cite{Lurie:2009keu}. Similar gluing principles underlie factorisation algebras \cite{CostelloGwilliam2017} and the BV-BFV formalism, in which a gauge theory in the bulk is coupled to a BFV theory on the boundary and, further, to data on the corners \cite{classbv-bfv, Cattaneo:2015vsa, Iraso:2018mwa, Cattaneo_2023}.

Coming back to the question of locality, the need for observables that are not localised in bounded regions becomes apparent already in QED, where charges are at best string-localised \cite{Buchholz:1981fj, Mund:2019nap, Mund:2021zhx}. Physically, an electron is \emph{dressed} with a cloud of photons with arbitrary low energies (soft modes). This fact is related to the \emph{infrared problem} \cite{Bloch:1937pw, Frohlich:1978bf, Buchholz:1982ea, Buchholz:1986uj}. One way to approach this is to include in the discussion the asymptotic degrees of freedom that carry the infrared tails of (necessarily) non-local observables of the theory \cite{Ashtekar:1987tt, Herdegen:1995vd, Herdegen:2007pd, He:2014cra, bv-bfv-asymptotic, Prabhu:2022zcr}. Infinity is described through a compactification and plays the role of a boundary. A simpler variant is to consider QED in a finite region with boundary, as for example in \cite{Donnelly_edgemodes, Ball_2024, semiloc-aqft, fewster2026edgemodeshadamardstates}.

Such boundaries can be \emph{fictitious}. They appear when spacetime is cut into subregions, in order to define subsystems and their entanglement, or quasi-local charges, and one then expects to recover the theory on the whole spacetime by gluing the theories on the pieces. In the covariant phase space formalism the Noether charges of gauge symmetries reduce on-shell to corner integrals, and the symplectic structure is fixed only up to corner terms, which have to be determined by the boundary conditions \cite{Regge:1974zd, Iyer:1994ys, Harlow_2020}. These observations underlie the \emph{corner proposal}, which regards the algebra of corner symmetries as a basic structure of gauge theory and gravity \cite{Donnelly_edgemodes, Freidel:2020xyx, Ciambelli:2021vnn, Ciambelli:2022vot}.

Some boundaries could also be \emph{physical}. They model conductors, mirrors and other material interfaces, as in the Casimir effect, or they are asymptotic regions, such as the conformal boundary of anti-de Sitter spacetime or null infinity of an asymptotically flat spacetime. A QFT on such a spacetime requires boundary conditions compatible with the hyperbolic character of the field equations. On globally hyperbolic spacetimes with timelike boundary \cite{AkHau2020}, the resulting theories have been studied in the algebraic framework both in a model-independent way \cite{Benini:2017dfw} and for specific models, among them the Maxwell field \cite{Rubens_2020}, and recent work has constructed Hadamard states in this setting for Dirac and scalar fields  \cite{Drago_2022,Contini2026, Costeri2026} and various asymptotic boundary analogues \cite{Wrochna_2017,Dappiaggi_2021}. Corners appear in both situations: as the intersection of a Cauchy surface with a timelike boundary, as the boundary of a spatial subregion, or as a cut of null infinity.

To solve the cutting and gluing problem for gauge theories, Donnelly and Freidel \cite{Donnelly_edgemodes} proposed to enlarge the phase space of a region with boundary by degrees of freedom living on the boundary, the \emph{edge modes}. For electromagnetism, the edge mode is a $\unit$-valued field on the boundary which can be interpreted as a trivialisation of the principal bundle there. Gauge transformations act on the edge modes, so that boundary values of the gauge potential, dressed by the edge modes, are gauge invariant, and the phase spaces of complementary regions can be glued by matching the electric fluxes across the interface. Boundary degrees of freedom of this kind have a long history, for instance in gravity and black hole physics \cite{Balachandran:1994up}, and edge modes now appear in several complementary contexts. They account for the contact term in the entanglement entropy of gauge fields \cite{Donnelly:2014fua, Donnelly:2015hxa, Ball_2024}. They are obtained from a homological treatment of linear Yang-Mills and Chern-Simons theories on manifolds with boundary \cite{homolog-edgemodes}, which reproduces the extended phase spaces of \cite{Donnelly_edgemodes, Geiller:2017xad}. In gravity they carry the corner charges and the corner symmetry algebra \cite{Freidel:2020xyx, Ciambelli:2021vnn}. In Hamiltonian gauge theory with corners, symplectic reduction yields a Poisson manifold whose symplectic leaves, the \emph{flux superselection sectors}, are labelled by the electric flux \cite{Riello_2024}; the relation between these sectors and edge modes is analysed in \cite{Riello:2020zbk}. Whether edge modes must be added as independent degrees of freedom has been debated: for topologically trivial regions, Gomes and Riello showed that the degrees of freedom which appear upon gluing are determined by gauge-invariant bulk data \cite{quasiloc-dof}, see also \cite{riello2021edgemodesedgemodes}, so that the obstruction is topological. Edge modes may also enter in boundary conditions for gauge theories. Ball, Law and Wong \cite{Ball_2024} identified local boundary conditions, the \emph{dynamical edge mode} boundary conditions, for which the edge modes are the Goldstone bosons of gauge transformations supported on the boundary, with the normal electric field as conjugate momentum. There are also boundary conditions that dynamically couple edge modes to bulk fields, see e.g.~\cite{homolog-edgemodes,Carrozza_2022,Araujo_Regado_2025}.

Finally, edge modes can also be interpreted as quantum reference frames (QRFs) \cite{Aharonov:1984zz, Bartlett:2006tzx, Loveridge:2017pcv, Giacomini:2017zju, Vanrietvelde:2018pgb, delaHamette:2020dyi,Janssen:2025uzf}. In this picture, superselection rules \cite{Wick:1952nb} express the absence of a reference frame relative to which the corresponding global gauge phase can be defined \cite{Aharonov:1967zza, Kitaev:2003zj, Bartlett:2006tzx}, and dressed observables in gauge theory \cite{Dirac:1955uv, Gomes:2018dxs} are relational observables, with the dressing field playing the role of the frame. Carrozza and H\"ohn made explicit that edge modes are dynamical reference frames for the gauge symmetry at the boundary \cite{Carrozza_2022}, see \cite{Carrozza:2022xut} for gravity, and QRFs have been incorporated into algebraic QFT including its associated local measurement theory \cite{Fewster:2024pur}. For quantum electromagnetism, \cite{semiloc-aqft,fewster2026edgemodeshadamardstates} consider a particular class of spacetimes with boundaries: Cauchy lenses and diamonds. Observables and edge modes are explicitly constructed, the relation to QRFs is shown and a prescription for constructing Hadamard states is presented.

At asymptotic boundaries, the role of edge modes is played by the \emph{soft modes} of massless gauge fields. Weinberg's soft photon theorem \cite{Weinberg:1965nx} is the Ward identity of an infinite-dimensional group of \emph{large gauge transformations}, which do not vanish at null infinity \cite{He:2014cra, Kapec:2015ena, Campiglia:2015qka}, and soft theorems, large gauge symmetries and the electromagnetic memory effect \cite{Bieri:2013hqa, Pasterski:2015zua} form the \emph{infrared triangle} \cite{strominger2018lecturesinfraredstructuregravity}. The associated soft charges are asymptotic electric fluxes which label superselection sectors \cite{Buchholz:1982ea}; taking these sectors into account leads to dressed asymptotic states and to infrared-finite scattering \cite{Kulish:1970ut, Kapec:2017tkm, Prabhu:2022zcr}.

Edge modes at finite distance and soft modes at infinity share a common structure: in both cases the electric flux through the boundary labels superselection sectors, and boundary degrees of freedom are needed to describe charged, gauge-invariant observables in a local way. For null boundaries, Riello and Schiavina showed that soft symmetries are the residual gauge action left after the reduction of the Gauss constraint, that the associated momentum map is the electromagnetic memory, and that the superselection sectors are labelled by the electric flux through the boundary \cite{Riello:2023ptb}. In Maxwell theory, Araujo-Regado, H\"ohn, Sartini and Tomova related asymptotic charges to their finite-distance counterparts without taking a limit \cite{Araujo_Regado_2025}. They identify edge modes as dynamical $\unit$ reference frames; the frames that extend to infinity, called \emph{soft edges}, realise the algebra of corner charges.

In this paper we study the \emph{cutting and gluing problem} for electromagnetism, and more generally for higher $\unit$ gauge theories extending $k-1$-form electromagnetism, on globally hyperbolic spacetimes with timelike boundary and corners, in a formulation that keeps track of the topology of the spacetime and of the gluing interface. The problem can be stated in the algebraic approach. Let $(\man,g)$ be a Lorentzian manifold with boundary and $\mathfrak{A}(\man)$ the algebra of electromagnetic observables on $\man$. Let $\subman\subset\man$ be a timelike hypersurface along which $\man$ splits into two subregions, $\man=\man_1\cup_\subman\man_2$. Locality suggests that $\mathfrak{A}(\man)$ should be reconstructed from $\mathfrak{A}(\man_1)$ and $\mathfrak{A}(\man_2)$, which we write as $\mathfrak{A}(\man)=\mathfrak{A}(\man_1)\glue\mathfrak{A}(\man_2)$, and similarly for the spaces of field configurations. As discussed above, for gauge theories a natural way to achieve this is to equip the regions $\man_j$ with edge modes at $\subman$, and whether gluing is possible depends on the topology of $\man$ and of $\subman$.

Most treatments of edge modes describe the electromagnetic field by a gauge potential, \ie a connection 1-form on a trivial principal $\unit$-bundle. This excludes the magnetic monopole sectors classified by $H^2(\man;\integ)$, and it requires a separate quotient by the gauge transformations not connected to the identity. Following \cite{Becker_2017}, we instead describe gauge equivalence classes of field configurations by their holonomies, \ie by Cheeger-Simons differential characters $h\in\widehat{H}^2(\man;\integ)$ \cite{Cheeger1985-gj, Bar-book}, which classify principal $\unit$-bundles with connection up to isomorphism. The holonomy formulation of gauge theory goes back to Mandelstam \cite{Mandelstam1962}. It contains no gauge redundancy, and it extends to $(k-1)$-form gauge theories, whose configurations are differential characters of degree $k$ \cite{Freed_2007, szabo2012quantizationhigherabeliangauge, moore2025tasilecturestopologicalfield}. The key ingredient of this paper is the group of \emph{relative} differential characters $\widehat{H}^2(\man,\subman;\integ)$ \cite{diffchar-bar}, which assign holonomies to closed loops and to lines with endpoints on $\subman$. Relative differential characters correspond to principal $\unit$-bundles with connection together with a trivialisation of the connection over $\subman$ (Remark~\ref{rmk:phys-role-rel-diffchar}). They therefore contain edge modes, as the data of this trivialisation, for every bundle that is trivialisable over $\subman$, topologically non-trivial ones included, and in arbitrary degree. In this formulation edge modes are not added by hand: they are part of the geometric data of a gauge field on a region whose boundary is a gluing interface.

Our main results are the following.
\begin{itemize}
    \item \emph{Field configurations and transformations} (Sections~\ref{sec:topology} and~\ref{sec:gauge-transf}). We describe fields by relative differential characters $\mathfrak{C}(\man,\subman)\defeq\widehat{H}^k(\man,\subman;\integ)$, with the Fr\'echet-Lie group structure of \cite{Becker_2017}. This separates gauge, boundary and flat transformations. Gauge transformations, including those not connected to the identity, act trivially. \emph{Boundary transformations} change the edge modes and are sometimes called large gauge transformations or frame reorientations in the QRF literature. In general these are meta-symmetries \cite{Carrozza_2022}; they map between configurations spaces subject to different boundary conditions.
    \emph{Flat transformations}, parametrised by $H^{k-1}(\man,\subman;\unit)$, are global symmetries of the action.
    \item \emph{Dynamics and charges} (Sections~\ref{sec:action} and~\ref{sec:sympl-struct}). The action \eqref{eq:def-action} includes an edge mode term with coupling $c_\partial$. It gives Robin-type \emph{relative dynamical edge mode} (rDEM) boundary conditions, extending \cite{Donnelly_edgemodes, homolog-edgemodes} to non-trivial bundles and arbitrary degree. These relate the edge modes to the boundary normal of the field strength
    and interpolate between perfectly magnetic ($c_\partial=0$) and perfectly electric ($c_\partial\to\infty$) conducting boundary conditions. The covariant phase space construction gives a presymplectic structure with a contribution from the corner where $\subman$ meets a Cauchy surface. Flat symmetries have Noether charges labelled by $H^{k-1}(\man,\subman;\re)$. For compact Cauchy surfaces, Lefschetz duality identifies these with relative electric higher-form charges \cite{Gaiotto_2015, McGreevy_2023, Iqbal:2025dsh}, supported partly in the bulk and partly on $\subman$. Their magnetic counterparts are integer valued.
    \item \emph{Gluing field configurations} (Section~\ref{sec:gluingfield}). If $k\geq2$ and $H^k(\subman;\integ)=0$, every configuration on $\man$ is obtained by gluing compatible relative configurations on $\man_1$ and $\man_2$ (Theorem~\ref{theo:gluing-fieldconfig}). In electromagnetism, this sufficient condition says that every principal $\unit$-bundle over the interface is trivial. It still allows magnetic monopole sectors, extending \cite{quasiloc-dof} to topologically non-trivial configurations. The kernel of the gluing map is described by differential characters on $\subman$, or edge mode data. For $k=2$, it is non-trivial for every non-empty interface (Remark~\ref{rmk:glue-not-injective}).
    \item \emph{Observables and their gluing} (Sections~\ref{sec:observables} and~\ref{sec:localisation}). We define semi-local observables $\mathfrak{W}(\man,\subman)$ via Pontryagin pairing with relative differential characters, adapting \cite{diffchar-compactsupport}. These include Aharonov-Bohm observables and electric and magnetic flux observables. Appendix~\ref{appendix:pontrdual-rel} develops the required pairing. Using this, we formulate a gluing theorem for the groups of generators $\mathfrak{W}$ under the condition $H^k(\subman;\integ)=0$ (Theorem~\ref{theo:gluing-observables}). The algebra is generally not additive \cite{Roberts1982-additivity}; we prove that its additive part is generated by topologically trivial observables.
    \item \emph{Quantisation and superselection} (Section~\ref{sec:quantisation}). We use retarded and advanced Green operators with rDEM boundary conditions to construct the Peierls bracket on $\mathfrak{W}(\man,\subman)$, extending \cite{Becker_2017} to boundaries and corners. Appendix~\ref{appendix:propagators} proves existence and uniqueness of these operators for $k=2$, $\subman=\partial\man$ timelike and constant $c_\partial>0$; existence is assumed in the remaining cases with $c_\partial\neq0$. Flat observables are central and, when non-trivial ones exist, give superselection sectors labelled by relative magnetic fluxes. They can be viewed as smeared symmetry operators of a relative magnetic higher-form symmetry. Their centrality reflects the absence of 't~Hooft-type observables charged under this symmetry, while the algebra contains observables charged under electric flat symmetries. We also propose expectation values for algebraic analogues of the definite electric and magnetic flux states of \cite{Freed_2007, Freed2007}, without constructing the states themselves.
    \item \emph{Thickened interface} (Section~\ref{sec:thickening}). Replacing $\subman$ by a collar neighbourhood $\submant$ makes the edge modes fields on a region of $\man$. For topologically trivial fields, the action is of Stueckelberg type \cite{RUEGG_2004} and can be viewed as a limiting case of scalar electrodynamics.
\end{itemize}
Both gluing theorems are off-shell: they concern kinematical field configurations and the groups of generators of the algebras of observables.
Our framework is flexible enough to deal with spacetimes and interfaces with non-trivial topology, and it
brings together
the structures discussed above: edge modes as trivialisation data; flux superselection sectors, which here arise from central flat observables; and boundary charges of flat, higher-form symmetries. We restrict to timelike boundaries at finite distance. We leave for future work the compatibility of gluing with the dynamics and with the Peierls bracket, the extension to null and asymptotic boundaries, where the connection with soft modes, memory and the infrared problem becomes direct \cite{strominger2018lecturesinfraredstructuregravity, Riello:2023ptb, Araujo_Regado_2025}, and the construction of Hadamard states compatible with gluing, extending \cite{semiloc-aqft, fewster2026edgemodeshadamardstates}.

\paragraph{Structure of the paper.}
In Section~\ref{sec:cheeger-simons} we review Cheeger-Simons differential characters and their relative versions, together with their interpretation as configurations of higher $\unit$ gauge theories. Section~\ref{sec:fieldconfigs} is devoted to the space of field configurations: its topology, its gauge transformations and symmetries, the action and the rDEM boundary conditions, the symplectic structure and conserved charges, and the gluing of field configurations. In Section~\ref{sec:algebra} we construct the algebra of semi-local observables, formulate the gluing theorem for observables, discuss additivity, quantise the theory and study its superselection sectors and states. Section~\ref{sec:thickening} discusses the thickened gluing interface, and Section~\ref{sec:conclusions} contains our conclusions. Appendix~\ref{appendix:pontrdual-rel} constructs a Pontryagin pairing for relative differential cohomology, and Appendix~\ref{appendix:propagators} constructs the propagators for rDEM boundary conditions  in the case $k=2$, $\subman=\partial\man$ and $c_\partial>0$. Appendix \ref{appendix:notation} contains a glossary with the notation used in the paper. 

\section{Cheeger-Simons differential characters}
\label{sec:cheeger-simons}
\subsection{Cheeger-Simons differential characters }
\label{sec:diffchar}
Let $\man$ be a smooth manifold without boundary of dimension $\dim \man=n$. Let $\Delta_k$ be the \emph{standard} $k$-\emph{simplex} of $\re^k$, \cf \cite[\S 18.1]{Lee2012}. This comes with the \emph{$j$-th face map} $F_{j,k}:\Delta_{k-1}\rightarrow \Delta_k$, for $j=0,\ldots,k$, that maps homeomorphically $\Delta_{k-1}$ to the \emph{boundary $j$-th face} $\partial_j\Delta_k$. A \emph{singular} $k$-\emph{simplex} in $\man$ is a continuous map $\sigma:\Delta_k\rightarrow \man$.
In the following, we will focus on \emph{smooth singular} $k$-\emph{simplices}, \ie singular $k$-simplices that admit a smooth extension to a neighbourhood at each point.
We define the group $C_k(\man;\integ)$ of (smooth) \emph{singular} $k$-\emph{chains} as the free abelian group generated by all (smooth) singular $k$-\emph{simplices} in $\man$ of degree $k$, with coefficients in $\integ$\footnote{The coefficients can also be chosen from an abelian group $G$ defining $C_k(\man;G)\defeq C_k(\man;\integ)\otimes G$, \cf \cite[p.~153]{hatcher}.}.
The \emph{boundary} of a $k$-simplex $\sigma$ is the singular $k-1$-simplex  
$\partial\sigma$ defined as 
\begin{equation}
\label{eq:def-boundarysimplex}
    \partial\sigma\defeq \sum_{j=0}^k (-1)^j\sigma\circ F_{j,k}\;.
\end{equation}

 Using \eqref{eq:def-boundarysimplex} we get the group homomorphism $\partial_k:C_k(\man;\integ)\rightarrow C_{k-1}(\man;\integ)$, called the \emph{boundary map}. As $\partial_{k-1}\circ \partial_k=0$, \cf \cite[Lemma 18.2]{Lee2012}, $\partial_k$ is a differential, and we define the differential complex of (smooth) singular chains
\begin{equation}\begin{tikzcd}
\ldots \arrow[r] & C_{k+1}(\man;\mathbb{Z}) \arrow[r, "\partial_{k+1}"] & C_{k}(\man;\mathbb{Z})\arrow[r, "\partial_k"] & C_{k-1}(\man;\mathbb{Z}) \arrow[r] & \ldots\;.
\end{tikzcd}\end{equation}
We denote as $Z_k(\man;\integ)\defeq \ker\partial_k$ the group of (smooth) \emph{singular} $k$-\emph{cycles}, and taking the homology of the differential complex, we get the $k$-\emph{th singular homology group} of $\man$ denoted as $H_k(\man;\integ)\defeq Z_k(\man;\integ)/\Im \partial_{k+1}$. The homology of the singular chain complex is isomorphic to the homology of the singular \emph{smooth} chain complex, \cf \cite[Thm. 18.7]{Lee2012}. As a consequence, in the following, smoothness will always be implicitly assumed. Moreover, we will drop the index of the boundary map, denoting it as $\partial$.

By duality, for $G$ an abelian group we can define the group of \emph{singular $k$-cochains} $C^k(\man;G)\defeq \hom(C_k(\man;\integ),G)$. We define the \emph{coboundary map} $\delta_{k-1}:C^{k-1}(\man;G)\rightarrow C^{k}(\man;G)$ so that, for $h\in C^{k-1}(\man;G)$ and $c\in C_k(\man;\integ)$, $\delta h(c)\defeq h(\partial c)$. As $\delta_k\circ \delta_{k-1}=0$, these fit in the differential complex of singular cochains 
\begin{equation}\begin{tikzcd}
\ldots & \arrow[l]  C^{k+1}(\man;G) & \arrow[l,"\delta_{k}"'] C^{k}(\man;G) & \arrow[l, "\delta_{k-1}"']  C^{k-1}(\man;G) & \arrow[l]  \ldots\;.
\end{tikzcd}\end{equation}
of which we consider the \emph{$k$-th singular cohomology group} of $\man$, $H^k(\man;G)\defeq \ker\delta_k/\Im\delta_{k-1}$.
Cohomology groups fit in the exact sequence given by \emph{universal coefficient theorem for cohomology}, \cf \cite[Thm. 3.2]{hatcher}, that is
\begin{equation}
    \label{eq:universal-coeff-thm}
    \begin{tikzcd}
0 \arrow[r] & \textnormal{Ext}(H_{k-1}(\man;\integ),G) \arrow[r] &H^k(\man;G) \arrow[r] & \hom(H_{k}(\man;\integ),G) \arrow[r] & 0\;.
\end{tikzcd}
\end{equation}

Here $\textnormal{Ext}(\dottedcircle,G)$ is defined in the following way: any abelian group $H$ has a free resolution of the form $0\rightarrow F_1\rightarrow F_0\rightarrow H\rightarrow 0$. Then, $\textnormal{Ext}(H,G)\defeq H^1(F;G)$, \cf \cite[Pag. 195]{hatcher}. Since $\re$ and $\unit$ are {divisible} groups, $\textnormal{Ext}(H,\re)=\textnormal{Ext}(H,\unit)=0$.

On the other hand, for $G=\integ$, it can be that $\textnormal{Ext}(H,\integ)\neq0$; we use the notation $H^k_{\textnormal{tor}}(\man;\integ)$ for the image of $\textnormal{Ext}(H_{k-1}(\man;\integ),\integ)$ under the group homomorphism in \eqref{eq:universal-coeff-thm}, and call it the \emph{torsion} part of $H^k(\man;\integ)$, and define $H^k_{\textnormal{free}}(\man;\integ)\defeq H^k(\man;\integ)/H^k_{\textnormal{tor}}(\man;\integ)$ the \emph{torsion-free} part of $H^k(\man;\integ)$.

Finally, we define the integration of $k$-forms on singular chains. Let $\omega\in\Omega^k(\man)$ be a \emph{differential $k$-form}: for any $k$-chain $c=\sum_{j=1}^p c_j\sigma_j\in C_k(\man;\integ)$ we define \begin{equation}
    \int_c\omega\defeq \sum_{j=1}^p c_j\int_{\Delta_k}\sigma_j^\ast \omega.
\end{equation}
From this, one can prove Stokes's theorem for singular chains,
\begin{equation}
    \int_{\partial c}\omega=\int_c \di\omega,\quad c\in C_{k+1}(\man),
\end{equation}
\cf \cite[Thm. 18.12]{Lee2012}, and construct the renowned \emph{de Rham homomorphism} $\mathscr{I}:H^k_{\textnormal{dR}}(\man)\rightarrow H^k(\man;\re)$ between the $k$-th de Rham cohomology group and the $k$-th singular cohomology group of $\man$ with real coefficients via
\begin{equation}
\label{eq:derham-homom}
    \mathscr{I}[\omega][c]\defeq \int_{c}\omega, \quad [\omega]\in H^k_{\textnormal{dR}}(\man) ,\,[c]\in H_k(\man;\integ).
\end{equation}
It can be shown that the de Rham homomorphism is an isomorphism, \cf \cite[Thm. 18.14]{Lee2012}.

We now introduce the notion of \emph{Cheeger-Simons differential characters}, as first appeared in \cite{Cheeger1985-gj}.
\begin{definition}[Cheeger-Simons differential characters]
\label{def:diffchar}
 We define \emph{Cheeger-Simons differential characters} of degree $k\geq 1$ (in short: differential characters) to be the elements of the (abelian) group $(\widehat{H}^k(\man;\mathbb{Z}),+)$, where
     \begin{equation}\widehat{H}^k(\man;\mathbb{Z})\defeq \{h\in \hom(Z_{k-1}(\man;\mathbb{Z}),\unit)\,|\, h\circ \partial \in \Omega^k(\man)\},\end{equation}
 where the last condition means that there exists $F\in \Omega^k(\man)$ such that for every $c\in C_{k}(\man;\mathbb{Z})$ 
 \begin{equation}\label{eq:condition-curvature}h(\partial c)=\exp\left(2\pi i \int_c F\right),\end{equation}
 and $(h_1+h_2)(z)\defeq h_1(z)\cdot h_2(z)$.
Condition \eqref{eq:condition-curvature} fixes the differential form $F$ uniquely\footnote{Supposing the existence of another $F'$ satisfying \eqref{eq:condition-curvature}, we would have $\exp(2\pi i \int_c F-F')=1$ for all $c\in C_k(\man;\integ)$, \ie $\int_c F-F'\in\integ$. Taking the limit of small chains, it is only consistent with $F=F'$.}, which is dubbed the \emph{curvature} of $h$, $\curv h\defeq F$.
 \end{definition}
The group of differential characters can be endowed with four structural maps, that we can construct in the following way:
\begin{enumerate}
    \item We define the \emph{curvature} map $\curv:\widehat{H}^k(\man;\mathbb{Z})\rightarrow \Omega^k(\man)$ as $h\mapsto \curv h$. Defining the subset $\Omega_\integ^k(\man)\defeq \{\omega\in\Omega^k(\man)\,|\,\int_z\omega\in\integ\;\forall\,z\in Z_k(\man;\integ)\}$ of differential forms \emph{with integer period}, we get that the restriction $\curv:\widehat{H}^k(\man;\mathbb{Z})\rightarrow \Omega^k_\integ(\man)$ is surjective. To see that $\curv h$ has integer periods, let $z\in Z_{k-1}(\man;\integ)$ such that there exist $c,c'\in C_k(\man;\integ)$ with $\partial c=\partial c'=z$, so that $c-c'\in Z_k(\man;\integ)$. Then,    \begin{equation}h(z)=\exp\left(2\pi i\int_c \curv h\right)=\exp\left(2\pi i\int_{c'} \curv h\right),\end{equation} which means that $\exp\left(2\pi i\int_{c-c'} \curv h\right)=1$, \ie $\curv h\in\Omega_\integ^k(\man)$. Moreover, every differential form with integer period is \emph{closed}, so that $\di\circ\curv=0$, \cf \cite[Remark 34.2]{moore2025tasilecturestopologicalfield}.
    \item We construct the mapping of \emph{flat} differential characters $\kappa:H^{k-1}(\man;\unit)\rightarrow \widehat{H}^k(\man;\integ)$ defined, for $\Phi\in H^{k-1}(\man;\unit)$ as $\kappa(\Phi)(z)\defeq \langle \Phi,[z]\rangle$ for all $z\in Z_{k-1}(\man;\integ)$, where $[z]\in H_{k-1}(\man;\integ)$ is the homology class of $z$ and $\langle\dottedcircle,\dottedcircle\rangle$ is the pairing induced by the isomorphism $H^{k-1}(\man;\unit)\cong \hom(H_{k-1}(\man;\integ),\unit)$ given by the universal coefficient theorem \eqref{eq:universal-coeff-thm} and the fact that, since $\unit$ is divisible, $\textnormal{Ext}(H_{k-2}(\man;\integ),\unit)=0$.  By construction, $\kappa$ is injective, $\curv\circ \kappa=0$, and a flat differential character corresponds to an element of $H^{k-1}(\man;\unit)$, so that we get the exact sequence
    \begin{equation}\label{eq:exactseq-kappa}\begin{tikzcd}
0 \arrow[r] & H^{k-1}(\man;\unit) \arrow[r, "\kappa"] &\widehat{H}^k(\man;\integ) \arrow[r, "\curv"] & \Omega_\integ^k(\man) \arrow[r] & 0\;.
\end{tikzcd}\end{equation}
\item We define the \emph{characteristic class} $\charcl:\widehat{H}^k(\man;\integ)\rightarrow H^k(\man;\integ)$ in the following way: let $\widetilde{h}\in\hom(Z_{k-1}(\man;\integ),\re)$ be a \emph{real lift} of $h$, \ie such that $h(z)= \exp(2\pi i\widetilde{h}(z))$ for all $z\in Z_{k-1}(\man;\integ)$. Since $\di\circ \curv=0$, the following is an integer valued cocycle: \begin{equation}\label{eq:def-charclass}\mu^{\widetilde{h}}:C_k(\man;\integ)\rightarrow \integ,\quad c\mapsto \mu^{\widetilde{h}}(c)\defeq\int_{c} \curv h-\widetilde{h}(\partial c).\end{equation}
Then, we define $\charcl h\defeq [\mu^{\tilde{h}}]\in H^k(\man;\integ)$, which does not depend on the choice of lift $\widetilde{h}$ and is surjective, \cf \cite[\S 5.1]{diffchar-bar}.
\item We construct the map $\iota:\Omega^{k-1}(\man)/\Omega^{k-1}_\integ(\man)\rightarrow \widehat{H}^k(\man;\integ)$ of \emph{topologically trivial} differential characters, defined as $\iota[A](z)\defeq \exp(2\pi i\int_z A)$ for all $z\in Z_{k-1}(\man;\integ)$. Since $\iota$ is injective, $\charcl\circ \iota=0$, and by definition of characteristic class $\charcl h=0$ implies $\int_\bullet \curv h=\int_{\partial\bullet} A$ for some $A\in\Omega^{k-1}(\man)$, we get the exact sequence
    \begin{equation}\label{eq:exactseq-iota}\begin{tikzcd}
0 \arrow[r] & \Omega^{k-1}(\man)/\Omega^{k-1}_\integ(\man) \arrow[r, "\iota"] &\widehat{H}^k(\man;\integ) \arrow[r, "\charcl"] & H^k(\man;\integ) \arrow[r] & 0\;.
\end{tikzcd}\end{equation}
\end{enumerate}
Using the structural maps that we have defined, the group of Cheeger-Simons differential characters fits in the following commutative diagram, \cf \cite[Eq. (29)]{Bar-book},
\begin{gather}
    \begin{aligned}
        \xymatrix{
&0 \ar[d] &0 \ar[d] &0 \ar[d] \\
  0 \ar[r] & \displaystyle\frac{H^{k-1}(\man;\re)}{H^{k-1}_{\textnormal{free}}(\man;\mathbb{Z})} \ar[d] \ar[r]^-{\psi} & \displaystyle \frac{\Omega^{k-1}(\man)}{\Omega^{k-1}_{\mathbb{Z}}(\man)} \ar[d]_-{\iota} \ar[r]^-{\di} & \di\Omega^{k-1}(\man) \ar[d]^-{\subseteq} \ar[r] & 0 \\
  0 \ar[r] & H^{k-1}(\man;\unit) \ar[d] \ar[r]^-{{\kappa}} & \widehat{H}^k(\man;\mathbb{Z}) \ar[d]^-{\textnormal{char}} \ar[r]^-{\textnormal{curv}} & \Omega^k_{\mathbb{Z}}(\man) \ar[d]^-{[\cdot]_{\textnormal{dR}}} \ar[r] & 0 \\
  0 \ar[r] & H^k_{\textnormal{tor}}(\man;\mathbb{Z}) \ar[d] \ar[r] & {H}^k(\man;\mathbb{Z}) \ar[d] \ar[r] & H^k_{\textnormal{free}}(\man;\mathbb{Z}) \ar[d] \ar[r] & 0 \\
 &0&0&0 
}
    \end{aligned}
    \label{commutativediag-degreek-absolute}
\end{gather}
whose rows and columns are short exact sequences. The first row is exact as $\psi\defeq i_{\Omega^{k-1}_{\di}\hookrightarrow \Omega^{k-1}}\circ\mathscr{I}^{-1}$, \ie the inverse of de Rham isomorphism \eqref{eq:derham-homom} followed by the inclusion map $i_{\Omega^{k-1}_{\di}\hookrightarrow \Omega^{k-1}}$ descended to equivalence classes,
while the exactness of the first column is a consequence of the exactness of the sequence of coefficients $0\rightarrow \integ\rightarrow \re\rightarrow \unit$.

Cheeger-Simons differential characters find their physical applications in modelling (pre-quantised\footnote{We will clarify the term ``pre-quantisation'' in Section \ref{sec:topology}. For the moment, we say that a physical theory modelled by $\di\Omega^{k-1}(\man)$ is \emph{pre-quantised} by $\widehat{H}^k(\man;\integ)$.}) field theory, as they describe the gauge orbit spaces of (higher) $\unit$-gauge theories:
\begin{remark}[Differential characters as orbit spaces of higher $\unit$-gauge theories]\quad
\label{rmk:phys-role-diffchar}
    \begin{itemize}
      \item[$k=$]$1$. $\widehat{H}^1(\man;\integ)$ is isomorphic to the space of $\unit$-valued smooth functions, with the characteristic class map computing their winding number; physically, this is the \emph{$\sigma$-model on $\man$ with target space $\unit$}.
        \item[$k=$]$2$. $\widehat{H}^2(\man;\integ)$ is in 1-1 correspondence with isomorphism classes of $\unit$-principal bundles on $\man$ with connection $(P\rightarrow \man,\nabla)$.
        The correspondence is realised by considering differential characters as \emph{holonomies}: for $h\in \widehat{H}^2(\man;\integ)$, $\charcl h$ is the \emph{first Chern class} of the bundle, related to \emph{magnetic monopoles}, and $\curv h$ its curvature form, \ie the Faraday tensor. Moreover, $\iota$ maps differential forms $A\in\Omega^1(\man)/\Omega^1_\integ(\man)$ to topologically trivial bundles $P=\man\times \unit$ with a global connection 1-form $A$, also known as the \emph{gauge field}, and $\kappa$ maps to flat bundles, relevant in the \emph{Aharonov-Bohm effect}. Electromagnetism as a (pre-quantised) field theory is a theory of $\unit$-principal bundles with a connection.
        \item[$k\geq$]$3$. In degree higher than $3$, differential characters model isomorphism classes of \emph{$k-2$-gerbes with connections}, \cf \cite{hitchin1999lecturesspeciallagrangiansubmanifolds}, \cite{szabo2012quantizationhigherabeliangauge}. These are relevant in string theory and $k-1$-form electromagnetism. In the following, we will also show how these play a role in the construction of observables for degree $\dim\man-k+1$ differential characters.
    \end{itemize}
\end{remark}

\subsection{Relative differential characters}
\label{sec:rel-diffchar}
In this section we summarise the construction of \emph{Cheeger-Simons relative differential characters}, understood as a differential refinement of \emph{relative singular cohomology}. As there are several models of relative singular cohomology, which are equivalent for embeddings (see below), and whose differential refinements differ, following \cite{Bar-book} we present two constructions leading to \emph{relative differential characters} and \emph{parallel relative differential characters}. To avoid confusion, we shall adopt the attribute ``parallel'' when we refer to the construction of the latter.

Let $\man$ be a smooth manifold (possibly with boundary $\partial\man$). Let $\subman\subset \man$ be a properly embedded submanifold of $\man$, with embedding map $i:\subman \rightarrow \man$. We define the group $C_k(\man,\subman;\mathbb{Z})$ of (smooth) \emph{relative singular $k$-chains} as
\begin{equation}\label{eq:def-relative-chains} C_k(\man,\subman;\mathbb{Z})\defeq C_k(\man;\mathbb{Z})\times C_{k-1}(\subman;\mathbb{Z}),\end{equation}
that fits in the exact sequence
\begin{equation}
\label{eq:exact-seq-relhom}
\begin{tikzcd}
      0\arrow[r] & C_{k-1}(\subman;\integ)\arrow[r,"i_2"] & C_k(\man,\subman;\integ)\arrow[r,"\pi_1"] & C_{k}(\man;\integ) \arrow[r] & 0,
        \end{tikzcd}
\end{equation}
where, for $x^\partial\in C_{k-1}(\subman;\integ)$ and $\interior{x}\in C_{k}(\man;\integ)$, $i_2(x^\partial)\defeq (0,x^\partial)$ and $\pi_1(\interior{x},x^\partial)\defeq \interior{x}$.
As before, smoothness will always be implicitly assumed. Note that the definition of relative chains does not depend on the choice of the embedding map $i:\subman\rightarrow \man$. The group structure is the one induced by the group structure on its factors.
Using the boundary maps on $C_k(\man;\mathbb{Z})$, $C_{k-1}(\subman;\mathbb{Z})$, together with the embedding $i:\subman \rightarrow \man$, we define the \emph{relative boundary map} $_i\partial_{k}:C_k(\man,\subman;\mathbb{Z})\rightarrow C_{k-1}(\man,\subman;\mathbb{Z})$, defined as
$_i\partial_{k}(s,t)\defeq (\partial_k s+i_\ast t,-\partial_{k-1} t)$. In the following, for $c\in C_k(\man,\subman;\mathbb{Z})$ we will use the notation $c=(\interior{c},c^\partial)$ to denote its factors. 

As $_i\partial_{k-1}\circ \,_i\partial_{k}=0$, the boundary map $_i\partial_{k}$ is a differential, and we define the differential complex known as \emph{mapping cone complex} of relative singular chains
\begin{equation}\begin{tikzcd}
\ldots \arrow[r] & C_{k+1}(\man,\subman;\mathbb{Z}) \arrow[r, "_i\partial_{k+1}"] & C_{k}(\man,\subman;\mathbb{Z})\arrow[r, "_i\partial_{k}"] & C_{k-1}(\man,\subman;\mathbb{Z}) \arrow[r] & \ldots\;.
\end{tikzcd}\end{equation}
    We denote as $_iZ_k(\man,\subman;\integ)\defeq \ker\,_i\partial_{k}$ the group of \emph{singular relative $k$-cycles} (of the mapping cone complex), and taking the homology of the complex, we get the \emph{$k$-th singular relative homology group} of $\man$ (relative to $\subman$) denoted as $_iH_k(\man,\subman;\mathbb{Z})\defeq \,_iZ_k(\man,\subman;\integ)/\ima(\,_i\partial_{k+1})$.
    
    As before, for $G$ an abelian group we define the group of \emph{singular relative $k$-cochains} $C^k(\man,\subman;G)\defeq \hom(C_k(\man,\subman;\integ),G)$, which dualise the exact sequence \eqref{eq:exact-seq-relhom} as
    \begin{equation}
        \label{eq:exact-seq-relcochain}
        \begin{tikzcd}
        0 &\arrow[l] C^{k-1}(\subman;G) &\arrow[l,"i_2^\ast"']  C^k(\man,\subman;G) &\arrow[l,"\pi_1^\ast"']  C^{k}(\man;G) &\arrow[l]  0.
        \end{tikzcd}
    \end{equation}
    We define the \emph{coboundary map} $_i\delta_{k-1}:C^{k-1}(\man,\subman;G)\rightarrow C^{k}(\man,\subman;G)$ so that, for $h\in C^{k-1}(\man,\subman;G)$ and $c\in C_k(\man,\subman;\integ)$, $_i\delta_k h(c)\defeq h(\,_i\partial_k c)$. As $_i\delta_{k}\circ \,_i\delta_{k-1}=0$, these fit in the differential complex of singular relative cochains 
\begin{equation}\begin{tikzcd}
\ldots & \arrow[l]  C^{k+1}(\man,\subman;G) & \arrow[l,"_i\delta_{k}"'] C^{k}(\man,\subman;G) & \arrow[l, "_i\delta_{k-1}"']  C^{k-1}(\man,\subman;G) & \arrow[l]  \ldots\;.
\end{tikzcd}\end{equation}
of which we can consider the \emph{$k$-th singular relative cohomology group} of $\man$ (relative to $\subman$) $_iH^k(\man,\subman;G)\defeq \ker\,_i\delta_{k}/\Im\,_i\delta_{k-1}$.
    The universal coefficient theorem for cohomology generalise straightforwardly to the case of relative cohomology
\begin{equation}
    \label{eq:universal-coeff-thm-rel}
    \begin{tikzcd}
0 \arrow[r] & \textnormal{Ext}(\,_iH_{k-1}(\man,\subman;\integ),G) \arrow[r] &_iH^k(\man,\subman;G) \arrow[r] & \hom(\,_iH_{k}(\man,\subman;\integ),G) \arrow[r] & 0\;.
\end{tikzcd}
\end{equation}
As before, we denote $_iH^k_{\textnormal{tor}}(\man,\subman;\integ)$ the image of $\textnormal{Ext}(\,_iH_{k-1}(\man,\subman;\integ),\integ)$ under the group homomorphism in \eqref{eq:universal-coeff-thm-rel}, and call it the \emph{torsion} part of $_iH^k(\man,\subman;\integ)$, while we define \begin{equation} _iH^k_{\textnormal{free}}(\man,\subman;\integ)\defeq \,_iH^k(\man,\subman;\integ)/\,_iH^k_{\textnormal{tor}}(\man,\subman;\integ), \end{equation} the \emph{free} part of $_iH^k(\man,\subman;\integ)$. Moreover, defining the inclusion and projection $i_1(x_1)\defeq (x_1,0)$ and $\pi_2(x_1,x_2)\defeq x_2$, as $i_1^\ast$, $\pi_2^\ast$, and the pullback of the embedding $i^\ast$ all commute with the coboundary map $_i\delta$, we get the long exact sequence of cohomology groups
\begin{equation}
    \label{eq:longexact-cohomology-relative}
        \begin{tikzcd}
    \ldots \arrow[r,"i^\ast"] & H^{k-1}(\subman;G) \arrow[r,"\pi_2^\ast"] & _iH^k(\man,\subman;G)\arrow[r,"i_1^\ast"] & H^k(\man;G) \arrow[r,"i^\ast"] & H^k(\subman;G) \arrow[r,"\pi_2^\ast"] & \ldots .
    \end{tikzcd}
\end{equation}

    We introduce the space of \emph{relative differential $k$-forms}, defined as \begin{equation} \label{eq:def-relative-forms} \Omega^k(\man,\subman)\defeq \Omega^k(\man)\times \Omega^{k-1}(\subman). \end{equation}
    We define integration of relative differential forms on relative $k$-chains: for $(\omega,\theta)\in \Omega^k(\man,\subman)$ and $c=(\interior{c},c^\partial)\in C_k(\man,\subman;\integ)$, we define \begin{equation}
    \int_{c}(\omega,\theta)\defeq \int_{\interior{c}}\omega+\int_{c^\partial}\theta.
\end{equation}
We define the differential
    $_i\di(\omega,\theta)\defeq (\di\omega, i^\ast \omega-\di \theta)$ so that, using Stokes's theorem for (absolute) singular chains, we can get an equivalent formula for relative chains
\begin{equation}
    \int_{_i\partial c}(\omega,\theta)=\int_c \,_i\di(\omega,\theta).
\end{equation}
 The straightforward generalisation of de Rham homomorphism $\mathscr{I}:\,_iH^k_{\textnormal{dR}}(\man,\subman)\rightarrow \,_iH^k(\man,\subman;\re)$ between the $k$-th de Rham \emph{relative} cohomology group and the $k$-th singular relative cohomology group with real coefficients is  
\begin{equation}
\label{eq:derham-homom-rel}
    \mathscr{I}[\omega,\theta][c]\defeq \int_{c}(\omega,\theta), \quad [\omega,\theta]\in \,_iH^k_{\textnormal{dR}}(\man,\subman) ,\,[c]\in \,_iH_k(\man,\subman;\integ),
\end{equation}
which one can prove to be an isomorphism\footnote{Here it is crucial that $\subman$ is properly embedded in $\man$, so that differential forms on $\subman$ can be extended to differential forms on $\man$, \cf \cite[Ex. 10-9]{Lee2012}.}.

We conclude this short review on relative cohomology by recalling a useful generalisation of Lefschetz duality, the proof of which is given in \cite[Theorem 3.43]{hatcher}.
\begin{theorem}[Lefschetz duality for compact manifolds]
\label{thm:lefschetz}
    Let $R$ be a commutative ring with identity\footnote{We will be interested in the cases $R=\re$ and $R=\integ$.}. Let $\man$ be a compact, $R$-orientable $n$-dimensional manifold with boundary $\partial \man$ is decomposed as the union of two compact $n-1$-dimensional manifolds $\subman$, $\subman'$ with a common boundary $\partial\subman=\partial \subman'=\subman\cap \subman'$. Then, the cap product with a fundamental class $[M]\in H_n(\man,\partial\man;R)$ gives the isomorphism \begin{equation}
        D_M:H^k(\man,\subman;R)\rightarrow H_{n-k}(\man,\subman';R),\qquad \textnormal{for all }k.
    \end{equation}
\end{theorem}

Following \cite{diffchar-bar}, we define \emph{Cheeger-Simons relative differential characters}.   
 \begin{definition}[Relative differential characters]
 \label{def:rel-diffchar}
 We define (Cheeger-Simons) \emph{relative differential characters} the elements of the (abelian) group $(\,_i\widehat{H}^k(\man,\subman;\mathbb{Z}),+)$, for
     \begin{equation} _i\widehat{H}^k(\man,\subman;\mathbb{Z})\defeq \{h\in \hom(\,_iZ_{k-1}(\man,\subman;\mathbb{Z}),\unit)\,|\, h\circ \,_i\partial \in \Omega^k(\man,\subman)\}, \end{equation}
 where the last condition means that there exists $(F,\alpha)\in \Omega^k(\man,\subman)$ such that for every $c\in C_{k}(\man,\subman;\mathbb{Z})$ 
  \begin{equation} h(\,_i\partial c)=\exp\left(2\pi i \left(\int_{\interior{c}} F+\int_{c^\partial} \alpha \right)\right), \end{equation} 
 and $(h_1+h_2)(z)\defeq h_1(z)\cdot h_2(z)$.
Respectively, $F$ and $\alpha$ are the \emph{curvature} and the \emph{covariant derivative} of $h$, denoted as $\curv(h)$ and $\cov(h)$.
 \end{definition}
  From now on we drop the embedding from the notation and write $H_k(\man,\subman;\integ)\equiv\,_iH_k(\man,\subman;\integ)$ and $H^k(\man,\subman;G)\equiv\,_iH^k(\man,\subman;G)$, and similarly for the torsion, free and de Rham groups. We do the same for differential characters, \ie $_i\widehat{H}^k(\man,\subman;\integ)\equiv \widehat{H}^k(\man,\subman;\integ)$. 

  A major difference with the absolute case construction is that in the case $k=1$, the covariant derivative is not uniquely determined by the differential characters, but is unique only up to addition of a locally
constant integer valued function, \cf \cite[Ex. 8.3]{diffchar-bar}. For this reason, for $k\geq 2$, a straightforward generalisation of the commutative diagram \eqref{commutativediag-degreek-absolute} gives an equivalent diagram for relative differential characters \begin{gather}
    \begin{aligned}
        \xymatrix{
&0 \ar[d] &0 \ar[d] &0 \ar[d] \\
  0 \ar[r] & \displaystyle\frac{H^{k-1}(\man,\subman;\re)}{H^{k-1}_{\textnormal{free}}(\man,\subman;\mathbb{Z})} \ar[d] \ar[r]^-{\psi} & \displaystyle \frac{\Omega^{k-1}(\man,\subman)}{\Omega^{k-1}_{\mathbb{Z}}(\man,\subman)} \ar[d]_-{\iota} \ar[r]^-{\di} & \di\Omega^{k-1}(\man,\subman) \ar[d]^-{\subseteq} \ar[r] & 0 \\
  0 \ar[r] & H^{k-1}(\man,\subman;\unit) \ar[d] \ar[r]^-{{\kappa}} & \widehat{H}^k(\man,\subman;\mathbb{Z}) \ar[d]^-{\textnormal{char}} \ar[r]^-{\textnormal{curv}\times \textnormal{cov}} & \Omega^k_{\mathbb{Z}}(\man,\subman) \ar[d]^-{[\cdot]} \ar[r] & 0 \\
  0 \ar[r] & H^k_{\textnormal{tor}}(\man,\subman;\mathbb{Z}) \ar[d] \ar[r] & {H}^k(\man,\subman;\mathbb{Z}) \ar[d] \ar[r] & H^k_{\textnormal{free}}(\man,\subman;\mathbb{Z}) \ar[d] \ar[r] & 0 \\
 &0&0&0 
}
    \end{aligned}
    \label{commutativediag-degreek-relative}
\end{gather}
whose rows and columns are short exact sequences. Exactness and commutativity are proved in \cite[\S 8]{diffchar-bar}.

We briefly comment on the geometric interpretation of relative differential characters and their physical applications in modelling (higher) $\unit$-gauge theories on $\man$ coupled with a \emph{relative} field theory on $\subman$. Although the term ``relative field theory'' is used in a somewhat heuristic way, this notion can be made concrete, \cf \cite{freed2014relativequantumfieldtheory}.
\begin{remark}[Physical role of relative differential 
characters] 
\label{rmk:phys-role-rel-diffchar}
In most of the physical scenarios, we will think of $\subman$ as a subregion of the boundary of $\man$, \ie $\subman\subseteq \partial\man$. This way, we get a \emph{bulk theory} on $\man$ coupled to some \emph{boundary data} on $\subman$.
    \begin{itemize}
      \item[$k=$]$1$. As $Z_0(\man,\subman;\integ)=Z_0(\man;\integ)$, the group $\widehat{H}^1(\man,\subman;\integ)$ corresponds to the space of $\unit$-valued smooth functions as for the absolute case; the relative data implies that any differential character $h\in \widehat{H}^1(\man,\subman;\integ)$ is topologically trivial on $\subman$, where the covariant derivative is not uniquely fixed, \cf \cite[Ex. 8.3]{diffchar-bar}.
        \item[$k=$]$2$. $\widehat{H}^2(\man,\subman;\integ)$ is isomorphic to the space of equivalence classes of $\unit$-principal bundles on $\man$ with connection $(P\rightarrow \man,\nabla)$, which are trivialised on $\subman$, in the sense that the connection $\nabla\circ i^\ast$ admits a global (on $\subman$) connection 1-form, given by $\cov h$. Electromagnetism coupled with \emph{edge modes}, \cf \cite{Donnelly_edgemodes}, \cite{homolog-edgemodes}, is a theory of $\unit$-principal bundles with a connection, trivialised by edge modes at the boundary. 
        \item[$k\geq$]$3$. Similarly as before, in degree higher than $3$, relative differential characters model isomorphism classes of \emph{$k-2$-gerbes with connections} on $\man$ which are topologically trivial at $\subman$. 
    \end{itemize}
\end{remark}

We now recall a second construction, \cf \cite[\S  3.3]{Bar-book}, leading to a different model for relative differential characters. To do so, we define the group of \emph{parallel relative $k$-chains} \begin{equation} \label{eq:def-parallel-chains} C_k^\sslash(\man,\subman;\integ)\defeq C_k(\man;\integ)/C_k(\subman;\integ), \end{equation} 
 with the equivalence relation $z+i_\ast t_1\sim z+i_\ast t_2$ for all $z\in C_k(\man;\integ)$, $t_1,t_2\in C_k(\subman;\integ)$.  Differently from the case of relative chains, the choice of the embedding map enters directly in the definition of $C_k^\sslash(\man,\subman;\integ)$.
 We define the \emph{parallel relative boundary map} $\partial^\sslash_{k}:C^\sslash_k(\man,\subman;\mathbb{Z})\rightarrow C^\sslash_{k-1}(\man,\subman;\mathbb{Z})$, as
$\partial^\sslash_{k}[c]\defeq [\partial_k c]$, which is a differential and leads to the differential complex
\begin{equation} \begin{tikzcd}
\ldots \arrow[r] & C^\sslash_{k+1}(\man,\subman;\mathbb{Z}) \arrow[r, "\partial^\sslash_{k+1}"] & C^\sslash_{k}(\man,\subman;\mathbb{Z})\arrow[r, "\partial^\sslash_{k}"] & C^\sslash_{k-1}(\man,\subman;\mathbb{Z}) \arrow[r] & \ldots\;.
\end{tikzcd} \end{equation}
    We denote the group of \emph{parallel relative $k$-cycles} as $Z_k^\sslash(\man,\subman;\integ)\defeq \ker\partial^\sslash_{k}$, and taking the homology of the complex, we get the singular \emph{$k$-th parallel relative homology group} of $\man$ (relative to $\subman$) $H_k^\sslash(\man,\subman;\mathbb{Z})\defeq Z_k^\sslash(\man,\subman;\integ)/\ima(\partial^\sslash_{k+1})$. As before, dualising the sequences we construct the space of \emph{singular parallel relative $k$-cochains} $C^k_\sslash(\man,\subman;G)\defeq \hom(C^\sslash_{k}(\man,\subman;\mathbb{Z});G)$ and take the cohomology $H^k_\sslash(\man,\subman;G)$ of the resulting complex.
    We recall an important theorem which relates some (parallel) relative cohomology groups. \begin{theorem}[Excision]
    \label{thm:excision}
    Let $A,B\subset \man$ such that $B\subset A\subset \man$ and $\overline{B}\subset \interior{A}$. Then, the inclusion $l:(\man\setminus B,A\setminus B)\rightarrow (\man,A)$ induces the isomorphism
    \begin{equation}
        \label{eq:thm-excision}
        l^\ast:H^k_\sslash(\man,A;G)\rightarrow H^k_\sslash(\man\setminus B,A\setminus B;G),\quad\forall\,k\geq 0.
    \end{equation}
\end{theorem}
The proof follows from a corresponding result in homology, \cf \cite[\S 3.1]{hatcher}.

    Since $i$ is an embedding, the mapping cone complex $C_\bullet(\man,\subman;\integ)$ is quasi-isomorphic to the quotient complex $C_\bullet(\man;\integ)/i_\ast C_\bullet(\subman;\integ)$, and one gets the isomorphisms $H^\sslash_\bullet(\man,\subman;\integ)\simeq H_\bullet(\man,\subman;\integ)$ and $H_\sslash^\bullet(\man,\subman;\integ)\simeq H^\bullet(\man,\subman;\integ)$.
    For an abelian group $G$, the \emph{compactly supported cohomology} of $\man$ is then defined as
\begin{equation}
\label{eq:def-compactly-supp-cohom}
    H^k_c(\man;G)\defeq \mathrm{colim}_{K}\, H^k(\man,\man\setminus K;G),
\end{equation}
where the colimit runs over the compact subsets $K\subseteq\man$, directed by inclusion, along the restriction maps $H^k(\man,\man\setminus K_1;G)\to H^k(\man,\man\setminus K_2;G)$ for $K_1\subseteq K_2$, \cf \cite[\S 3.3]{hatcher}. Its torsion and free parts $H^k_{c,\textnormal{tor}}(\man;\integ)$, $H^k_{c,\textnormal{free}}(\man;\integ)$ are defined as in the absolute case.
By the excision theorem, with $A=\man\setminus K$ and $B=\partial\man$, taking the colimit on compact sets $K\subset \interior{\man}$ gives
\begin{equation}
\label{eq:compactly-supp-cohom-interior}
    \mathrm{colim}_{K\subset \interior{\man}}\, H^k(\man,\man\setminus K;G)\simeq H^k_c(\interior{\man};G).
\end{equation}
In the same way, we define \begin{equation}
\label{eq:def-compactly-supp-cohom-rel}
    H^k_c(\man,\subman;G)\defeq \mathrm{colim}_K H^k(\man,\subman\cup(\man\setminus K);G)
\end{equation}
over compact $K\subseteq \man$ defines the compactly supported relative cohomology group, \cf \cite[Ex. 3.35]{hatcher}. 
Taking the colimit over compact sets $K\subset \interior{\man}\cup \interior{\subman}$, the excision theorem on $A=\man\setminus K$ and $B=\subman'$ (the complement of $\interior{\subman}$) gives
\begin{equation}
\label{eq:compactly-supp-cohom-rel-excision}
    \mathrm{colim}_{K\subset \interior{\man}\cup \interior{\subman}} H^k(\man,\man\setminus K;G)\simeq H^k_c(\interior{\man}\cup\interior{\subman};G)\defeq H^k_{c,\subman}(\man;G),
\end{equation}
where we use the subscript $\subman$ highlights that an element of the cohomology may have support on $\subman$.

We stress that for non-compact manifolds an analogue of Lefschetz duality, \cf Theorem \ref{thm:lefschetz}, holds for \emph{compactly supported cohomology}, \ie
\begin{equation}
\label{eq:compactly-supp-lefschetz}
H^k_c(\man,\subman;\integ)\simeq H_{n-k}(\man,\subman';\integ),
\end{equation}
\cf \cite[Ex. 3.35]{hatcher}; indeed, in general $H^k(\man,\subman;\integ)\neq H_{n-k}(\man,\subman';\integ)$\footnote{For the non-compactly supported version one should instead work in the \emph{Borel-Moore homology} theory, \cf \cite{Borel1960}.}.
   We finally define the space of \emph{parallel relative differential forms} as \begin{equation}\label{eq:def-parallel-forms} \Omega^k_\sslash(\man,\subman)\defeq \{\omega\in\Omega^k(\man)\,|\, i^\ast\omega=0\}, \end{equation}
that admit integration on parallel relative cycles $C_k^\sslash(\man,\subman;\mathbb{Z})$ in a way which is compatible with Stokes's formula. Following \cite[\S  3.3]{Bar-book}, we define \emph{parallel relative differential characters}:
\begin{definition}[Parallel relative differential characters]
\label{def:parallel-rel-diffchar}
    We define (Cheeger-Simons) \emph{parallel relative differential characters} to be
the elements of the group
     \begin{equation} \widehat{H}^k_\sslash(\man,\subman;\mathbb{Z})\defeq \{h\in \hom(Z_{k-1}^\sslash(\man,\subman;\mathbb{Z}),\unit)\,|\, h\circ \partial \in \Omega^k_\sslash(\man,\subman)\}, \end{equation}
 where the last condition means that there exists $F\in \Omega^k_\sslash(\man,\subman)$ such that for all $c\in C_{k}^\sslash(\man,\subman;\mathbb{Z})$ 
 \begin{equation} h(\partial c)=\exp\left(2\pi i \int_c F\right); \end{equation}
$F$ is the \emph{curvature} of $h$, and is denoted as $\curv(h)$.
\end{definition}

The relation with relative differential characters is clarified in \cite[Thm. 17]{Bar-book}, where it is shown that for $k\geq 2$ \begin{equation} \widehat{H}^k_\sslash(\man,\subman;\mathbb{Z})\cong \{h\in\widehat{H}^k(\man,\subman;\mathbb{Z})\,|\,\cov h=0\}. \end{equation} As a consequence of this, it can be seen that parallel relative differential characters are in 1-1 correspondence with isomorphism classes of principal $\unit$-bundles with connection which are flat and trivial at $\subman$,
so that vector fields on $\subman$ get parallel transported on $\subman$ by the connection, motivating the choice of the attribute ``parallel''.
Moreover, as for $\widehat{H}^k(\man,\subman;\mathbb{Z})$, the group $\widehat{H}^k_\sslash(\man,\subman;\mathbb{Z})$ fits in the a commutative diagram similar to \eqref{commutativediag-degreek-relative}.

Referring to Remark \ref{rmk:phys-role-rel-diffchar}, one can see that parallel relative differential characters are a good model for (higher) $\unit$-gauge fields which are \emph{pure gauge} in the subregion $\subman$, which in physics jargon means that the connection acts trivially. In particular, these have been used in \cite{diffchar-compactsupport} to define a notion of \emph{differential characters with compact support}. We will make extensive use of that construction, which we recall in Section \ref{sec:observables}.

\section{Space of field configurations}
\label{sec:fieldconfigs}
\subsection{Topology on the space of differential characters}
\label{sec:topology}
As commented in Remarks \ref{rmk:phys-role-diffchar}, \ref{rmk:phys-role-rel-diffchar}, differential characters are good candidates to describe the orbit space of (higher) $\unit$-gauge theories. From now on, unless specified, we work under the assumption $k\geq 2$, to ensure that the covariant derivative is uniquely defined. In particular, in degree $k=2$, this corresponds to the theory of \emph{pre-quantised} electromagnetism. 
We first clarify the meaning of pre-quantised, focusing on the case $k=2$. 

Classical electromagnetism is a theory of the electric and magnetic fields $\Vec{E}$, $\Vec{B}$: these are unified in the relativistic setting in the Faraday tensor $F\in\Omega^2(\man)$, so that classical electromagnetism is a theory of differential forms of degree 2. Moreover, Bianchi identity states that $\di F=0$, and from Stokes's theorem for all $S=\partial B$ for some $B\in C_3(\man;\integ)$, $\int_{\partial B} F=0$. 

As argued in Remark \ref{rmk:phys-role-diffchar}, the Faraday tensor associated to a differential character $h\in \widehat{H}^2(\man;\integ)$ is its curvature form $\curv h\in\Omega^2_\integ(\man)$, which differs from the classical theory as it has quantised (and possibly non-zero) integer periods: $\int_S\curv h\in\integ$ for all $S\in Z_2(\man;\integ)$, \ie all closed surfaces. This is the first instance of pre-quantisation: we allow for the existence of magnetic monopoles supported \emph{outside of $\man$}, in the sense that only their magnetic field lives in $\man$. As predicted by Dirac's charge quantisation argument, see \cite{Dirac1931}, their charge is quantised.

Moreover, the celebrated \emph{Aharonov-Bohm effect}, \cf \cite{Aharonov1959}, highlights how the space of differential forms $\Omega^2(\man)$ (and $\Omega^2_\integ(\man)$) is not sufficient to describe the physics of electromagnetism, if one wishes to maintain a principle of locality of interactions. Indeed, there are non-trivial observables in the quantum theory of a charged particle moving in a (classical) electromagnetic background with $F=0$ in $\man$ (\ie $\Vec{E}=\Vec{B}=0$). From the point of view of differential cohomology, this suggests that there is physical information in the kernel of the curvature map. 

Both Dirac's quantisation argument and the Aharonov-Bohm effect arise from the same assumption that the wave function of an electrically charged quantum test-particle experiences a phase shift, when moving in an electromagnetic background, equal to the holonomy of the corresponding electromagnetic $\unit$-bundle along the particle's path. Thus, we say that \emph{pre-quantised} electromagnetism is the theory of classical electromagnetism \emph{as seen by an (electrically charged) quantum probe}\footnote{The quantum nature of the probe is not strictly necessary, as this effect is experienced also by a classical charged field. The crucial requirement is that the probe is able to \emph{self-interfere}. An instance of this for a classical system is an analogue of the Aharonov-Bohm effect in General Relativity, \cf \cite{ab-effect-GR}, where the probe is a (classical) light wave.}.

The discussion above justifies the choice of $\widehat{H}^k(\man;\integ)$ as the space of field configurations of pre-quantised (higher) $\unit$-gauge theory; we define $\mathfrak{C}(\man)\defeq \widehat{H}^k(\man;\integ)$ and $\mathfrak{C}(\man,\subman)\defeq \widehat{H}^k(\man,\subman;\integ)$.

We now endow the space of differential characters with a topology. The approach of \cite[App. A]{Becker_2017} applies verbatim to the relative case. This consists in equipping $\widehat{H}^k(\man;\integ)$ with an abelian Fr\'echet-Lie group structure.
Note first that $\mathfrak{C}(\man)$ is a disjoint union of torsors for the abelian Fr\'echet-Lie group $\Omega^{k-1}(\man)/\Omega^{k-1}_\integ(\man)$. Indeed, using the fact that the map $\charcl$ is surjective, let $c\in H^k(\man;\integ)$ and let $\mathfrak{C}[c](\man)\defeq \charcl^{-1}c$, so that \begin{equation} \label{eq:def-sectors-fieldconfig}\mathfrak{C}(\man)=\bigsqcup_{c\in H^k(\man;\integ)}\mathfrak{C}[c](\man). \end{equation}  Then, fixing a reference point $h_0^c\in\mathfrak{C}[c](\man)$, for any $h\in \mathfrak{C}[c](\man)$
\begin{equation} h=h_0^c+\iota[\alpha],\quad[\alpha]\in \Omega^{k-1}(\man)/\Omega^{k-1}_\integ(\man). \end{equation}
Indeed, by definition $\charcl(h-h_0^c)=\charcl(h)-\charcl(h_0^c)$, hence $\charcl(h-h_0^c)=0$ so that $h-h_0^c$ is a topologically trivial character. Hence, every sector $\mathfrak{C}[c](\man)$ is a torsor for the Fr\'echet (abelian-Lie group) manifold $\Omega^{k-1}(\man)/\Omega^{k-1}_\integ(\man)$, and endow it with the final topology with respect to the map $q_{h_0^c}:\Omega^{k-1}(\man)/\Omega^{k-1}_\integ(\man)\rightarrow \mathfrak{C}[c](\man)$ defined as $q_{h_0^c}[\alpha]\defeq h_0^c+\iota[\alpha]$. 
Finally, we endow $\mathfrak{C}(\man)$ with the disjoint union topology.
The construction extends straightforwardly to the space $\mathfrak{C}(\man,\subman)$. 

We define the tangent space of $\mathfrak{C}(\man,\subman)$ using the notion of the \emph{kinematical tangent space} for infinite dimensional Fr\'echet manifolds, \cf \cite{Kriegl1997-convenientsetting}, which in this case is
\begin{equation}
    \label{eq:tangentspace-diffchar}
    T\mathfrak{C}(\man,\subman)\cong \mathfrak{C}(\man,\subman)\times \Omega^{k-1}(\man,\subman)/\di \Omega^{k-2}(\man,\subman).
\end{equation}
\begin{remark}[Physical significance of different sectors] 
    In degree $k=2$, the decomposition of $\mathfrak{C}(\man)$ into a disjoint union of sectors $\mathfrak{C}[c](\man)$, with $c\in H^2(\man;\integ)$, can be interpreted as sectors with different \emph{magnetic monopole} content, as exemplified in treatments of Dirac's monopole, \cf \cite[\S VII]{Brylinski-loopspaces}.
\end{remark}
We now introduce a notion of Bastiani derivation on the space of field configurations: to do so, we employ the definition of the functional derivative introduced in \cite[Def. 5.1]{Becker_2017}.
\begin{definition}[Functional derivative on $\mathfrak{C}(\man)$]
\label{def:functional-derivative}
    Let $F:\mathfrak{C}(\man)\rightarrow \co$ be a functional on field space $\mathfrak{C}(\man)$. We define $n$-th functional derivative $F^{(n)}:\mathfrak{C}(\man)\times  \Omega^{k-1}(\man)/\di\Omega^{k-2}(\man)\times \ldots\times  \Omega^{k-1}(\man)/\di\Omega^{k-2}(\man)\rightarrow \co $ the map, if it exists, such that
    \begin{equation} \langle F^{(n)}(h),[\alpha_1]\otimes\ldots\otimes[\alpha_n]\rangle\defeq \left.\frac{\di^n}{\di\lambda_1\ldots \di\lambda_n}\right|_{\lambda_1=\ldots=\lambda_n=0} F(h+\iota[\lambda_1\alpha_1]+\ldots+\iota[\lambda_n\alpha_n]). \end{equation}
   Using the relative version of the spaces above, we get a similar definition for the functional derivative of a functional $F:\mathfrak{C}(\man,\subman)\rightarrow \co$.
\end{definition}
\subsection{Gauge transformations and symmetries}
\label{sec:gauge-transf}
Before introducing an action functional for differential characters and setting their dynamics, we want to comment on the implications of the choice of $\mathfrak{C}(\man,\subman)$ as the space of field configurations. Indeed, the quotient with respect to $\di\Omega^{k-2}(\man,\subman)$ in the kinematical tangent space \eqref{eq:tangentspace-diffchar} implies that vector fields of the form $h\mapsto (h,\iota(\di\Omega^{k-2}(\man,\subman))$ are trivial. These, in the usual formulation of gauge theories in terms of connections on a principal bundle, are commonly known as \emph{gauge transformations}. In our construction, the space of field configurations $\mathfrak{C}(\man,\subman)$ is gauge invariant from the onset, according to the formulation of gauge theory with respect to holonomies, first explored in \cite{Mandelstam1962}, \cf the review \cite{Loll1992} and  \cite{Healey:2005zz} for a philosophical perspective on the holonomy formalism.
To make this precise, we give the following definition.
\begin{definition}[Gauge transformations]
\label{def:small-gauge}
    Let $h\in\mathfrak{C}(\man,\subman)$, $(\Lambda,\nu)\in\Omega^{k-2}(\man,\subman)$ and $\alpha \in \Omega^{k-1}_\integ(\man,\subman)$, with $0\neq [\alpha]_{\textnormal{dR}}\in H^{k-1}_{\textnormal{dR}} (\man,\subman)$. We say that $h\mapsto h+\iota[\di(\Lambda,\nu)]$ is a \emph{small gauge transformation}.
    We say that $h\mapsto h+\iota[\alpha]$ is a \emph{not connected to the identity (n.c.I) gauge transformation}\footnote{In the literature, the attribute ``not connected to the identity'' is sometimes replaced with ``large'': here, to avoid confusion, we won't adopt this term.}.
\end{definition}
 Since both transformations belong to the image under $\iota$ of $\Omega_\integ^{k-1}(\man,\subman)$, they leave $h$ invariant. In this setting, we consider them on the same footing: in other cases, as non-abelian Yang-Mills, the latter give rise to topological effects such as \emph{instantons}, see \cite[\S 23]{Weinberg:1996kr}.

A second kind of ``gauge transformations'' usually discussed in the literature on gauge theory on spacetimes with a boundary are the so-called \emph{boundary transformations}\footnote{These types of transformation are sometimes denoted as \emph{large gauge transformations} (as opposed to small) or, in the quantum reference frames literature, as \emph{frame re-orientation}. To avoid confusion, we won't adopt these terms.}. These are understood as analogues of small gauge transformations, but with the distinction that they do not vanish at the boundary of the spacetime. An adapted version of them can be given in this context by transforming only one of the relative components of a field configuration, where we distinguish two kinds of them.
\begin{definition}[Boundary transformations]
\label{def:large-gauge}
    Let $h\in\mathfrak{C}(\man,\subman)$ and $\Lambda\in\Omega^{k-2}(\man)$, with $i^\ast \di\Lambda\neq 0$. We say that $h\mapsto h+\iota[\di\Lambda,0]$ is a \emph{boundary (exact) transformation}\footnote{The same transformation can be written, via a small gauge transformation, as $h\mapsto h+\iota[0,-i^\ast\Lambda]$.}. 

    Let $\alpha\in\Omega^{k-1}(\man)$ be closed, such that $0\neq [\alpha]_{\textnormal{dR}}\in H^{k-1}_{\textnormal{dR}}(\man)$, $0\neq [i^\ast\alpha]_{\textnormal{dR}}\in H^{k-1}_{\textnormal{dR}}(\subman)$\footnote{If $i^\ast\alpha=\di\theta$ is exact, then $\iota[\alpha,0]=\iota[\alpha,\theta]+\iota[0,-\theta]$ is a flat transformation, \cf Definition \ref{def:flat-transf}, followed by a boundary (exact) transformation.} and $(\alpha,0)\notin \Omega^{k-1}_\integ(\man,\subman)$, \ie with non-integer period: we say that $h\mapsto h+\iota[\alpha,0]$ is a \emph{boundary (closed) transformation}.
\end{definition}
The curvature and covariant derivative, under boundary transformations, transform as
\begin{equation}
    \begin{aligned}
        &\curv(h+\iota[\di\Lambda,0])=\curv h,\\
        &\cov(h+\iota[\di\Lambda,0])=\cov h+i^\ast \di\Lambda,
    \end{aligned}\quad\quad
\begin{aligned}
    &\curv(h+\iota[\alpha,0])=\curv h,\\
    &\cov(h+\iota[\alpha,0])=\cov h+i^\ast \alpha
\end{aligned}
\end{equation}
so that the covariant derivative is not invariant under boundary transformations. We will discuss in the next section the role of these.

Eventually, we introduce a third kind of  transformations, which we dub \emph{flat transformations}:
\begin{definition}[Flat transformations]\label{def:flat-transf}
    Let $h\in\mathfrak{C}(\man,\subman)$ and $\Phi\in H^{k-1}(\man,\subman;\unit)$. We say that $h\mapsto h+\kappa(\Phi)$ is a \emph{flat transformation}. We can identify two subclasses of flat transformations. From the exact sequence \eqref{eq:longexact-cohomology-relative}, defining the groups $G_\subman\defeq H^{k-2}(\subman;\unit)/\ima i^\ast$ and $G_\man\defeq\ker i^\ast$, we get the short exact sequence
    \begin{equation}
    \label{eq:short-seq-flat-transf}
        \begin{tikzcd}
   0 \arrow[r,"i^\ast"] & G_\subman \arrow[r,"\pi_2^\ast"] & H^{k-1}(\man,\subman;\unit) \arrow[r,"i_1^\ast"] & G_\man \arrow[r,"i^\ast"] & 0.
    \end{tikzcd} 
\end{equation}
If the sequence splits by a homomorphism $s:G_\man\rightarrow H^{k-1}(\man,\subman;\unit)$ with $i_1^\ast\circ s=\mathbb{I}$, the group of flat transformations is decomposed in $\kappa(\pi_2^\ast G_\subman\oplus s G_\man)$.
    
\end{definition}
Flat transformations, by definition, leave the curvature and the covariant derivative invariant: 
\begin{equation}
    \begin{aligned}
        &\curv(h+\kappa(\Phi))=\curv h,\\
        &\cov(h+\kappa(\Phi))=\cov h.
    \end{aligned}
\end{equation}
We comment on the interplay between torsion and flat transformations.
\begin{remark}[Topologically non-trivial flat transformations]
\label{rmk:torsion-flat-transf}
    If $H^k_{\textnormal{tor}}(\man,\subman;\integ)\neq 0$, there exists some $\Phi_{\textnormal{tor}}\in H^{k-1}(\man,\subman;\unit)$ such that $\charcl\kappa(\Phi_{\textnormal{tor}})\neq 0$. This way, transformations by configurations with non-trivial characteristic class change the topological sector as \begin{equation}
        \charcl(h+\kappa(\Phi_{\textnormal{tor}}))=\charcl h+\charcl \kappa(\Phi_{\textnormal{tor}}), 
    \end{equation} 
    so that these are not infinitesimal transformations. For this reason, we restrict our attention to one-parameter groups of flat transformations, generated by classes in $H^{k-1}(\man,\subman;\re)$; at finite parameter they lie in $\ima{\kappa}\cap \ker \charcl$. 
\end{remark}

     Both boundary and flat transformations are usually not considered ``gauge'' in the proper sense as, depending on the setting, they can be symmetries with associated conserved charges through Noether's theorem. 
     In the following sections, we will address their role, showing that the latter are symmetries for a suitably defined action functional, making contact with the notion of \emph{higher form/generalised symmetries},  \cf \cite{Gaiotto_2015}.

   We work out an example where both boundary transformations and flat transformations are not trivial and comment on their physical interpretation. 
 \begin{example}[$2$-torus with two boundary components]
     Let $k=2$ and $\man=\Sigma\times \re$ with $\Sigma\defeq 
     \mathbb{T}^2\setminus (\mathbb{D}^2\sqcup \mathbb{D}^2)$, \ie a 2-dimensional torus with two boundary components ${\subman_{\Sigma}}_{1,2}=\mathbb{S}^1$, and $\subman=({\subman_{\Sigma}}_1\sqcup {\subman_{\Sigma}}_2)\times \re$. The manifold $\Sigma$ is represented in Figure \ref{fig:torus}.
     \begin{figure}[h]
\centering
\includegraphics[width=0.4\linewidth]{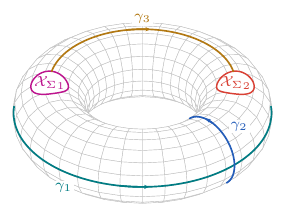}
\caption{Manifold $\Sigma$. The cycles $\gamma_i$ are representatives of elements of $H_1(\Sigma,\partial\Sigma;\integ)$.}
\label{fig:torus}
\end{figure}

From the fact that $\re$ is contractible, by homotopy invariance $H_k(\man;\integ)\simeq H_k(\Sigma;\integ)$ (and the same holds for cohomology and their relative version). From the exact sequence \eqref{eq:longexact-cohomology-relative}, we get $H^1(\man,\subman;\unit)=\unit^3$, so that the short exact sequence \eqref{eq:short-seq-flat-transf} is 
\begin{equation}
        \begin{tikzcd}
   0 \arrow[r] & \unit \arrow[r,"\pi_2^\ast"] & \unit^3 \arrow[r,"i_1^\ast"] & \unit^2 \arrow[r] & 0,
    \end{tikzcd} 
\end{equation}
that splits non-canonically, distinguishing the bulk cycles $[\gamma_1], [\gamma_2]$ from the relative cycle $[\gamma_3]$, as $\unit^3=\unit^2\oplus \unit$. 

Let $(\theta_1,\theta_2,\theta_3)\in (\re/\integ)^3$: we get the following flat transformations, \cf Definition \ref{def:flat-transf}:
\begin{enumerate}
    \item[(]  \!\!\!$G_\man$). Let $A_j\in H^1_{\textnormal{dR}}(\man)$, $i^\ast_1 A_j=i^\ast_2 A_j=0$ with $j=1,2$ such that 
    \begin{equation}
       \int_{[\gamma_i]}A_j=\delta_{ij}\theta_j,\quad i=1,2,3.
    \end{equation}
    Then, $h\mapsto h+\iota[A_j,0]$ is a flat transformation. Physically, it corresponds to prescribing a magnetic flux, inducing an Aharonov-Bohm phase, through a line linking loops homologous to $[\gamma_j]$.
    \item[(]  \!\!\!$G_\subman$). Let $\Lambda\in H^0_{\textnormal{dR}}(\subman)$ such that 
    \begin{equation}
        \Lambda|_{\subman_2}-\Lambda|_{\subman_1}=\theta_3.
    \end{equation}
    Then, $h\mapsto h+\iota[0,i^\ast\Lambda]$ is a flat transformation. Physically, it corresponds to shifting the global phase of edge modes at $\subman_1$ relative to $\subman_2$ (or vice versa)\footnote{This transformation can be thought of as an analogue of the celebrated \emph{Josephson effect}, \cf \cite{Josephson1962}.}.   
\end{enumerate}
In addition to these, we also have the following boundary transformations, \cf Definition \ref{def:large-gauge}:
\begin{enumerate}
   \item[(]  \!\!\!Boundary exact). Let $\Lambda_j\in\Omega^{0}(\subman_j)$, with $\di\Lambda_j\neq 0$. Then, $h\mapsto h+\iota[0,\Lambda_j]$ is a boundary transformation. Physically, it corresponds to changing the local phase of edge modes at $\subman_j$.

    \item[(]  \!\!\!Boundary closed).  Let $A_3\in\Omega^{1}(\man)$ closed, such that $\exp(2\pi i\int_{z}A_3)\neq 1$ on a boundary cycle $z\in Z_1(\subman_1;\integ)$, $[z]\neq 0$. Then, $h\mapsto h+\iota[A_3,0]$ is a boundary transformation. Physically, it corresponds to prescribing a magnetic flux, inducing an Aharonov-Bohm phase, through a line linking loops homologous to ${\subman_{\Sigma}}_{1,2}$.
\end{enumerate}

 \end{example}

\subsection{Space of field configurations}
\label{sec:action}
Let $\man$ be an $n$-dimensional smooth manifold of finite-type, \ie that admits a finite good cover, with a boundary $\partial \man$ and an embedding $i:\partial\man\rightarrow \man$. Endowing $\man$ with a Lorenzian metric $g$ with signature $(-,+,\ldots,+)$, we assume that $(\man,g)$ is a globally hyperbolic spacetime with a timelike boundary, \cf \cite{AkHau2020}. Let $\subman\subseteq \partial\man$ be a properly embedded submanifold, whose embedding we denote (with a slight abuse of notation) as $i:\subman\rightarrow \man$. We assume $\subman$ to be a globally hyperbolic manifold with a timelike boundary $\partial\subman$.
In light of the relation of (relative) differential characters of degree 2 with $\unit$-bundles with connections, we wish to give a definition of the space of (off-shell) field configurations of electromagnetism with respect to the space of (relative) differential characters of degree $2$. We formulate an ansatz for a free action functional on the space of relative differential characters. Moreover, we extend the treatment to arbitrary degree $k$. 

Let $h\in \widehat{H}^k(\man,\subman;\mathbb{Z})$: we define
\begin{equation}
    \label{eq:def-action}
    S(h)\defeq \frac{1}{2}\int_\man\curv h \wedge \ast \curv h+\frac{1}{2}c_\partial\int_\subman\cov h \wedge \hodge{\subman} \cov h,
\end{equation}
where $c_\partial\in\re$ is a coupling constant (with unit dimension of inverse of length). For non-compact $\man$ the action is formal; only its variation in compactly
supported directions is used.
For topologically trivial relative differential characters of degree $k=2$, and $\subman=\partial\man$ with $\partial\man$ timelike, the action \eqref{eq:def-action} is the one studied in \cite[Eq. (2.8)]{homolog-edgemodes}, physically motivated as a model for electromagnetism on spacetimes with boundaries whose configuration space is enriched by edge modes degrees of freedom $\varphi$ on $\partial\man$.

To state the boundary equations we use the following notation. For $\omega\in\Omega^p(\man)$, we define its \emph{normal component} at $\subman$ as
\begin{equation}
    \label{eq:def-normal-component}
    \nor{\subman}\omega\defeq i^\ast\iota_{n}\omega\in\Omega^{p-1}(\subman),
\end{equation}
where $i:\subman\hookrightarrow\man$ is the inclusion, $n$ is the outward unit normal vector field of $\partial\man$, and $\iota_n$ denotes the interior product (contraction) with $n$. Analogously, for $\theta\in\Omega^p(\subman)$, $\nor{\partial\subman}\theta\in\Omega^{p-1}(\partial\subman)$ denotes the normal component at $\partial\subman$, defined with respect to the outward unit normal of $\partial\subman$ in $\subman$ for the induced metric. We write $n_\mu$ for the components of $n$ with the index lowered by the metric.

Taking the variation of the action functional of \eqref{eq:def-action} in a direction $[\alpha,\psi]\in\Omega^{k-1}_c(\man,\subman)/\di\Omega^{k-2}_{c}(\man,\subman)$ and imposing Hamilton principle,
\begin{equation} \langle S^{(1)}(h),[\alpha,\psi]\rangle\overset{!}{=}0\quad\forall [\alpha,\psi]\in\Omega^{k-1}_c(\man,\subman)/\di\Omega^{k-2}_{c}(\man,\subman), \end{equation}
we get the equations of motion:
\begin{equation}
       \left\{ \begin{aligned}  \label{eq:eom}
    &\codi \curv h=0 \quad &\textnormal{in}\;\man,\\
   &\begin{aligned}
        &c_\partial\codi_\subman \cov h=0,\\
        &\nor{\subman} \curv h + c_\partial \cov h=0,
    \end{aligned}
    \quad &\textnormal{at}\;\subman,\\
    &c_\partial \nor{\partial\subman}\cov h=0\quad &\textnormal{at}\;\partial\subman.
    \end{aligned} \right.
           \end{equation}
The first equation is (a generalisation to the case of arbitrary $k$ of) the usual source-free Maxwell equation for the $k$-form Faraday tensor in $\man$, while the second is the dynamics associated with the region $\subman$, supplemented with a compatibility condition with the curvature form at $\subman$ and a normality condition whenever $\partial\subman\neq \emptyset$. For this reason, \eqref{eq:eom} represents the prescription of boundary conditions at $\subman$, that we can understand as a Robin boundary condition for $h$. We comment below on the extension of this to a boundary condition on the whole $\partial \man$.

Boundary conditions compatible with edge mode degrees of freedom have also been considered in other works, most notably \cite[Eq. 1.8]{Donnelly_edgemodes}, \cite{homolog-edgemodes}, \cite[Tab 5.1]{Araujo_Regado_2025} (\emph{soft boundary conditions}) and \cite[Eq. 2.12]{Ball_2024} (\emph{dynamical edge modes boundary conditions}).
Our boundary conditions \eqref{eq:eom} generalise those of \cite{Donnelly_edgemodes}, \cite{homolog-edgemodes} to the case of possibly non-trivial $\unit$-bundles and higher degree $k$, without requiring the non-covariant splitting used in \cite{Ball_2024}, \cite{Araujo_Regado_2025}. For these reasons, we dub \eqref{eq:eom} as \emph{relative dynamical edge modes} boundary conditions (rDEM). In Remark \ref{rmk:flat-transf-sym-conservedcharge}, we will show some physical consequences of the choice of rDEM boundary conditions.  

We now give a definition for the space of field configurations:
\begin{definition}[Space of field configurations]
\label{def:fieldconfigs}
    We define the space of off-shell field configurations on a spacetime $\man$ as \begin{equation} \mathfrak{C}(\man)\defeq \widehat{H}^k(\man;\integ). \end{equation}

    Let $\subman\subseteq \partial\man$ be a gluing interface. We define the space of off-shell configurations on $(\man,\subman)$ \begin{equation} \mathfrak{C}(\man,\subman)\defeq  \widehat{H}^k(\man,\subman;\integ), \end{equation}
   and the space of off-shell \emph{dynamical edge modes field configurations} \begin{equation} \mathfrak{C}_{\textnormal{rDEM}}(\man,\subman)\defeq \{h\in\widehat{H}^k(\man,\subman;\integ)\,|\,\nor{\subman} \curv h + c_\partial \cov h=0,\;c_\partial\nor{\partial\subman}\cov h=0\}. \end{equation}
    Analogously, we denote $\mathfrak{C}_{sol}(\man)$ and $\mathfrak{C}_{sol}(\man,\subman)$ their on-shell counterparts, \ie satisfying the relevant equations of motion.
    We endow $\mathfrak{C}(\man)$, $\mathfrak{C}(\man,\subman)$ and their on-shell analogues with the topology constructed in the previous section.
\end{definition} 

\begin{remark}[Perfectly electric/magnetic conducting boundary conditions]
\label{rmk:PMC-PEC-bcs}
    We have highlighted that the boundary condition \eqref{eq:eom} is of the Robin type. The value of the coupling constant $c_\partial$ interpolates between boundary conditions of Neumann and Dirichlet type. More explicitly, let $h\in\widehat{H}^k(\man,\subman;\integ)$. If $c_\partial=0$, varying the action \eqref{eq:def-action} we get the boundary condition
    \begin{equation}
        \label{eq:PMC-bc}
        \hspace{1cm}\nor{\subman} \curv h=0\quad \textnormal{at}\;\subman.\hspace{3cm}\textnormal{(PMC)}
    \end{equation}
    
    On the other hand, consider the closure condition $i^\ast \curv h=\di\cov h$ on $\subman$. If $c_\partial=\infty$, for the action \eqref{eq:def-action} to be well-defined, we impose $\cov h=0$, \ie that $h\in \widehat{H}^k_\sslash(\man,\subman;\integ)$, \cf Definition \ref{def:parallel-rel-diffchar}. Hence, the boundary condition implied by the closure condition is 
    \begin{equation}
        \label{eq:PEC-bc}
       \cov h=0 \Rightarrow  i^\ast \curv h=0\quad \textnormal{at}\;\subman.\hspace{2cm} \textnormal{(PEC)}
    \end{equation}
    For $k=2$, if $\subman$ is \emph{standard static}, we can decompose the Faraday tensor into electric and magnetic components, so that \eqref{eq:PMC-bc} implies that $E_\perp=B_\sslash=0$ on $\subman$, while \eqref{eq:PEC-bc} that $E_\sslash=B_\perp=0$ on $\subman$. For this reason, in the literature on electromagnetism these are known, respectively, as \emph{perfectly magnetic/electric conducting boundary conditions} (PMC/PEC).
\end{remark}
Since the choice $c_\partial=0$ corresponds to perfectly magnetic conducting boundary conditions, when $\partial\subman\neq \emptyset$ the rDEM boundary conditions tacitly imply that on the complement $\subman'\defeq \partial\man\setminus \subman$ the field satisfy PMC boundary conditions.
Indeed, taking variations of the action \eqref{eq:def-action}  in a direction $\iota[\tilde{\alpha},\tilde{\psi}]$  extended to the whole $\partial\man$, \ie $[\tilde{\alpha},\tilde{\psi}]\in\Omega^{k-1}_c(\man,\partial\man)/\di\Omega^{k-2}_{c}(\man,\partial\man)$, we get the equations of motion
\begin{equation}
       \left\{ \begin{aligned}  \label{eq:extension-PMC}
    &\codi \curv h=0 \quad &\textnormal{in}\;\man,\\
   &\begin{aligned}
        &c_\partial\codi_\subman \cov h=0,\\
        &\nor{\subman} \curv h + c_\partial \cov h=0,
    \end{aligned}
    \quad &\textnormal{at}\;\subman,\\
    &\nor{\subman'} \curv h =0\quad &\textnormal{at}\;\subman',
    \end{aligned} \right.
           \end{equation}
where the condition $c_\partial \nor{\partial\subman}\cov h=0$ is implied by consistency of the boundary equations at $\partial\subman=\partial\subman'$.

Before proceeding, we clarify the role of edge mode degrees of freedom.
\begin{remark}[Role of edge modes degrees of freedom]
\label{rmk:edgemodes-trivialisation}
    As we discussed above, in the case $k=2$ adding a boundary contribution in the action \eqref{eq:def-action} corresponds to enriching the degrees of freedom of electromagnetism with edge modes: for topologically trivial configurations $\cov \iota[A,\varphi]=i^\ast A-d\varphi$, where $\varphi\in \Omega^0(\subman)$ plays the role of the edge mode. Recalling that the space $\mathfrak{C}(\man,\subman)$ is isomorphic to the space of principal $\unit$-bundles with chosen trivialisation of the connection on $\subman$, edge modes have the same role as in \cite{Donnelly_edgemodes}, understood by the authors as trivialisations of the bundle. Hence, from a geometrical point of view, edge modes are not added ad hoc, but are a direct consequence of the hypothesis that the bundle is trivial on $\subman$. As we will show in Theorem \ref{theo:gluing-fieldconfig}, the triviality of the bundle at $\subman$ is not a mere simplifying choice, but rather a necessary condition to solve the gluing problem. In the case of general degree $k$, we will still dub as edge modes the degrees of freedom at $\subman$.
\end{remark}
We can now comment, as anticipated in the previous section, on the role of flat transformations as per Definition \ref{def:flat-transf}.
\begin{remark}[Flat transformations and rDEM boundary conditions]
\label{rmk:flat-transf-sym}
Let $h\in \mathfrak{C}_{sol}(\man,\subman)$ be a field configuration. The flat transformation $h\mapsto h+\kappa(\Phi)$, \cf Definition \ref{def:flat-transf}, for $\Phi\in H^{k-1}(\man,\subman;\unit)$, is a (off-shell) symmetry of the action, \ie $S(h+\kappa(\Phi))=S(h)$. Suppose that\footnote{In the case $H^k_{\textnormal{tor}}(\man,\subman;\integ)=0$, this is true for all $\Phi$.} $\kappa(\Phi)\in \ima{\iota}$, \ie $\kappa(\Phi)=\iota[(A_\Phi,\varphi_\Phi)]$: such a vector field is a symmetry of the theory. We stress that any theory whose action is defined in terms of $(\curv h,\cov h)$ has flat transformations as symmetries.
\end{remark}
On the other hand, boundary transformations in the sense of Definition \ref{def:large-gauge} are not off-shell symmetries of the action.
\begin{remark}[Boundary transformations and rDEM boundary conditions]
    \label{rmk:large-gauge-notsym}
    Let $h\in\mathfrak{C}_{sol}(\man,\subman)$ be a field configuration. The boundary transformation $h\mapsto h+\iota[\di\Lambda,0]$, \cf Definition \ref{def:large-gauge}, is not an off-shell symmetry of the action, as the rDEM boundary conditions transform as
    \begin{equation}
\label{eq:rDEM-transf-largegauge}
   \left\{\begin{aligned}
       &\begin{aligned}
        &c_\partial\codi_\subman \cov h=0\\
        &\nor{\subman} \curv h + c_\partial \cov h=0
    \end{aligned}
    &\quad \textnormal{at}\;\subman,\\
    &\nor{\partial\subman}\cov h=0&\quad \textnormal{at}\;\partial\subman,
   \end{aligned}\right. \;\xrightarrow{\;h\mapsto h+\iota[\di\Lambda,0]\;}\; 
    \left\{\begin{aligned}
       &\begin{aligned}
        &c_\partial(\codi_\subman \cov h+\codi_\subman\di i^\ast \Lambda)=0\\
        &\nor{\subman} \curv h + c_\partial (\cov h+i^\ast\di\Lambda)=0
    \end{aligned}
    &\quad \textnormal{at}\;\subman,\\
    &\nor{\partial\subman}\cov h+\nor{\partial\subman}\di\Lambda=0&\quad \textnormal{at}\;\partial\subman,
   \end{aligned}\right.
\end{equation}
    Following the nomenclature introduced in \cite[Sec. 2.6]{Carrozza_2022}, we can understand boundary transformations as \emph{meta-symmetries}, mapping the space $\mathfrak{C}_{sol}(\man,\subman)$ to the space of solutions to the equation of motion \eqref{eq:eom} with boundary conditions given by the right-hand side of \eqref{eq:rDEM-transf-largegauge}. Only in the case of $c_\partial=0$, that corresponds to PMC boundary condition (\cf Remark \ref{rmk:PMC-PEC-bcs}), boundary transformations are symmetries; however, as highlighted in \cite{Ball_2024}, these do not give rise to any conserved charge, as symplectically trivial (more on this in Section \ref{sec:sympl-struct}).
\end{remark}

Lastly, we derive the edge modes' contribution to the stress-energy tensor.
\begin{remark}[Contribution of $\cov h$ to the stress-energy tensor]
Computing the variation of the action by a perturbation $g$ of the background metric $\overline{g}$ we get
\begin{equation}
    \begin{aligned}
        \langle& S_{\overline{g}}^{(1)}(h),g\rangle
        =-\frac{1}{2}\int_\man g^{\mu\nu}\left(\frac{1}{(k-1)!}\curv h_{\alpha_1\ldots \alpha_{k-1}\mu}\curv h^{\alpha_1\ldots \alpha_{k-1}}\,_\nu-\frac{1}{2k!}\overline{g}\,_{\mu\nu}\curv h\,_{\alpha_1\ldots \alpha_{k}}\curv h\,^{\alpha_1\ldots \alpha_k}\right)\di\mu_{\overline{g}} \\-&\frac{c_\partial}{2}\int_\subman g^{\mu\nu}\left(\frac{1}{(k-2)!}\cov h\,_{\alpha_1\ldots \alpha_{k-2}\mu} \cov h^{\alpha_1\ldots \alpha_{k-2}}\,_\nu -\frac{1}{2(k-1)!}\overline{g}_{\mu\nu}\cov h\,_{\alpha_1\ldots \alpha_{k-1}}\cov h\,^{\alpha_1\ldots \alpha_{k-1}}\right)\di\mu^\partial_{\overline{g}},
    \end{aligned}
\end{equation}
obtaining the (symmetric) \emph{stress-energy tensors}
\begin{equation} 
\begin{aligned}
    T_{\mu\nu}&\defeq \frac{1}{(k-1)!}\curv h_{\alpha_1\ldots \alpha_{k-1}\mu}\curv h^{\alpha_1\ldots \alpha_{k-1}}\,_\nu-\frac{1}{2k!}\overline{g}\,_{\mu\nu}\curv h\,_{\alpha_1\ldots \alpha_{k}}\curv h\,^{\alpha_1\ldots \alpha_k}, \\ t_{\mu\nu}&\defeq \frac{c_\partial}{(k-2)!}\cov h\,_{\alpha_1\ldots \alpha_{k-2}\mu} \cov h^{\alpha_1\ldots \alpha_{k-2}}\,_\nu -\frac{c_\partial}{2(k-1)!}\overline{g}_{\mu\nu}\cov h\,_{\alpha_1\ldots \alpha_{k-1}}\cov h\,^{\alpha_1\ldots \alpha_{k-1}}. 
    \end{aligned}
    \end{equation}
This means that the degrees of freedom associated to $\cov h$ contribute to the energy content of $\man$, keeping track of the energy flux at $\subman$. Indeed, on-shell of the boundary conditions \eqref{eq:eom}, we get
\begin{equation}
        \nabla_a^\subman t^a_{\;b}\approx n^\mu T_{\mu b},
\end{equation}
for $b$ tangent to $\subman$, with $\nabla^\subman$ the Levi-Civita connection of the induced metric.
\end{remark}

\subsection{Symplectic structure and conserved charges}
\label{sec:sympl-struct}
In this section, we endow $\mathfrak{C}_{sol}(\man,\subman)$ with a symplectic structure, using the covariant phase space formalism, \cf \cite{Harlow_2020} and compute the conserved charges associated with flat symmetries. 

Consider two spacelike caps $\Sigma_1,\,\Sigma_2$ bounding a slab $\man_{12}$ of $\man$. Denoting $\Sigma_{12}\defeq \Sigma_1\cup \Sigma_2$,
the boundary of $\man_{12}$ admits a decomposition into the timelike and spacelike components $\partial \man_{12}=\Sigma_{12}\cup\Gamma$, where $\Gamma$ is timelike, $\Sigma_{12}$ is spacelike, which meets at the corner $\Gamma\cap\Sigma_{12}=\partial\Sigma_{12}$, with the convention on the orientations $\partial\Sigma_{12}=-\partial\Gamma$. Let $\subman\subseteq \Gamma$ be a gluing subregion, with $\subman\cap\partial\Sigma_{12}\defeq \subman_{\Sigma_{12}}\neq \emptyset$. Let $h\in\mathfrak{C}_{sol}(\man,\subman)$, \cf Definition \ref{def:fieldconfigs}. 
For $(\alpha,\psi)\in\Omega^{k-1}(\man,\partial\man)$, we compute the functional derivative on $\man_{12}$
\begin{equation}
    \begin{aligned}
        \langle S^{(1)}(h),[\alpha,\psi]\rangle=(-1)^k\int_{\man_{12}}\!\!\!\!\alpha\wedge \di\ast\curv h+\int_{\partial\man_{12}}\!\!\!\!i^\ast\alpha\wedge i^\ast\ast\curv h+c_\partial \int_\subman( i^\ast\alpha-\di\psi)\wedge\hodge{\subman}\cov h.
    \end{aligned}
\end{equation}
Using the boundary conditions \eqref{eq:extension-PMC} and the equations of motion, we obtain 
\begin{equation}
    \begin{aligned}
        \langle S^{(1)}(h),[\alpha,\psi]\rangle-(-1)^k\int_{\man_{12}}\alpha\wedge \di\ast\curv h=\int_{\Sigma_{12}} i^\ast\alpha\wedge i^\ast\ast\curv h\\+
        \int_{\subman}(i^\ast \alpha-\di\psi)\wedge( i^\ast\ast\curv h+c_\partial\hodge{\subman}\cov h) +\di\psi \wedge i^\ast\ast\curv h\\=\int_{\Sigma_{12}} i^\ast\alpha\wedge i^\ast\ast\curv h+\int_{\subman}\di(\psi \wedge i^\ast\ast\curv h)-(-1)^{k}\psi\wedge \di i^\ast \ast\curv h\\\approx\int_{\Sigma_{12}} i^\ast\alpha\wedge i^\ast\ast\curv h-\int_{\subman_{\Sigma_{12}}}\psi \wedge i^\ast\ast\curv h,
    \end{aligned}
\end{equation}
which does not depend on the non-unique extension of $\cov h$.
Recapitulating, we have found that the solutions to the equations of motion \eqref{eq:eom} on $\man_{12}$ leave the action stationary up to terms which are localised at the spacelike boundaries $\Sigma_{12}$ and corners $\subman_{\Sigma_{12}}$,  \ie
\begin{equation}
\label{eq:presymplectic-potential}
        \langle S^{(1)}(h),[\alpha,\psi]\rangle\approx \int_{\Sigma_{12}} i^\ast\alpha\wedge i^\ast\ast\curv h-\int_{\subman_{\Sigma_{12}}}\psi \wedge i^\ast\ast\curv h.
\end{equation}
Choosing one boundary component of $\Sigma_{12}$, which from now on we just denote as $\Sigma$, this gives the (formal) 1-form $\Theta\in\Omega^1(\mathfrak{C}_{sol}(\man,\subman))$ known as \emph{pre-symplectic potential}: \begin{equation} \Theta_h([\alpha,\psi])=\int_{\Sigma}\theta_h([\alpha,\psi])\defeq \int_{\Sigma} i^\ast\alpha\wedge i^\ast\ast\curv h-\int_{\subman_\Sigma}\psi \wedge i^\ast\ast\curv h. \end{equation}
The exterior derivative of $\Theta$ on the space of field configurations gives the \emph{pre-symplectic 2-form} $\Omega\in\Omega^2(\mathfrak{C}_{sol}(\man,\subman))$: for $h\in \mathfrak{C}_{sol}(\man,\subman)$  and $[\alpha_1,\psi_1],\,[\alpha_2,\psi_2]\in T_h\mathfrak{C}_{sol}(\man,\subman)$ we get
\begin{equation}
    \begin{aligned}
    \label{eq:symplecticform-explicit}
        \Omega_h([\alpha_1,\psi_1],\,[\alpha_2,\psi_2])\defeq \langle\Theta_h^{(1)}([\alpha_2,\psi_2]),[\alpha_1,\psi_1]\rangle-\langle\Theta_h^{(1)}([\alpha_1,\psi_1]),[\alpha_2,\psi_2]\rangle&\\=\left.\frac{\di}{\di\lambda}\right|_{\lambda=0}\left(\Theta_{h+[\lambda(\alpha_1,\psi_1)]}([\alpha_2,\psi_2]) -\Theta_{h+\iota[\lambda(\alpha_2,\psi_2)]}(\iota[\alpha_1,\psi_1])\right)&\\=\int_{\Sigma} i^\ast\alpha_2\wedge i^\ast\ast \di\alpha_1- i^\ast\alpha_1\wedge i^\ast\ast \di\alpha_2-\int_{\subman_\Sigma}\psi_2 \wedge i^\ast\ast \di\alpha_1-\psi_1 \wedge i^\ast\ast \di\alpha_2,
    \end{aligned}
\end{equation}
which does not depend on the base point $h$ in field-space. In a short hand notation, 
\begin{equation}
    \label{eq:symplecticform}
    \Omega=\int_\Sigma \delta A\wedge \ast \di\delta A-\int_{\subman_\Sigma}\delta\varphi\wedge\ast \di \delta A.
\end{equation}

As highlighted in Section \ref{sec:gauge-transf}, field configurations are invariant under small gauge transformations from the outset. As a consequence, for $c_\partial\neq 0$, we expect the pre-symplectic structure that we have constructed to be weakly non-degenerate, \ie symplectic, although we do not prove it here.
On the other hand, in the case $c_\partial=0$ it is not, since the boundary transformations \ref{def:large-gauge} are symmetries, \cf Remark \ref{rmk:large-gauge-notsym} with trivial conserved charges, since 
\begin{equation}
\Theta_h([\di\Lambda,0])=\int_{\subman_\Sigma} i^\ast \Lambda\wedge \ast_\subman \nor{\subman} \curv h\overset{c_\partial=0}{\approx}0.
\end{equation}

We now discuss the role of flat transformations, \cf Definition \ref{def:flat-transf}. As commented in Remark \ref{rmk:flat-transf-sym}, these are off-shell symmetries of the action. Using this, we compute their conserved charges.\begin{remark}[Flat transformations and relative higher form symmetries] 
\label{rmk:flat-transf-sym-conservedcharge}
Let $\xi\in H^{k-1}(\man,\subman;\re)$
represented by a closed $(A_\xi,\varphi_\xi)\in\Omega^{k-1}(\man,\subman)$. The vector field $[A_\xi,\varphi_\xi]$ generates the one-parameter group of symmetries $h\mapsto h+\iota[\lambda(A_\xi,\varphi_\xi)]$, $\lambda\in\re$. As a consequence, by Noether's theorem, we get the conserved charge
    \begin{equation}
    \label{eq:conserved-charge-symplectic}
    \begin{aligned}
    Q_\xi(h)\defeq \Theta_h([A_\xi,\varphi_\xi])&=\int_\Sigma A_\xi\wedge \ast \curv h-\int_{\subman_\Sigma}\varphi_\xi \wedge \ast \curv h\\&\equiv\int_\Sigma A_\xi\wedge \ast \curv h+c_\partial \int_{\subman_\Sigma}\varphi_\xi \wedge \hodge{\subman} \cov h,
    \end{aligned}
    \end{equation} 
    which is independent of the representative $(A_\xi,\varphi_\xi)$ since on-shell of the equations of motion \eqref{eq:extension-PMC}, for $(\Lambda,\nu)\in\Omega^{k-2}(\man,\subman)$
     \begin{equation}
    \begin{aligned}
   \int_\Sigma \di\Lambda \wedge \ast \curv h-\int_{\subman_\Sigma}(i^\ast\Lambda-\di\nu) \wedge \ast \curv h\approx 0.
    \end{aligned}
    \end{equation}
   Note that for $\xi\in H^{k-1}_{\textnormal{free}}(\man,\subman;\integ)$, the flow at $\lambda=1$ is a n.c.I transformation, \cf Definition \ref{def:small-gauge}, \ie acts trivially on $\mathfrak{C}(\man,\subman)$; yet $Q_\xi$ is $\re$-valued and in general $Q_\xi\neq 0$. Charges are therefore labelled by $H^{k-1}(\man,\subman;\re)$ and not by elements of $H^{k-1}(\man,\subman;\unit)$.
   
 Conserved charges can be expressed in a way more suited for this setting as topological objects associated with sub-manifolds of $\man$. 
     This allows us to interpret the charge \eqref{eq:conserved-charge-symplectic} as arising from a relative version of the higher form symmetry for $k-1$-form electromagnetism introduced in \cite{Gaiotto_2015}. In order to do so, we restrict the analysis to the Cauchy surface $\Sigma$, with the crucial assumption that $\Sigma$ is compact\footnote{If $\Sigma$ is non-compact, Theorem \ref{thm:lefschetz} does not hold anymore, and one should take into account ``non-compactly supported flat symmetries''. We plan to do that in the future.}. Since $\man,\subman$ are globally hyperbolic, $(\man,\subman)\simeq (\Sigma\times \re, \subman_\Sigma\times \re)$, and by homotopy invariance $ H^{k-1}(\man,\subman;\re)\simeq  H^{k-1}(\Sigma,\subman_\Sigma;\re)$. Denoting the complement $\subman_\Sigma'\defeq \overline{\partial\Sigma\setminus \subman_\Sigma}$, from Lefschetz duality, \cf Theorem  \ref{thm:lefschetz},
     \begin{equation}
         H^{k-1}(\Sigma,\subman_\Sigma;\re)\simeq  H_{n-k}(\Sigma,\subman_\Sigma';\re)=H_{n-k}(\Sigma,\subman_\Sigma';\integ)\otimes \re.
     \end{equation}
Then, a class in $H_{n-k}(\Sigma,\subman_\Sigma';\re)$ is represented by a pair $(\mathcal{S},\mathcal{R})\in C_{n-k}(\Sigma;\re)\times C_{n-k}(\subman_\Sigma;\re)$ such that $\partial (\mathcal{S}- \mathcal{R})\in C_{n-k-1}(\subman_\Sigma';\re)$, \ie by the relative cycle $(\mathcal{S}- \mathcal{R}, \partial(\mathcal{R}-\mathcal{S}))\in Z_{n-k}(\Sigma,\subman_\Sigma';\re)$. Taking the Poincar\'e duals $( PD_\Sigma(\mathcal{S}),  PD_{\subman_\Sigma}(\mathcal{R}))=(A_\xi,\varphi_\xi)$ in \eqref{eq:conserved-charge-symplectic}, \ie a distributional limit, we get the topological charge
\begin{equation}
    \label{eq:conserved-charge-poinc-dual}
    \begin{aligned}
    Q^{(e)}_h(\mathcal{S},\mathcal{R})&=\int_\Sigma PD_\Sigma(\mathcal{S})\wedge \ast \curv h+c_\partial\int_{\subman_\Sigma} PD_{\subman_\Sigma}(\mathcal{R}) \wedge \hodge{\subman} \cov h\\&=\int_{\mathcal{S}}\ast \curv h+c_\partial\int_{\mathcal{R}}\hodge{\subman} \cov h.
    \end{aligned}
    \end{equation}
    We summarise the nature of the topological charges associated with flat symmetries in the table below. 
\begin{center}
\renewcommand{\arraystretch}{1.3}
\begin{tabular}{@{}>{\raggedright}p{6cm}>{\raggedright}p{4.6cm}>{\raggedright\arraybackslash}p{5.6cm}@{}}
\toprule
Support & Conserved charge & Associated symmetry \\
\midrule
${\mathcal{S}}\in Z_{n-k}(\interior{\Sigma};\re)$, $\mathcal{R}=\emptyset$ & $Q^{(e)}_h({\mathcal{S}})=\oint_{{\mathcal{S}}}\ast \curv h$ & Absolute $k-1$-form (bulk) symmetry, \cf \cite{Gaiotto_2015} \\
$\mathcal{S}=\emptyset$, $\mathcal R\in Z_{n-k}(\subman_\Sigma;\re)$ & $Q^{(e)}_h(\mathcal{R})=c_\partial\oint_{\mathcal{R}}\hodge{\subman} \cov h$ & Absolute $k-2$-form (boundary) symmetry\\
$(\interior{\mathcal{S}},\mathcal{S}^\partial)\in Z_{n-k}(\Sigma,\subman_\Sigma';\re)$, $\mathcal{R}=\emptyset$ & $Q^{(e)}_h(\mathcal{S})=\int_{\interior{\mathcal{S}}}\ast \curv h$ & Relative $k-1$-form (bulk) symmetry\\
$(\mathcal{S}- \mathcal{R}, \partial(\mathcal{R}-\mathcal{S}))\in Z_{n-k}(\Sigma,\subman_\Sigma';\re)$ & \eqref{eq:conserved-charge-poinc-dual} & Relative $k-1$-form symmetry \\
\bottomrule
\end{tabular}
\end{center}
The magnetic counterpart of the conserved charge \eqref{eq:conserved-charge-poinc-dual} is more straightforward to construct. For $(\interior{\mathcal{R}},\mathcal{R}^\partial)\in Z_{k}(\man,\subman;\integ)$, the following charge is topological:
    \begin{equation}
        \label{eq:conserved-charge-U(1)U(1)-magnetic}
      Q_{h}^{(m)}(\interior{\mathcal{R}},\mathcal{R}^\partial)\defeq \int_{\interior{\mathcal{R}}}\curv h+ \int_{\mathcal{R}^\partial}\cov h.
 \end{equation}
 The magnetic charge, contrary to the electric one, is $\integ$-valued since $(\curv h,\cov h)\in\Omega^{k}_\integ(\man,\subman)$. 
\end{remark}

\subsection{Gluing of field configurations}
\label{sec:gluingfield}
We prove the first gluing theorem for field configurations, \ie under what hypotheses the space of field configurations on $\man$ can be reconstructed starting from the space of field configurations on a partition of $\man$.
In order to do so, we construct an (off-shell) \emph{gluing map}, \ie for a partition $\{\man_j,i_j:\man_j\rightarrow \man\}_j$ of $\man$, a pair $\mathfrak{C}_{\glue}(\man,\subman)\subseteq \widehat{H}^k(\man_1,\subman_1;\integ)\times \ldots \times \widehat{H}^k(\man_n,\subman_n;\integ)$ and a map $\glue:\mathfrak{C}_{\glue}(\man,\subman)\rightarrow \mathfrak{C}(\man)$ such that, for all $\gamma\in Z_{k-1}(\man;\integ)$,
\begin{equation}
    (h_1\glue \ldots \glue h_n)(\gamma)=h_1(\gamma_1)\cdot \ldots \cdot h_n(\gamma_n),
\end{equation} 
where $\gamma_j\in Z_{k-1}(\man_j,\subman_j;\integ)$ is such that ${i_j}_\ast \gamma_j=\gamma$ on all open subsets of $\man_j$.

We say that the map is off-shell since it glues off-shell (relative) configurations into (absolute) ones. 
\begin{theorem}[Gluing of field configurations]
\label{theo:gluing-fieldconfig}
Let $k\geq 2$. Let $\man$ admit a decomposition $\man=\man_1\cup_\subman \man_2$ along the interface $\subman\subset \man$. Let $\mathfrak{C}_{\glue}(\man,\subman)$ be the space of \emph{compatible} field configurations, \ie 
\begin{equation}
\label{eq:theogluing-smoothmatch}
\mathfrak{C}_{\glue}(\man,\subman)\defeq \{(h_1,h_2)\in \widehat{H}^k(\man_1,\subman;\integ)\times \widehat{H}^k(\man_2,\subman;\integ)\,|\, \cov h_1=\cov h_2,\; j^\infty_\subman \curv h_1=j^\infty_\subman \curv h_2\},
\end{equation}
 where $j^\infty_\subman$ is the jet bundle at $\subman$, so that they match smoothly on a collar neighborhood of $\subman$.
    Then, there exists the \emph{gluing map} (read ``glue'')
    \begin{equation} \glue:\mathfrak{C}_{\glue}(\man,\subman)\rightarrow \mathfrak{C}(\man),\end{equation} defined as $\glue\defeq \breve{p}\circ r$, for $r:\mathfrak{C}_{\glue}(\man,\subman)\rightarrow \widehat{H}^k(\man,\subman;\integ)$ and $\breve{p}:\widehat{H}^k(\man,\subman;\integ)\rightarrow \widehat{H}^k(\man;\integ)$. If $H^k(\subman;\integ)=0$, the gluing map $\glue$ is surjective.\end{theorem}
    \begin{proof}
        Let $i_j:\man_j\rightarrow \man$ be the embedding map for $j=1,2$. We show that there is an isomorphism $r:\mathfrak{C}_{\glue}(\man,\subman)\rightarrow \widehat{H}^k(\man,\subman;\integ)$. For $(h_1,h_2)\in \mathfrak{C}_{\glue}(\man,\subman)$ let $(F,\eta)\in\Omega^k(\man,\subman)$ be such that $i^\ast_j F=\curv h_j$, $\eta\defeq \cov h_j$. From the matching condition in \eqref{eq:theogluing-smoothmatch}, it is a well-defined, smooth relative form. Moreover, since $(\curv,\cov)h_j$ has integer period, $(F,\eta)\in\Omega^k_\integ(\man,\subman)$.
        
         Let $h_0\in \widehat{H}^k(\man,\subman;\integ)$ be such that $(\curv,\cov)h_0=(F,\eta)$; then, $h_j-i^\ast_j h_0=\kappa(a_j)$, for some $a_j\in H^{k-1}(\man_j,\subman;\unit)$.
        From the Mayer-Vietoris sequence, it holds that $H^{k-1}(\man,\subman;\unit)\simeq H^{k-1}(\man_1,\subman;\unit)\oplus H^{k-1}(\man_2,\subman;\unit)$: let $a\defeq a_1\oplus a_2$. Then, we define \begin{equation}
        \label{eq:def-r-proofgluing}
            r(h_1,h_2)\defeq h_0+\kappa(a).
        \end{equation} From direct inspection, $r$ is an isomorphism: it is surjective by construction, and if $r(h_1,h_2)=0$, $(F,\eta)=(0,0)$ so that $(h_1,h_2)=(0,0)$. 
         
        To conclude, it is sufficient to consider the exact sequence \cite[Corollary 70]{Bar-book}:
        \begin{equation}
        \label{eq:exactseq-proofgluing}
        \begin{tikzpicture}[descr/.style={fill=white,inner sep=1.5pt}]
  \matrix (m) [
    matrix of math nodes,
    row sep=2em, column sep=2.5em,
    inner xsep=2em, nodes={inner xsep=3pt},
    text height=2.4ex, text depth=0.6ex
  ] {
    & \ldots & H^{k-2}(\man;\unit) \\
    \widehat{H}^{k-1}(\subman;\integ) &
    \widehat{H}^{k}(\man,\subman;\integ) &
    \widehat{H}^{k}(\man;\integ) \\
    H^{k}(\subman;\integ) &  \ldots & \\
  };

  \path[overlay,->,>=latex,font=\scriptsize]
    (m-1-2) edge  (m-1-3) (m-1-3) edge[out=355,in=175]
      node[descr] {$\kappa\circ i^\ast$} (m-2-1)
    (m-2-1) edge node[above] {$\breve{i}$} (m-2-2)
    (m-2-2) edge node[above] {$\breve{p}$} (m-2-3)
    (m-2-3) edge[out=355,in=175]
      node[descr] {$i^\ast \circ \charcl$} (m-3-1)  (m-3-1) edge  (m-3-2);
\end{tikzpicture}
\end{equation}
        where $\breve{i}(h)(\interior{\gamma},\gamma^\partial)\defeq h(\gamma^\partial)$, $\breve{p}(h)(z)\defeq h(z,0)$ for $z\in Z_{k-1}(\man;\integ)$, and define \begin{equation}
            \label{eq:def-gluingconfig}h_1\glue h_2\defeq \breve{p}\circ r(h_1,h_2).
        \end{equation} Finally, if $H^k(\subman;\integ)=0$, $\breve{p}$ is surjective, so that $\glue$ is surjective too.
    \end{proof}
\begin{remark}[The gluing map is not injective]
\label{rmk:glue-not-injective} 
     By inspection of the long exact sequence \eqref{eq:exactseq-proofgluing}, the kernel of the gluing map is characterised as 
     \begin{equation}
         \label{eq:kernel-gluing}
         \ker(\glue)=\breve{i}\left(\frac{\widehat{H}^{k-1}(\subman;\integ)}{\kappa\circ i^\ast(H^{k-2}(\man;\unit))}\right).
     \end{equation}
    In the case $k=2$, for $H^2(\subman;\integ)=0$ the gluing map $\glue$ is bijective whenever $\widehat{H}^1(\subman;\integ)=0$. By definition, see also \cite[Example 18]{Bar-book}, $\widehat{H}^1(\subman;\integ)\cong C^\infty(\subman,\unit)$, so that the gluing map is bijective only in the trivial case $\subman=\emptyset$, i.e. when the glued space-time is a disjoint union $\man_1\sqcup \man_2$.
\end{remark}
We highlight the relation of Theorem \ref{theo:gluing-fieldconfig} with the gluing theorems proved in \cite{quasiloc-dof} for electromagnetism ($k=2$): more specifically, in \cite[Sec. 6.3]{quasiloc-dof}, the authors stress how the surjectivity of gluing of (topologically trivial) field configurations is tied to the absence of magnetic monopoles. Here, our argument extends that to the case of topologically non-trivial configurations, allowing the presence of magnetic monopoles \emph{everywhere but at the gluing interface} $\subman$. As commented in Remark \ref{rmk:edgemodes-trivialisation}, the triviality of the bundle at $\subman$ is closely related to the role of edge modes as in \cite{Donnelly_edgemodes}.

\begin{example}[Gluing disks into a sphere: $\mathbb{D}^2\cup_{\mathbb{S}^1} \mathbb{D}^2=\mathbb{S}^2$] 
\label{ex:gluingdisks}
Computing the relative cohomology groups, the differential character group fits in the diagram
\[
\xymatrix{
 &0 \ar[d] &0 \ar[d] \\
 0 \ar[r] &   \displaystyle \frac{\Omega^1(\mathbb{D}^2,\mathbb{S}^1)}{\Omega^1_{\mathbb{Z}}(\mathbb{D}^2,\mathbb{S}^1)} \ar[d]_-{\iota} \ar[r]^-{\di} & \di\Omega^1(\mathbb{D}^2,\mathbb{S}^1) \ar[d]^-{\subseteq} \ar[r] & 0 \\
  0 \ar[r] & \widehat{H}^2(\mathbb{D}^2,\mathbb{S}^1;\mathbb{Z}) \ar[d] \ar[r]^-{\textnormal{curv}\times \textnormal{cov}} & \Omega^2_{\mathbb{Z}}(\mathbb{D}^2,\mathbb{S}^1) \ar[d] \ar[r] & 0 \\
  0 \ar[r] & \integ \ar[d] \ar[r] & \integ \ar[d] \ar[r] & 0 \\
 &0&0 
}
\]
Since $H^2(\mathbb{S}^1;\integ)=0$, the gluing map is surjective. Gluing of topologically trivial characters gives a topologically trivial character: indeed, let $h_j=\iota[A_j,\varphi_j]$ be compatible configurations. Then,
\begin{equation}
    i^\ast_{\mathbb{S}^1}(A_1-A_2)=\di(\varphi_1-\varphi_2).
\end{equation}
    This way, from Stokes theorem, the glued character $h=h_1\glue h_2$ is such that \begin{equation}
        \langle\charcl h,[\mathbb{S}^2]\rangle=\int_{\mathbb{D}^2}\di A_1+\int_{\mathbb{D}^2}\di A_2=\int_{\mathbb{S}^1}\di (\varphi_1-\varphi_2)=0,
    \end{equation}
    which means that $\charcl h=0$. Conversely, topologically non-trivial characters are obtained by gluing topologically non-trivial, relative characters.
\end{example}
\begin{remark}[Edge modes without edge modes]
\label{rmk:edgemodes-without-edgemodes}
Observe that in Example \ref{ex:gluingdisks}, since $H^1(\mathbb{D}^2,\mathbb{S}^1;\unit)=0$, in \eqref{eq:def-r-proofgluing} $r(h_1,h_2)=h_0$, \ie the gluing only depends on the curvature and covariant derivative data. This agrees with the analysis in \cite{riello2021edgemodesedgemodes}, where it is shown that for topologically trivial manifolds the edge modes degrees of freedom are not necessary to get a surjective gluing.
\end{remark}
\begin{example}[Gluing cylinders into a torus: $(\mathbb{S}^1\times I)\cup_{\mathbb{S}^1 \sqcup \mathbb{S}^1} (\mathbb{S}^1\times I)=\mathbb{T}^2$] Consider the cylinders $\man_1\defeq \mathbb{S}^1\times [-1,0]$ and $\man_2\defeq \mathbb{S}^1\times [0,1]$ and let $\subman^j\defeq \partial\man_j$.  Using K\"unneth formula, we get $H^1(\man_j,\subman^j;\unit)\simeq \unit$ and $H^2(\man_j,\subman^j;\integ)\simeq \integ$. Hence, we get the commutative diagram
    \[
\xymatrix{
&0 \ar[d] &0 \ar[d] &0 \ar[d] \\
  0 \ar[r] & \re/\mathbb{Z} \ar[d] \ar[r]^-{\psi} & \displaystyle \frac{\Omega^1(\man_j,\subman^j)}{\Omega^1_{\mathbb{Z}}(\man_j,\subman^j)} \ar[d]_-{\iota} \ar[r]^-{\di} & \di\Omega^1(\man_j,\subman^j) \ar[d]^-{\subseteq} \ar[r] & 0 \\
  0 \ar[r] & \unit \ar[d] \ar[r]^-{{\kappa}} & \widehat{H}^2(\man_j,\subman^j;\mathbb{Z}) \ar[d] \ar[r]^-{\textnormal{curv}\times \textnormal{cov}} & \Omega^2_{\mathbb{Z}}(\man_j,\subman^j) \ar[d] \ar[r] & 0 \\
    &0 \ar[r] & \integ \ar[d] \ar[r] & \integ \ar[d] \ar[r] & 0 \\
 & &0&0 
}
\]
Since $H^2(\subman^j;\integ)=0$, the gluing is surjective. Additionally, flat configurations can arise from gluing: for $\theta\in\re/\integ$, choosing $\theta_j\in \re/\integ$, such that $\theta=\theta_1+\theta_2$, \begin{equation}
    \kappa(e^{2\pi i \theta_1})\glue \kappa(e^{2\pi i \theta_2})=\kappa(1,e^{2\pi i \theta}),
\end{equation}
where the isomorphism $H^1(\man;\unit)\simeq\unit^2$ is given, respectively, by
evaluation on the longitudinal circle $\mathbb{S}^1\times\{0\}$ and
the transverse circle created upon gluing.
\end{example}

\section{Algebra of observables}
\label{sec:algebra}
\subsection{Semi-local observables on \texorpdfstring{$\mathfrak{C}(\man,\subman)$}{C(M,N)}}
\label{sec:observables}
Following the prescriptions of Algebraic Quantum Field Theory in its functional approach, \cf \cite{Rejzner2016}, we model classical observables as smooth functionals on $\mathfrak{C}(\man,\subman)$, from which we construct a $\ast$-algebra of observables $\mathfrak{A}(\man,\subman)$. 
To do so, we adapt the construction of \cite{diffchar-compactsupport} to build an algebra of classical observables on $\mathfrak{C}(\man,\subman)$ via Pontryagin duality, in a way that is compatible with gluing.

To set the construction, we first give the following definition:
\begin{definition}[Smeared Wilson line observable on trivial connections]
\label{def:wilson-saus}
    Let $h\in \widehat{H}^k(\man,\subman;\integ)$ be a topologically trivial relative differential character, \ie $h=\iota[A,\varphi]$ for $[A,\varphi]\in \Omega^{k-1}(\man,\subman)/\Omega^{k-1}_\integ(\man,\subman)$. 
    Let $f\in \Omega_c^{n-k+1}(\man)$ be a compactly supported, closed $n-k+1$-form, such that \begin{equation}
        \int_\man\beta\wedge f-\int_\subman\chi\wedge i^\ast f\in \integ,\quad \forall \,(\beta,\chi)\in\Omega_\integ^{k-1}(\man,\subman),
    \end{equation} with $\textnormal{supp}\, f\cap\partial{\man}\subseteq \interior{\subman}$. Then, we define the functional $W_f:\iota[\Omega^{k-1}(\man,\subman)/\Omega^{k-1}_\integ(\man,\subman)]\subseteq \widehat{H}^k(\man,\subman;\integ) \rightarrow \unit$ as
    \begin{equation}
        \label{eq:wilson-saus}
        W_f(\iota[A,\varphi])\defeq \exp\left(2\pi i \left(\int_{\man} A\wedge f-\int_{\subman}  \varphi\wedge i^\ast f\right)\right).
    \end{equation}
\end{definition}
Functionals of this form can heuristically be understood, \cf \cite{semiloc-aqft} for $k=2$, as smearings of Wilson loop observables in the bulk of $\man$ (if $i^\ast f=0$) or Wilson lines with endpoints on $\subman$, and suitable higher dimensional smearing for arbitrary $k$. The aim of this section is to extend such functionals to the whole $\widehat{H}^k(\man,\subman;\integ)$.
     In order to do so, we recall the construction given in \cite[Def. 4.1]{diffchar-compactsupport} for \emph{compactly supported} differential characters, which we define on the interior $\interior{\man}$ of $\man$, to circumvent the problems showed in Remark \ref{rmk:cpt-char-boundary-problem} below.
\begin{definition}[Compactly supported differential characters \textit{\`a la} \cite{diffchar-compactsupport} on $\interior{\man}$]
\label{def:compact-diffchar}
    Let $\man$ be a manifold, possibly with boundary. Let $\mathcal{K}_{{\interior{\man}}}$ be the \emph{directed set of compact subsets} of $\interior{\man}$, interpreted as a small category with $\mathrm{Obj}(\mathcal{K}_{\interior{\man}})=\{K\subseteq {\interior{\man}}\;\textnormal{compact}\}$ and $\mathrm{Morph}(\mathcal{K}_{\interior{\man}})$ specified by subset inclusion. Let $\mathrm{Ab}$ be the category of abelian groups. Then, given the functor $\widehat{H}^l_\sslash(\man,\man\setminus \dottedcircle ;\integ):\mathcal{K}_{\interior{\man}}\rightarrow \mathrm{Ab}$, for $\widehat{H}^l_\sslash(\man,\man\setminus K ;\integ)$ the abelian group of parallel differential characters on $\man$ relative to $\man\setminus K$, \cf Definition \ref{def:parallel-rel-diffchar}, we define
\begin{equation} \widehat{H}^l_c(\man;\integ)\defeq \mathrm{colim}(\widehat{H}^l_\sslash(\man,\man\setminus \dottedcircle ;\integ):\mathcal{K}_{\interior{\man}}\rightarrow \mathrm{Ab}). \end{equation}
\end{definition}
We refer to \cite[Sec. 4]{diffchar-compactsupport} for an in-depth construction of compactly supported differential characters, and for the proof that $\widehat{H}^l_c(\dottedcircle;\integ):\mathrm{Man}_{n,\hookrightarrow}\rightarrow \mathrm{Ab}$ is a functor from the category of $n$-dimensional manifolds, with open embeddings as morphism, to the category of abelian groups.
It is also shown in \cite[Thm. 4.2]{diffchar-compactsupport} that $\widehat{H}^l_c(\man;\mathbb{Z})$ fits in the commutative diagram
\begin{gather}
\begin{aligned}
\xymatrix{
&0 \ar[d] &0 \ar[d] &0 \ar[d] \\
  0 \ar[r] & \displaystyle\frac{H^{l-1}_c(\interior{\man};\re)}{H^{l-1}_{c,\textnormal{free}}(\interior{\man};\mathbb{Z})} \ar[d]^-{j} \ar[r]^-{\psi} & \displaystyle \frac{\Omega_c^{l-1}(\interior{\man})}{\Omega^{l-1}_{c,\mathbb{Z}}(\interior{\man})} \ar[d]^-{\iota} \ar[r]^-{\di} & \di\Omega_c^{l-1}(\interior{\man}) \ar[d]^-{\subseteq} \ar[r] & 0 \\
  0 \ar[r] & H^{l-1}_c(\interior{\man};\unit) \ar[d] \ar[r]^-{{\kappa}} & \widehat{H}^l_c(\man;\mathbb{Z}) \ar[d]^-{\textnormal{char}} \ar[r]^-{\textnormal{curv}} & \Omega^l_{c,\mathbb{Z}}(\interior{\man}) \ar[d]^-{[\cdot]} \ar[r] & 0 \\
  0 \ar[r] & H^l_{c,\textnormal{tor}}(\interior{\man};\mathbb{Z}) \ar[d] \ar[r] & H^l_c(\interior{\man};\mathbb{Z}) \ar[d] \ar[r] & H^l_{c,\textnormal{free}}(\interior{\man};\mathbb{Z}) \ar[d] \ar[r] & 0 \\
 &0&0&0 
}
\end{aligned}
\label{commutativediag-compactsupp-degree-l}
\end{gather}
For $\dim \man=n$, the space of compactly supported differential characters  $\widehat{H}^{n-k+1}_c(\man;\mathbb{Z})$ can be understood as the \emph{smooth Pontryagin dual} of $\widehat{H}^k(\man;\mathbb{Z})$, whose construction we recall in Appendix \ref{appendix:pontrdual-rel}.
\begin{definition}[Exponentiated observables $\mathfrak{W}(\man)$]
\label{def:semilocal-obs}
     From Pontryagin duality, \cf \cite[Cor. 5.6]{diffchar-compactsupport}, there is a weakly non-degenerate pairing 
    \begin{equation} \label{eq:pontryagin-pairing-absolute}\langle\cdot,\cdot\rangle:\widehat{H}^k(\man;\integ)\times \widehat{H}^{n-k+1}_c(\man;\integ)\rightarrow \unit. \end{equation}
    We define the space $\mathfrak{W}(\man) \defeq \{\langle\cdot,W\rangle,\;W\in\widehat{H}^{n-k+1}_c(\man;\integ)\}$ of \emph{exponentiated local observables}, and (with a slight abuse of notation) for $W\in \mathfrak{W}(\man)$ 
    \begin{equation} W(h)\defeq \langle h,W\rangle,\quad h \in \widehat{H}^k(\man;\integ). \end{equation} 
\end{definition}
\begin{remark}[Compactly supported characters supported on the boundary]
\label{rmk:cpt-char-boundary-problem}
   We first highlight that, if $\partial\man\neq \emptyset$, taking the directed set of compact subsets of $\man$ instead of $\interior{\man}$ in Definition \ref{def:compact-diffchar} gives an ill-defined Pontryagin pairing. Indeed, an example is given by \cite[Eq. (4.12c)]{diffchar-compactsupport} applied to the configuration $\iota[A]$, $A\in\Omega^1(\man)$ and $W\in \widehat{H}^3_c(\man;\integ)$. This gives
   \begin{equation}
       W(\iota[A])=\exp\left(2\pi i \int_\man A\wedge \curv W\right). 
   \end{equation}
   If $\curv W$ is supported at $\partial\man$, by Stokes' theorem the pairing of $W$ with the gauge direction $\iota[\di\Lambda]$, $\Lambda\in\Omega^0(\man)$ depends on $\Lambda$, \ie is ill-defined. 

   If the field configurations carries a boundary data, \ie are elements of $\widehat{H}^k(\man,\subman;\integ)$, Definition \ref{def:semilocal-obs} should be generalised using a Pontryagin pairing on $\widehat{H}^k(\man,\subman;\integ)$ in place of $\widehat{H}^{k}(\man;\mathbb{Z})$. A naive extension of the pairing \eqref{eq:pontryagin-pairing-absolute} to $\langle\breve{p}(\cdot),\cdot\rangle:\widehat{H}^k(\man,\subman;\integ)\times \widehat{H}^{n-k+1}_c(\man;\integ)\rightarrow \unit$ using the restriction map $\widehat{H}^k(\man,\subman;\integ)\xrightarrow{\breve{p}} \widehat{H}^k(\man;\integ)$, \cf the sequence \eqref{eq:exactseq-proofgluing}, is not sensitive to the additional data on $\subman$. The right object to consider is the space of compactly supported differential characters, \emph{whose support may touch $\subman$}.
\end{remark}

\begin{definition}[Compactly supported differential characters, supported on $\subman$]
\label{def:compact-diffchar-X}
    Let $\man$ be a manifold, possibly with boundary. Let $\mathcal{K}_{\interior{\man}\cup \interior{\subman}}$ be the \emph{directed set of compact subsets} of $\interior{\man}\cup \interior{\subman}$. We define
\begin{equation} \widehat{H}^l_{c,\subman}(\man;\integ)\defeq \mathrm{colim}(\widehat{H}^l_\sslash(\man,\man\setminus \dottedcircle ;\integ):\mathcal{K}_{\interior{\man}\cup\interior{\subman}}\rightarrow \mathrm{Ab}), \end{equation}
with the subscript $\subman$ highlighting the fact that the character may have support on $\subman$.
\end{definition}

\begin{definition}[Exponentiated semi-local observables $\mathfrak{W}(\man,\subman)$] 
\label{def:semilocal-relativeobs}
Let $\subman\subseteq \partial\man$ a properly embedded submanifold of $\man$. There is a pairing 
\begin{equation}
    \label{eq:pontryagin-pairing-relative}{\langle\cdot,\cdot\rangle}_\subman:\widehat{H}^k(\man,\subman;\integ)\times \widehat{H}^{n-k+1}_{c,\subman}(\man;\integ)\rightarrow \unit,
\end{equation}
whose full expression is given in Equations \eqref{eq:module-product-relative}, \eqref{eq:pontryagin-pairing-boundary}. We define the space $\mathfrak{W}(\man,\subman) \defeq \{{\langle\cdot,W\rangle}_\subman,\;W\in\widehat{H}^{n-k+1}_{c,\subman}(\man;\integ)\}$ of \emph{exponentiated semi-local observables}, such that for $W\in \mathfrak{W}(\man,\subman)$ 
    \begin{equation} W(h)\defeq {\langle h,W\rangle}_\subman,\quad h \in \widehat{H}^k(\man,\subman;\integ). \end{equation} 
\end{definition}
\noindent It is straightforward to show that, for $\subman=\emptyset$, $\mathfrak{W}(\man,\emptyset)=\mathfrak{W}(\man)$.
Finally, we can define the $\ast$-algebra $\mathfrak{A}(\man,\subman)$ generated by the abelian group of unitary semi-local observables $\mathfrak{W}(\man,\subman)$.
\begin{definition}[Classical algebra of semi-local observables $\mathfrak{A}(\man,\subman)$]
\label{def:class-alg-A}
    Let $\mathfrak{W}(\man,\subman)$ be the space of unitary semi-local observables as per Definition \ref{def:semilocal-relativeobs}. We define $\mathfrak{A}(\man,\subman)$ as the group $\ast$-algebra generated by $\mathfrak{W}(\man,\subman)$, \ie the free $\ast$-algebra
    \begin{equation}
        \mathfrak{A}(\man,\subman)\defeq \{\sum_{i=1}^N \lambda_i W_i,\;\lambda_i\in\co,\;W_i\in\mathfrak{W}(\man,\subman),\;N<\infty\},
    \end{equation}
    subject to the relations induced by the abelian group structure of $\mathfrak{W}(\man,\subman)$, namely $W^\ast\defeq W^{-1}$ and $W_1\cdot W_2\defeq  {\langle \cdot,W_1\cdot W_2\rangle}_\subman$ for all $W,W_1,W_2\in\mathfrak{W}(\man,\subman)$, and extended by linearity to the whole $\mathfrak{A}(\man,\subman)$. This means, for $h\in\mathfrak{C}(\man,\subman)$:
    \begin{equation} (\sum_{i=1}^N \lambda_i W_i)(h)\defeq \sum_{i=1}^N \lambda_i W_i(h). \end{equation}
\end{definition}
From a mathematical viewpoint, the $\ast$-algebra $\mathfrak{A}(\man,\subman)$ can be understood as a commutative analogue of the Weyl algebra generated by $\mathfrak{W}(\man,\subman)$. 
Since no reference to the symplectic space $(\mathfrak{C}_{sol}(\man,\subman),\Omega)$ has been made, the $\ast$-algebra $\mathfrak{A}(\man,\subman)$ is said to be \emph{off-shell}. In Section \ref{sec:quantisation}, we will use the symplectic structure to deform the product and obtain a (quantum) $C^\ast$-algebra of observables. It is useful to comment on the physical interpretation of this algebra.
\begin{remark}[Interpretation of $\mathfrak{A}(\man,\subman)$]
    The generators of $\mathfrak{A}(\man,\subman)$, can be formally understood - at least for topologically trivial configurations - as the exponentiated smearing of the gauge field $A$. For this reason, for $k=2$ these observables can in principle detect the Aharonov-Bohm phases of a classical field configuration $h\in\mathfrak{C}(\man,\subman)$. Grounded in the experimental setup, where the Aharonov-Bohm phase is measured by self-interference of the wave-function of a charged particle, we conclude that a theory whose observables are elements of $\mathfrak{A}(\man,\subman)$ is a theory of classical electromagnetism, that yet requires a probe able to interfere with itself. This could be a classical theory (\eg scalar electrodynamics) or a quantum one (\eg non-relativistic charged particle). Moreover, as there are elements of $\mathfrak{W}(\man,\subman)$ corresponding to smeared Wilson lines, the probe interacts with $\unit$-charged objects - the edge modes - at $\subman$. This analysis extends to the case of arbitrary $k$.
\end{remark} 

We highlight some properties of the generators $\mathfrak{W}(\man,\subman)$, the proof of which is given in Appendix \ref{appendix:pontrdual-rel}, Proposition \ref{prop:generalisation-identities}.
\begin{proposition}[Properties of $\mathfrak{W}(\man,\subman)$]
\label{prop:properties-observables}
    Let $W\in\mathfrak{W}(\man,\subman)$, $h\in\mathfrak{C}(\man,\subman)$, $\Phi\in H^{k-1}(\man,\subman;\unit)$, $\Delta\in H^{n-k}_{c,\subman}(\man;\unit)$,  $(A,\varphi)\in\Omega^{k-1}(\man,\subman)$ and $w\in\Omega_{c,\subman}^{n-k}(\man)$. Then,
        \begin{align}
        \label{eq:pairingW-flat}
            & W(\kappa(\Phi))=(\Phi\smile \charcl W)(\mu,\mu^\partial),\\
             \label{eq:pairing-toptrivial-h}
            & \iota[w](h)=\exp\left(2\pi i(-1)^k\left(\int_\man \curv h\wedge w-\int_\subman \cov h\wedge i^\ast w\right)\right),\\
            \label{eq:pairing-flat-h}
            & \kappa(\Delta)(h)=((-1)^k\charcl h\smile \Delta)(\mu,\mu^\partial),\\
             \label{eq:pairingW-toptrivial}
            & W(\iota[A,\varphi])=\exp\left(2\pi i\left(\int_\man A\wedge \curv W-\int_\subman \varphi\wedge i^\ast \curv W\right)\right).
        \end{align}
    where $(\mu,\mu^\partial)$ as per hypothesis of Corollary \ref{cor:properties-pairing}. 
\end{proposition}
\begin{proof}
    The proof is given in Corollary \ref{cor:properties-pairing}.
\end{proof}
Proposition \ref{prop:properties-observables} provides a useful characterisation of the observables based on the physical properties of $h\in\mathfrak{C}(\man,\subman)$ they can measure. Indeed, using for arbitrary degree $k$ the terminology proper of electromagnetism, as highlighted in Section \ref{sec:topology}, the Aharonov-Bohm configurations are the ones in the image of $\kappa$, while configurations with non-trivial characteristic class carry a magnetic monopole content. The same applies for their relativised analogues, \cf Section \ref{sec:gluingfield}. From this simple fact, from \eqref{eq:pairingW-flat} we get that the \emph{Aharonov-Bohm observables} are those (generated by elements with) non-trivial characteristic class. On the other hand, \emph{curvature observables} are topologically trivial, \cf \eqref{eq:pairing-toptrivial-h}. In the same way, from \eqref{eq:pairing-flat-h}, the \emph{magnetic monopole observables} are the flat ones, while \emph{smeared Wilson lines} act as in \eqref{eq:pairingW-toptrivial}.

Finally, \eqref{eq:pairingW-toptrivial} can be used to compute the functional derivative of the observables in $\mathfrak{A}(\man,\subman)$. 
\begin{proposition}[Functional derivative of semi-local observables]
\label{prop:derivative-observables}
    Let $W\in\mathfrak{W}(\man,\subman)$, $h\in\mathfrak{C}(\man,\subman)$ and $(\alpha_j,\psi_j)\in\Omega^{k-1}(\man,\subman)$ for $j=1,\ldots,n$. Then, the $n$-th functional derivative of $W$ in the directions $\iota[\alpha_j,\psi_j]$ at $h$, \cf Definition \ref{def:functional-derivative}, is
    \begin{equation} \langle W^{(n)}(h),\iota[\alpha_1,\psi_1]\otimes\ldots\otimes\iota[\alpha_n,\psi_n]\rangle =(2\pi i)^n W(h)\prod_{j=1}^n\left(\int_\man \alpha_j\wedge \curv W-\int_\subman \psi_j\wedge i^\ast \curv W\right). \end{equation}
    The $n$-th derivative of an observable in $\mathfrak{A}(\man,\subman)$ is expressed in terms of the functional derivatives of its generators.
\end{proposition}

\subsection{Gluing of observables}
We prove that there exists an off-shell \emph{gluing map} that allows to reconstruct the algebra of observables on $\man$ from the algebra of observables on a partition $\man=\man_1\cup \man_2$. 
\begin{theorem}[Gluing of observables]
\label{theo:gluing-observables}
    Let $k\geq 2$. Let $\man$ be a smooth oriented manifold of finite type, partitioned by $\man=\man_1\cup \man_2$, with $\man_1\cap \man_2=\subman$ a codimension 1, properly embedded submanifold of $\man$. Let $i_j:\man_j\rightarrow \man$ be the embeddings map, for $j=1,2$. Let $\mathfrak{W}(\man_j,\subman)$, $\mathfrak{W}(\man)$ be the generators of semi-local observables respectively on $\mathfrak{C}(\man_j,\subman)$, $\mathfrak{C}(\man)$, \cf Definitions \ref{def:semilocal-obs}, \ref{def:semilocal-relativeobs}. Let $\mathfrak{W}_{\glue}(\man,\subman)\subset \mathfrak{W}(\man_1,\subman)\times \mathfrak{W}(\man_2,\subman)$ be the space of \emph{compatible} observables, \ie the set of all pairs $(W_1,W_2)\in\mathfrak{W}(\man_1,\subman)\times \mathfrak{W}(\man_2,\subman)\in $ such that \begin{align}
    \label{eq:compatibility-cond-gluinghteo-1}
    j^\infty_\subman \curv W_1&=j^\infty_\subman \curv W_2, \\\label{eq:compatibility-cond-gluinghteo-2}W_1(i_1^\ast\breve{i}\phi)W_2(i_2^\ast\breve{i}\phi)&=1\quad \forall\, \phi\in \widehat{H}^{k-1}(\subman;\integ),
    \end{align}
    where $\breve{i}:\widehat{H}^{k-1}(\subman;\integ)\rightarrow \widehat{H}^{k}(\man,\subman;\integ)$ is defined in the sequence \eqref{eq:exactseq-proofgluing}. Let $H^k(\subman;\integ)=0$: then, there exists the \emph{gluing map}, \ie a well-defined surjective group homomorphism
    \begin{equation} \glue:\mathfrak{W}_{\glue}(\man,\subman)\rightarrow \mathfrak{W}(\man), \end{equation} 
    denoted with the same symbol as the gluing map of Theorem \ref{theo:gluing-fieldconfig}.
\end{theorem}
\begin{proof}  
First, from Theorem \ref{theo:gluing-fieldconfig} and the hypothesis that $H^k(\subman;\integ)=0$, every field configuration $h\in\mathfrak{C}(\man)$ admits a decomposition of the form $h=h_1\glue h_2$ for $(h_1,h_2)\in \mathfrak{C}_{\glue}(\man,\subman)$, which is unique modulo the kernel of $\glue$, \ie $\{i_1^\ast\breve{i}(\phi),i_2^\ast\breve{i}(\phi)\}$, $\phi\in \widehat{H}^{k-1}(\subman;\integ)$. Then, from the condition \eqref{eq:compatibility-cond-gluinghteo-2},  for $(W_1,W_2)\in \mathfrak{W}_{\glue}(\man,\subman)$ and $(h_1,h_2)\in \mathfrak{C}_{\glue}(\man,\subman)$, with the definition
     \begin{equation} \label{eq:def-gluingmap-obs} (W_1\glue W_2)(h_1\glue h_2)\defeq W_1(h_1)\cdot W_2(h_2), \end{equation}
     it holds that $W_1\glue W_2$ is a well-defined character of $\mathfrak{C}(\man)$. Moreover, $\mathfrak{W}_{\glue}(\man,\subman)$ is a subgroup since $\curv(W\cdot W')=\curv W+\curv W'$ and \eqref{eq:compatibility-cond-gluinghteo-2} is multiplicative, and $\glue$ is a homomorphism since \eqref{eq:def-gluingmap-obs} is a pointwise multiplication. To prove smoothness of the character $W_1\glue W_2$, let $f\in \Omega^{n-k+1}_c(\man)$ be such that $f=\curv W_j$ on $\man_j$. The form $f$ is compactly supported since $\curv W_j\in \Omega^{n-k+1}_c(\man_j)$, and condition \eqref{eq:compatibility-cond-gluinghteo-1} ensures its smoothness. Then, for $A\in\Omega^{k-1}(\man)$ let $h_j\defeq \iota[i^\ast_j A,0]$: $h_1$ and $h_2$ are compatible by construction, $h_1\glue h_2=\iota[A]$ and \eqref{eq:pairingW-toptrivial} gives \begin{equation}
     \begin{aligned}
         (W_1\glue W_2)(\iota[A])&=\exp \left(2\pi i \int_{\man_1} i^\ast_1 A\wedge \curv W_1\right)\exp \left(2\pi i \int_{\man_2} i^\ast_2 A\wedge \curv W_2\right)\\&=\exp \left(2\pi i \int_\man A\wedge f \right),
     \end{aligned}
     \end{equation}
    \ie $W_1\glue W_2$ is a smooth character in the sense of \cite{diffchar-compactsupport}. Since $\man$ is oriented and of finite type, by the smooth Pontryagin duality \cite[Thm. 5.4, Cor. 5.5]{diffchar-compactsupport} every smooth character of $\mathfrak{C}(\man)$ is of the form $\langle\cdot, W\rangle$ for a unique $W\in \widehat{H}^{n-k+1}_c(\man;\integ)$.

    Finally, to prove surjectivity, let $W\in\mathfrak{W}(\man)$, with representative
$\overline{W}\in\widehat{H}^{n-k+1}_\sslash(\man,\man\setminus K;\integ)$ for a
compact $K\subset\man^\circ$, and set $W_j\defeq\langle\cdot,i_j^\ast\overline{W}\rangle_\subman$,
where $i_j:(\man_j,\man_j\setminus K_j)\to(\man,\man\setminus K)$ and
$K_j\defeq K\cap \man_j$. Let $(h_1,h_2)\in\mathfrak{C}_{\glue}(\man,\subman)$ and
$h\defeq r(h_1,h_2)$, so that $i_j^\ast h=h_j$ and $\breve{p}(h)=h_1\glue h_2$, \cf \eqref{eq:def-gluingconfig}. Splitting a fundamental chain of a compact neighbourhood of $K$ along $\subman$, \cf Lemma \ref{lem:splitting-pairing},
the fundamental class decomposes as $(\mu,0)=i_{1\ast} (\mu_1,\mu_1^\partial)+i_{2\ast} (\mu_2,\mu_2^\partial)$ where $(\mu_j,\mu_j^\partial)$ are the classes entering \eqref{eq:pontryagin-pairing-boundary} on $\man_j$: the $\subman$ components cancel, since $\subman$ carries opposite orientations as part of $\partial\man_1$ and of $\partial\man_2$. All the terms the definition of the module product $\odot$, \cf \eqref{eq:module-product-relative}, are natural with respect to maps of pairs, so $\odot$ commutes with the pullbacks. Then, for the identity map $(\man,\emptyset)\rightarrow (\man,\subman)$ this gives $(\breve{p}(h)\odot \overline{W})(\mu)=(h\odot \overline{W})(\mu,0)$. Therefore
\begin{equation}\label{eq:factorisation-gluing}
  W(h_1\glue h_2)=(h\odot\overline{W})(\mu,0)
  =\prod_{j=1,2}\big(i_j^\ast h\odot i_j^\ast\overline{W}\big)(\mu_j,\mu_j^\partial)
  =W_1(h_1)\cdot W_2(h_2).
\end{equation}
Applying \eqref{eq:factorisation-gluing} to
$(i_1^\ast\breve{i}\phi,i_2^\ast\breve{i}\phi)\in\ker\glue$ gives
\eqref{eq:compatibility-cond-gluinghteo-2}, while \eqref{eq:compatibility-cond-gluinghteo-1}
holds since $\curv W_j=i_j^\ast\curv W$. Hence $(W_1,W_2)\in\mathfrak{W}_{\glue}(\man,\subman)$
and, by \eqref{eq:def-gluingmap-obs}, $W_1\glue W_2=W$.
\end{proof}

\subsection{Additivity of observables}
\label{sec:localisation}
In this section, we discuss the \emph{additivity property} of $\mathfrak{A}(\man,\subman)$, \cf \cite{Roberts1982-additivity}, namely the fact that in general $\mathfrak{A}(\man,\subman)$ fails to be additive. 
Let $U$ be an open subset of $\interior{\man}\cup \interior{\subman}$. Since $\interior{\man}\cup \interior{\subman}$ has a non-empty boundary, $U$ is locally homeomorphic to an open subset of the upper-half space $\mathbb{H}^n$.
Let $\mathcal{K}_U\subseteq\mathcal{K}_{\interior{\man}\cup\interior{\subman}}$ be the
directed set of all compact subsets of $U$, and set 
    \begin{equation}
    \label{eq:def-compactsupp-U}
        \widehat{H}^l_{c,\subman}(\man;\integ|U)\defeq \mathrm{colim}(\widehat{H}^l_\sslash(\man,\man\setminus \dottedcircle;\integ):\mathcal{K}_{U}\rightarrow \mathrm{Ab}),
    \end{equation}
    for which, given $U_1\subseteq U_2$, covariance of the functor $\widehat{H}^l_\sslash(\man,\man\setminus \dottedcircle;\integ):\mathcal{K}_{\interior{\man}\cup\interior{\subman}}\rightarrow \mathrm{Ab}$ yields a homomorphism $\widehat{H}^l_{c,\subman}(\man;\integ|U_1)\rightarrow \widehat{H}^l_{c,\subman}(\man;\integ|U_2)$.\footnote{In general this homomorphism fails to be injective, this is closely related to the failure of local covariance of electromagnetism in the sense discussed in \cite{Sanders:2012sf,Benini_2014,Becker_2017}.} Note that by excision, \cf \cite[Thm. 3.8]{diffchar-compactsupport}, for $K$ compact and $U$ open, the isomorphism $\widehat{H}^l_\sslash(\man,\man\setminus K;\integ)\simeq \widehat{H}^l_\sslash(U,U\setminus K;\integ)$ gives that $\widehat{H}^l_{c,\subman}(\man;\integ|U)\simeq \widehat{H}^l_{c,\partial U}(U;\integ)$.
   Let $\mathfrak{W}(\man,\subman|U)\defeq \langle\cdot , \widehat{H}^{n-k+1}_{c,\subman}(\man;\integ|U)\rangle_\subman$, that is by construction a subgroup of $\mathfrak{W}(\man,\subman)$. Let the \emph{additive subgroup} be defined as \begin{equation}\label{eq:def-additive-subalg}
      \mathfrak{W}_{add}(\man,\subman)\defeq \bigcap_{\{U_i\}\text{ open cover}}\bigvee_{i}\mathfrak{W}(\man,\subman|U_i),    \end{equation}
        with $\bigvee_{i}\mathfrak{W}(\man,\subman|U_i)$ the subgroup of $\mathfrak{W}(\man,\subman)$ generated by $\mathfrak{W}(\man,\subman|U_i)$.
Let \begin{equation}
\label{eq:def-topologically-triv-obs}
    \mathfrak{W}_{triv}(\man,\subman)\defeq \langle\cdot , \iota[\Omega_{c,\subman}^{n-k}(\man)/\Omega_{c,\subman,\integ}^{n-k}(\man)]\rangle,
\end{equation} be the space of (exponentiated) topologically trivial observables, where $\Omega_{c,\subman}^{n-k}(\man)\subset \Omega_c^{n-k}(\man)$ is the space of $n-k$-forms on $\man$ with compact support in $\interior{\man}\cup \interior{\subman}$. Finally, let $\mathfrak{A}_{add}(\man,\subman)$ be the group $\ast$-algebra generated by $\mathfrak{W}_{add}(\man,\subman)$ and $\mathfrak{A}_{triv}(\man,\subman)$ the group $\ast$-algebra generated by $\mathfrak{W}_{triv}(\man,\subman)$. Then, we can prove the following theorem:
\begin{theorem} For  $2\leq k\leq n$, the additive subalgebra is topologically trivial, \ie \begin{equation}
        \mathfrak{A}_{add}(\man,\subman) = \mathfrak{A}_{triv}(\man,\subman).
    \end{equation}
\end{theorem}
\begin{proof}
It suffices to prove $\mathfrak{W}_{add}(\man,\subman) = \mathfrak{W}_{triv}(\man,\subman)$, since these groups then clearly generate the same group $*$-algebra.

First we show ($\mathfrak{W}_{triv}(\man,\subman)\subseteq \mathfrak{W}_{add}(\man,\subman)$).  Let $\iota[w]\in \mathfrak{W}_{triv}(\man,\subman)$ and choose a representative $w\in \Omega^{n-k}_{c,\subman}(\man)$. Then for an arbitrary open cover $\{U_i\}$ of $\interior{\man}\cup\interior{\subman}$ there exists a finite $\{V_j\}\subset \{U_i\}$ sub-cover of the compact set $\supp w$. Let $\{\rho_j\}$ be a partition of unity on $\{V_j\}$: then,
\begin{equation}
    \iota[w]=\iota[\sum_j\rho_j w]=\prod_j\iota[\rho_j w].
\end{equation}
As $\iota[\rho_j w]\in \mathfrak{W}(\man,\subman|V_j)$, this means that $\iota[w]\in\bigvee_{i}\mathfrak{W}(\man,\subman|U_i)$ and since $\{U_i\}$ was arbitrary, we have $\iota[w]\in \mathfrak{W}_{add}(\man,\subman)$. 

We now show ($\mathfrak{W}_{triv}(\man,\subman)\supseteq \mathfrak{W}_{add}(\man,\subman)$). We will choose a cover $\{U_i\}$ of $\interior{\man}\cup\interior{\subman}$ for which each $U_i$ has vanishing compactly supported cohomology in degree $n-k+1$, for which it then follows that $\mathfrak{W}(\man,\subman|U_i)\subset \mathfrak{W}_{triv}(\man,\subman)$, and hence the claim follows. To show such a cover exists, note that since $\interior{\man}\cup \interior{\subman}$ is locally diffeomorphic to the upper-half space $\mathbb{H}^n$, we may choose $\{U_i\}$ to consist of open sets diffeomorphic to open balls and half-balls, which in turn are diffeomorphic to $\mathbb{R}^n$ and $\mathbb{H}^n$ respectively. In either case, we have $H^{n-k+1}_c(\mathbb{R}^n;\mathbb{Z})\cong H_{k-1}(\mathbb{R}^n;\mathbb{Z})=\{0\}$ (provided $k\geq 2$) and $H^{n-k+1}_c(\mathbb{H}^n;\mathbb{Z})=\{0\}$, where compact subsets are allowed to meet $\partial\mathbb{H}^n$; in fact $H^\bullet_c(\mathbb{H}^n;\integ)=\{0\}$ in all degrees. 
We now make use of the exact sequence of \cite[Thm. 3.5]{diffchar-compactsupport}: let $V_i\Subset U_i$ be relatively compact open subsets, whose complements in $\man$ are properly embedded submanifolds with smooth boundary. Then, the following is exact,
\begin{equation}
        \begin{tikzcd}
   0 \arrow[r] & \displaystyle \frac{\Omega^{n-k}_\sslash(\man,\man\setminus V_i)}{\Omega^{n-k}_{\sslash,\integ}(\man,\man\setminus V_i)} \arrow[r,"\iota"]& \widehat{H}^{n-k+1}_\sslash(\man,\man\setminus V_i;\integ)\arrow[r,"\charcl"] & H^{n-k+1}_{\sslash}(\man,\man\setminus V_i;\integ) \arrow[r]& 0.
    \end{tikzcd} 
\end{equation}
Taking the filtered colimit over such $V_i$, \cf \cite[Thm.~2.6.15]{Wei94}, yields the short exact sequence
\begin{equation}
        \begin{tikzcd}
   0 \arrow[r] & \displaystyle \frac{\Omega^{n-k}_{c,\partial U_i}(U_i)}{\Omega^{n-k}_{c,\partial U_i,\integ}(U_i)} \arrow[r]& \widehat{H}^{n-k+1}_{c,\subman}(\man;\integ\vert U_i)\arrow[r] & H^{n-k+1}_c(U_i;\integ) \arrow[r]& 0,
    \end{tikzcd} 
\end{equation}
where we have used that, as in \cite[Rmk. 2.1, Eq. (4.3)]{diffchar-compactsupport}, compactly supported (differential) cohomology can be computed as a colimit over relatively compact open subsets (as these and the compact subsets are cofinal in their union) and that by excision, \cf \cite[Thm. 3.8]{diffchar-compactsupport} $\widehat{H}^{n-k+1}_{c,\subman}(\man;\integ|U_i)\simeq \widehat{H}^{n-k+1}_{c,\partial U_i}(U_i;\integ)$. 
Thus $\iota:\frac{\Omega^{n-k}_{c,\partial U_i}(U_i)}{\Omega^{n-k}_{c,\partial U_i,\integ}(U_i)}\to \widehat{H}^{n-k+1}_{c,\subman}(\man;\integ\vert U_i)$ is an isomorphism and $\mathfrak{W}(\man,\subman|U_i)\subset \mathfrak{W}_{triv}(\man,\subman)$.
\end{proof}
From the definition of the characteristic class, it turns out that the product of observables with opposite characteristic class is a topologically trivial observable:
\begin{proposition} 
   Let $W_1,W_2\in\mathfrak{W}(\man,\subman)$ be two semi-local observables with $\charcl W_1=\charcl W_2$. Then, $W_1\cdot {W_2}^{-1}\in \mathfrak{W}_{triv}(\man,\subman)$. 
\end{proposition}
\begin{proof}
    The result follows from the fact that $\charcl(W_1\cdot {W_2}^{-1})=\charcl W_1-\charcl W_2$.
\end{proof}
This result can be interpreted by thinking about a composition of Wilson loop observables with opposite linking number. In the same way, for $W\in\mathfrak{W}(\man,\subman)$ and $m\in\integ$ we get $\charcl W^m=m\,\charcl W$, hence the characteristic class is not preserved by exponentiation. 

As a consequence, we get the following decomposition of $\mathfrak{W}(\man,\subman)$:
\begin{proposition}
    Let $\mathfrak{W}[z](\man,\subman)\defeq \charcl^{-1} z$ and consider the decomposition \begin{equation} \mathfrak{W}(\man,\subman)\defeq \bigsqcup_{z\in H^{n-k+1}_{c,\subman}(\man;\integ)} \mathfrak{W}[z](\man,\subman). \end{equation}
     Then, fixing an element $W_{0,z}\in \mathfrak{W}[z](\man,\subman)$ for all $z\in H^{n-k+1}_{c,\subman}(\man;\integ)$, we get \begin{equation} \mathfrak{W}[z](\man,\subman)=\{W\in \mathfrak{W}(\man,\subman)\,|\,\exists\,\iota[w]\in \mathfrak{W}_{triv}(\man,\subman)\;\textnormal{such that}\;W=W_{0,z}\cdot \iota[w]\}. \end{equation}
\end{proposition}

\subsection{Quantisation}
\label{sec:quantisation}
In this section, we shall quantise the model after constructing a Poisson structure on the space $\mathfrak{W}(\man,\subman)$. To do so, we follow the Peierls procedure, adapting the construction of \cite[\S 5]{Becker_2017} (where the authors construct a Poisson bracket on $\mathfrak{W}(\man)$) to the case of a spacetime $\man$ with boundary $\partial\man$ and corners, \ie with a Cauchy surface $\Sigma$ with $\partial\Sigma\neq 0$.

Consider the symplectic form given by \eqref{eq:symplecticform}
\begin{equation} \Omega=\int_\Sigma \delta A\wedge \delta\ast \di A-\int_{\partial\Sigma}\delta\varphi\wedge\delta\ast \di A, \end{equation} so that $\partial\man=\Sigma\cup\Gamma$ is decomposed in a spacelike and a timelike component, with $\subman\subset\Gamma$. Let $W\in\mathfrak{W}(\man,\subman)$ be a semi-local observables. The Hamiltonian vector field of $W$ is by definition $\Xi_W\defeq (h,[\xi_W,\zeta_W])\in T_h\mathfrak{C}_{sol}(\man,\subman)$ such that \begin{equation} \label{eq:def-ham-vec-field} \Omega_h([\xi_W,\zeta_W],[\alpha,\psi])=\langle W^{(1)}(h),[\alpha,\psi]\rangle\quad\forall\,[\alpha,\psi]\in T_h\mathfrak{C}_{sol}(\man,\subman), \end{equation}
where the functional derivative $W^{(1)}$ is computed in Proposition \ref{prop:derivative-observables}.
The vector field $\Xi_W$ is understood as composed by two Hamiltonian vector fields $\Xi_W^{\textnormal{Re}},\,\Xi_W^{\textnormal{Im}}$ for the real and imaginary part of $W$, so that $\Omega(\Xi_W^{\textnormal{Re}})+i\Omega(\Xi_W^{\textnormal{Im}})=W^{(1)}$.
We start observing that, by Stokes's theorem
\begin{equation}
\label{eq:computation-hamvecfield-edgemodes}
    \begin{aligned}
        &\int_{\Sigma_+} i^\ast\alpha\wedge i^\ast\ast \di\xi_W- i^\ast\xi_W\wedge i^\ast\ast \di\alpha-\int_{\partial\Sigma_+}\psi \wedge i^\ast\ast \di\xi_W-\zeta_W \wedge i^\ast\ast \di\alpha\\-&\int_{\Sigma_-} i^\ast\alpha\wedge i^\ast\ast \di\xi_W- i^\ast\xi_W\wedge i^\ast\ast \di\alpha+\int_{\partial\Sigma_-}\psi \wedge i^\ast\ast \di\xi_W-\zeta_W \wedge i^\ast\ast \di\alpha\\=&\int_{\man} \di(\alpha\wedge \ast \di\xi_W- \xi_W\wedge \ast \di\alpha)\\-&\int_\Gamma i^\ast\alpha\wedge i^\ast\ast \di\xi_W- i^\ast\xi_W\wedge i^\ast\ast \di\alpha+\int_\Gamma \di(\psi \wedge i^\ast\ast \di\xi_W-\zeta_W \wedge i^\ast\ast \di\alpha)\\=&\int_\man \xi_W\wedge\ast \codi \di\alpha-\alpha\wedge\ast \codi \di \xi_W\\+&\int_\Gamma (\di\psi-\alpha)\wedge\ast \di\xi_W-(\di\zeta_W-\xi_W)\wedge\ast \di\alpha+\psi\wedge\ast \codi \di\xi_W-\zeta_W\wedge\ast \codi \di\alpha.
    \end{aligned}
\end{equation}
Consider $[\alpha,\psi]\in\Omega^{k-1}(\man,\subman)/\di\Omega^{k-2}(\man,\subman)$ such that $\iota[\alpha,\psi]$ satisfies the equations of motion \eqref{eq:extension-PMC}, \ie 
\begin{equation}
    \left\{\begin{aligned}
    &\codi \di\alpha=0\quad &\textnormal{on}\;\man,\\ 
       &c_\partial\codi_\subman (i^\ast \alpha-\di\psi)=0\quad &\textnormal{at}\;\subman, \\
         &\nor{\Gamma} \di\alpha +c_\partial(i^\ast \alpha-\di\psi)=0\quad &\textnormal{at}\;\subman,\\
        &\nor{\Gamma} \di\alpha=0\quad &\textnormal{at}\;\Gamma\setminus\subman.
    \end{aligned}\right.
\end{equation}
Using these in \eqref{eq:computation-hamvecfield-edgemodes}, we get 
\begin{equation}
    \begin{aligned}
       &\int_{\Sigma_+} i^\ast\alpha\wedge i^\ast\ast \di\xi_W- i^\ast\xi_W\wedge i^\ast\ast \di\alpha-\int_{\partial\Sigma_+}\psi \wedge i^\ast\ast \di\xi_W-\zeta_W \wedge i^\ast\ast \di\alpha\\-&\int_{\Sigma_-} i^\ast\alpha\wedge i^\ast\ast \di\xi_W- i^\ast\xi_W\wedge i^\ast\ast \di\alpha+\int_{\partial\Sigma_-}\psi \wedge i^\ast\ast \di\xi_W-\zeta_W \wedge i^\ast\ast \di\alpha\\=-&\int_\man \alpha\wedge\ast \codi \di \xi_W+\int_\subman (c_\partial^{-1}\nor{\Gamma} \di\xi_W+\xi_W-\di\zeta_W)\wedge\hodge{\Gamma} \nor{\Gamma} \di\alpha+\int_\Gamma \psi\wedge\ast \codi \di\xi_W.
    \end{aligned}
\end{equation}
This way, we find the \emph{retarded/advanced effects} $(h,2\pi i W(h)[\xi^\pm_W,\zeta^\pm_W])\in T_h\mathfrak{C}(\man,\subman)$ (which are tangent vector fields on the off-shell field configurations space $\mathfrak{C}(\man,\subman)$): for $j_W\defeq -\ast^{-1}\curv W$, these are defined as the solutions of
\begin{equation}
\label{eq:adv-ret-effects}
    \left\{\begin{aligned}
        &\codi \di\xi^\pm_W=j_W\quad&\textnormal{on}\;\man,\\
        &\nor{\Gamma} \di\xi^\pm_W+c_\partial(\xi^\pm_W-\di\zeta^\pm_W)=0\quad&\textnormal{at}\;\subman,\\
        &c_\partial\codi_\subman (i^\ast \xi_W^\pm-\di\zeta_W^\pm)=\nor{\subman}j_W\quad&\textnormal{at}\;\subman,\\
        &\nor{\Sigma_\mp}\di\xi_W^\pm=0,\;i^\ast_{\Sigma_\mp}\xi_W^\pm=0\quad&\textnormal{at}\;\Sigma_\mp,\\        &\nor{\partial\Sigma_\mp}\di\xi_W^\pm=0,\;i^\ast_{\partial\Sigma_\mp}\zeta_W^\pm=0\quad&\textnormal{at}\;\partial\Sigma_\mp,\end{aligned}\right.
\end{equation}
which satisfy the equation
\begin{equation}
    \begin{aligned}
       -&\int_\man \alpha\wedge\ast \codi \di \xi^\pm_W+\int_\subman (c_\partial^{-1}\nor{\Gamma} \di\xi^\pm_W+\xi^\pm_W-\di\zeta^\pm_W)\wedge\hodge{\Gamma} \nor{\Gamma} \di\alpha+\int_\Gamma \psi\wedge\ast \codi \di\xi^\pm_W\\=&\frac{1}{2\pi i W(h)}\langle W^{(1)}(h),[\alpha,\psi]\rangle\quad\forall\,[\alpha,\psi]\in T_h\mathfrak{C}_{sol}(\man,\subman).
    \end{aligned}
\end{equation}
With a suitable small gauge transformation $\iota[\xi_W^\pm+\di\Lambda^\pm,\zeta_W^\pm+\Lambda^\pm]=\iota[\underline{\xi_W^\pm},\underline{\zeta_W^\pm}]$ we can choose a co-closed representative\footnote{This is possible as the Lorenz and the unitary gauge are reachable through a gauge transformation $\iota[\di\Lambda,\Lambda]$ with $\Box \Lambda^\pm=-\codi \xi_W^\pm$ on $\man$ and $\Lambda^\pm=-\zeta_W^\pm$ at $\subman$, with initial/final value problem $\nor{\Sigma_\mp}\di\Lambda^\pm=0,\;i^\ast_{\Sigma_\mp}\Lambda^\pm=0$.} for $\xi^\pm_W$, \ie implement the Lorenz and the unitary\footnote{An important point is that choosing the unitary gauge does not discard boundary observables from the picture: indeed, it is just a choice within the gauge equivalence class of Hamiltonian vector fields for $W$.} gauge fixings $\codi \underline{\xi^\pm_W}=0$, $\underline{\zeta^\pm_W}=0$. 
With these choices, \eqref{eq:adv-ret-effects} becomes
\begin{equation}
\label{eq:hamvec-edgemodes-gaugefixed}
    \left\{\begin{aligned}
        &\Box\underline{\xi^\pm_W}=j_W\quad&\textnormal{on}\;\man,\\
        &\nor{\Gamma} \di\underline{\xi^\pm_W}+c_\partial\underline{\xi^\pm_W}=0\quad&\textnormal{at}\;\subman,\\
        &c_\partial\codi_\subman i^\ast \underline{\xi_W^\pm}=\nor{\subman}j_W\quad&\textnormal{at}\;\subman,\\
        &\nor{\Sigma_\mp}\di\underline{\xi_W^\pm}=0, \;i^\ast_{\Sigma_\mp}\underline{\xi_W^\pm}=0\quad&\textnormal{at}\;\Sigma_\mp,\\&\nor{\partial\Sigma_\mp}\di\underline{\xi_W^\pm}=0\quad&\textnormal{at}\;\partial\Sigma_\mp.
    \end{aligned}\right.
\end{equation}
A solution to \eqref{eq:hamvec-edgemodes-gaugefixed} can be constructed as \begin{equation} \label{eq:def-green-operators} \underline{\xi^\pm_W}=G^\pm_\Gamma j_W, \end{equation}
where $G^\pm_\Gamma$ is the retarded/advanced Green operator of $\Box$ with the prescribed boundary conditions given in \eqref{eq:hamvec-edgemodes-gaugefixed}. It acts on compactly supported coclosed $(k-1)$-forms, such as $j_W$, which is coclosed because $\curv W$ is closed. For $k=2$, $\subman=\partial\man$ timelike and constant $c_\partial>0$, existence and uniqueness of $G^\pm_\Gamma$ are shown in Theorem \ref{thm:main} of Appendix \ref{appendix:propagators}, where these operators are denoted $G^\pm$ and the conditions on $\Sigma_\mp$ are replaced by a condition on the support. In this case the solution is unique. In the remaining cases with $c_\partial\neq0$ (higher form degree, $\subman\subsetneq\Gamma$, or $c_\partial<0$) we assume the following: for every $W\in\mathfrak{W}(\man,\subman)$, the system \eqref{eq:hamvec-edgemodes-gaugefixed}, supplemented by the PMC condition $\nor{\Gamma}\di\underline{\xi^\pm_W}=0$ on $\Gamma\setminus\subman$, has a retarded/advanced solution depending linearly on $j_W$, and the resulting operators $G^\pm_\Gamma$ are formally adjoint to each other. For $\subman\subsetneq\Gamma$ such a solution is unique only up to residual gauge transformations, \ie small gauge transformations $(\underline{\xi^\pm_W},0)\mapsto(\underline{\xi^\pm_W}+\di\Lambda,i^\ast\Lambda)$ preserving the Lorenz and unitary gauge conditions. For $k=2$ these are given by $\Lambda$ with $\Box\Lambda=0$ and $i^\ast\Lambda=0$ on $\subman$, with no condition on $\Gamma\setminus\subman$; they do not change $\iota[\underline{\xi^\pm_W},0]$. The case $c_\partial=0$ is excluded here: the third equation in \eqref{eq:hamvec-edgemodes-gaugefixed} then reads $\nor{\subman}j_W=0$, a condition on the source that does not follow from $\codi j_W=0$.

The Hamiltonian vector field $\Xi_W=(h,2\pi i W(h)[\underline{\xi_W},0])$, solution of \eqref{eq:def-ham-vec-field} can be then obtained as \begin{equation} \label{eq:def-pauli-jordan}
    \underline{\xi_W}\defeq \underline{\xi_W^+}-\underline{\xi_W^-}\equiv  G_\Gamma j_W,
\end{equation}
where $G_\Gamma\defeq G^+_\Gamma-G^-_\Gamma$ is the Pauli-Jordan operator.

This way we get a Poisson bracket on $\mathfrak{W}(\man,\subman)$: for $W_1,W_2\in\mathfrak{W}(\man,\subman)$ 
\begin{equation}
\label{eq:peierls-bracket}
\begin{aligned}
    &\{W_1,W_2\}(h)\defeq \Omega_h(\Xi_{W_1},\Xi_{W_2})=
    -4\pi^2 (W_1\cdot W_2)(h)\langle G_\Gamma j_{W_1},j_{W_2}\rangle_\man=-\langle W_1^{(1)},G_\Gamma W_2^{(1)}\rangle(h).
    \end{aligned}
\end{equation}
For $\subman=\emptyset$ this is the Poisson bracket of \cite[Eqs.~(5.9)--(5.10)]{Becker_2017} with coupling $\lambda=1$. The definition is extended, imposing bilinearity, to a Poisson structure on $\mathfrak{A}(\man,\subman)$.

We quantise the system by the standard procedure of Weyl quantisation, \cf \cite{Slawny1972}, to obtain the $C^\ast$-algebra $(\mathfrak{A}(\man,\subman),\star,^\ast)$ generated by elements of $\mathfrak{W}(\man,\subman)$ such that, for $W, W_1,W_2\in\mathfrak{W}(\man,\subman)$
\begin{align}
    &\qquad W^\ast\defeq W^{-1},\\
    &\begin{aligned}
    \label{eq:starprod}
        W_1\star W_2&\defeq (W_1\cdot W_2)\,\exp\left(\frac{i}{2}\{W_1,W_2\}(0)\right)\\& =(W_1\cdot W_2)\,\exp\left(-2\pi^2 i \langle G_\Gamma j_{W_1},j_{W_2}\rangle_\man\right).
    \end{aligned}
\end{align}
Here $\{W_1,W_2\}(0)$ is the value of the bracket at the trivial configuration $h=0$. With this sign $[W_1,W_2]_\star=2i\sin\left(\frac{1}{2}\{W_1,W_2\}(0)\right)W_1\cdot W_2=i\{W_1,W_2\}+\ldots$, as in canonical quantisation. This is the opposite sign to \cite[\S 6]{Becker_2017}.
\begin{remark}[Non-trivial centre of $\mathfrak{W}(\man,\subman)$]
\label{rmk:superselection-sectors}
    From \eqref{eq:starprod}, any flat generator of the algebra $\mathfrak{A}(\man,\subman)$, \ie for $\overline{W}\in\mathfrak{W}(\man,\subman)$ with $\curv \overline{W}=0$,\begin{equation} [\overline{W},W]_\star=0\quad \forall\, W\in\mathfrak{W}(\man,\subman). \end{equation} Such elements are central\footnote{They do not exhaust the centre, even in the on-shell algebra, obtained by identifying generators that agree on $\mathfrak{C}_{sol}(\man,\subman)$. By \eqref{eq:flat-sym-adjoint-final} below, an electric flux operator $U^{(e)}_{t,w}$ is central whenever $\Phi_{t,w}$ is trivial, although in general it is not flat and acts non-trivially on solutions. For $\subman=\emptyset$ the radical of the on-shell presymplectic structure is computed in \cite[Lemmas 6.5 and 6.6]{Becker_2017}; for non-compact Cauchy surfaces it can contain electric as well as magnetic charges.}. From the exactness of the middle row of the commutative diagram \eqref{commutativediag-compactsupp-degree-l} we define 
    \begin{equation}
        \mathfrak{W}_S(\man,\subman)\defeq \{\kappa(\Delta),\,\Delta\in H^{n-k}_{c,\subman}(\man;\unit)\}.
    \end{equation}
\end{remark}
We can understand the fact that the algebra has a non-trivial centre, hence superselection sectors, from the fact that in $\mathfrak{A}(\man,\subman)$ there are, by construction, no observables charged under the magnetic flat symmetries discussed in Remark \ref{rmk:flat-transf-sym-conservedcharge}.
\begin{remark}[Superselection and the magnetic flat symmetry]
  \label{rmk:superselection-highersym}
     Let $a\in H^{n-k}_{c,\subman}(\man;\re)$ and consider the one-parameter group $\re \ni t\mapsto U^{(m)}_{t,a}=\iota[t w_a]$, for $w_a\in\Omega^{n-k}_{c,\subman}(\man)$, $\di w_a=0$ a closed representative of $a$. Then, for any configuration $h\in\mathfrak{C}(\man,\subman)$, we get from \eqref{eq:pairing-toptrivial-h},
     \begin{equation} \label{eq:smearing-magnetic-charge}U^{(m)}_{t,a}(h)=\exp\left(2\pi i t(-1)^k\left(\int_\man \curv h\wedge w_a-\int_\subman \cov h\wedge i^\ast w_a\right)\right). \end{equation}
     Let $\mathcal{S}=(\interior{\mathcal{S}},\mathcal{S}^\partial)\in Z_{k}(\man,\subman;\integ)$: weakening the smoothness of $U^{(m)}_{t,a}$, assume that $w_a=\delta_{\mathcal{S}}$, \ie the Poincar\'e dual
      of $\mathcal{S}$, which is closed as $\di\delta_{\mathcal{S}}=\partial\mathcal{S}=0$. From this, we get
     \begin{align}
     \label{eq:distr-limit-mag-charge}
         U_t^{(m)}(\mathcal{S})(h)\defeq\exp\left(2\pi i t \left(\int_{\interior{\mathcal{S}}} \curv h+\int_{\mathcal{S}^\partial} \cov h\right)\right)=\exp(2\pi i t Q^{(m)}_h(\interior{\mathcal{S}},\mathcal{S}^\partial)),
     \end{align}
     where $Q^{(m)}_h$ is the conserved charge constructed in \eqref{eq:conserved-charge-U(1)U(1)-magnetic}, and $U^{(m)}$ is understood as the \emph{magnetic-$\unit$ symmetry operator}, \cf \cite[Sec. 4.1]{Gaiotto_2015}, extended to relative setting. Since $Q^{(m)}_h\in \integ$, the operator $U_t^{(m)}(\mathcal{S})$ is 1-periodic. For this reason, we can consider observables \eqref{eq:smearing-magnetic-charge} as the smeared analogues of magnetic-$\unit$ symmetry operators. The observables which would be charged under these, \ie $T:\mathfrak{C}(\man,\subman)\rightarrow \co$ such that 
     \begin{equation}
        U_t^{(m)}(\mathcal{S})\star T\star U_t^{(m) \;-1}(\mathcal{S})=e^{2\pi i t l(\mathcal{S},T)} T,
    \end{equation}
    where $l(\mathcal{S},T)\in \integ$ is the linking number of $\mathcal{S}$ with the support of $T$, are the so-called \emph{'t Hooft line} observables. Since, by construction, 't Hooft line observables are not in $\mathfrak{A}(\man,\subman)$,  $U_t^{(m)}$ is superselected, and the symmetry operators label superselection sectors.
\end{remark}
On the other hand, by construction there are observables in $\mathfrak{A}(\man,\subman)$ which are charged under the $H^{k-1}(\man,\subman;\unit)$ electric flat symmetry. 
\begin{remark}[Electric flat symmetry operator]
\label{rmk:flat-sym-operator}
     Let $w\in\Omega^{k}_{c,\subman}(\man)$ such that $\di w=0$, $i^\ast w=0$ and 
     \begin{align}
     \label{eq:closure-condition-flatsym}
         \di ( G_\Gamma (\codi w),0)=( \di G_\Gamma (\codi w),i^\ast G_\Gamma (\codi w)) = 0,
     \end{align} and consider the one-parameter group $\re\ni t\mapsto U^{(e)}_{t,w}\defeq \iota[t \ast w]\in\mathfrak{W}(\man,\subman)$.  For $h\in\mathfrak{C}(\man,\subman)$, we get
     \begin{equation}\label{eq:smearing-electric-charge}
         \begin{aligned} U_{t,w}^{(e)}(h)=&\exp\left(2\pi it(-1)^k\left(\int_\man \curv h\wedge \ast w-\int_\subman \cov h\wedge i^\ast \ast w\right)\right)\\=&\exp\left(2\pi i(-1)^{k}t\left((-1)^{k(n-k)}\int_\man \ast \curv h\wedge w-(-1)^{(k-1)(n-k)}\int_\subman \hodge{\subman}\cov h\wedge \nor{\subman} w\right)\right). \end{aligned}
     \end{equation}
     The observables $U_{t,w}^{(e)}$ implement the flat transformations $\kappa(\Phi_{t,w})$, which lie in the identity component given by the image of $H^{k-1}(\man,\subman;\re)$ under the left vertical map in \eqref{commutativediag-degreek-relative}: for $W\in \mathfrak{W}(\man,\subman)$, using \eqref{eq:pairingW-toptrivial},
     \begin{equation}
     \begin{aligned}
     \label{eq:flat-sym-adjoint}
          U_{t,w}^{(e)} \star W \star U_{t,w}^{(e)\;-1}&=\exp \left(4\pi^2 i(-1)^{k+1}t \langle G_\Gamma (\codi  w), \ast^{-1} \curv W\rangle\right)\, W\\&= W(\iota[2\pi (-1)^{k+1}t (G_\Gamma (\codi w),0)])W.
     \end{aligned}
     \end{equation}
    Because of the relative closure condition \eqref{eq:closure-condition-flatsym}, $(G_\Gamma (\codi  w),0)$ represents a cohomology class $\mathscr{I}[G_\Gamma (\codi  w),0]\in H^{k-1}(\man,\subman;\re)$ through the de Rham isomorphism $\mathscr{I}$ in \eqref{eq:derham-homom-rel}. This defines the element $\Phi_{t,w}\in H^{k-1}(\man,\subman;\unit)$
    \begin{equation}
        \Phi_{t,w}(z)\defeq \exp \left(2\pi i\mathscr{I}[2\pi (-1)^{k+1}t\, G_\Gamma (\codi  w),0](z)\right),\quad \forall \; z\in Z_{k-1}(\man,\subman;\integ).
    \end{equation}
    This way, using commutativity of \eqref{commutativediag-degreek-relative}, we get 
    \begin{equation}
     \begin{aligned}
     \label{eq:flat-sym-adjoint-final}
          U_{t,w}^{(e)} \star W \star U_{t,w}^{(e)\;-1}=W(\kappa(\Phi_{t,w})) W,
     \end{aligned}
     \end{equation}
     \ie the observables $U_{t,w}^{(e)}$ implement the flat transformations $\kappa(\Phi_{t,w})$. We stress that flat transformations with non-zero torsion class, \cf Remark \ref{rmk:torsion-flat-transf}, are not reached, since $\Phi_{t,w}$ lies in the identity component.
     
\end{remark}

\subsection{Algebraic states}
We construct the algebraic analogues of the \emph{states of definite magnetic/electric flux} defined in \cite{Freed_2007}, that we adapt also to the relative cohomology case.
\begin{definition}[States of definite relative magnetic flux] 
    \label{def:state-definite-mag}
    Let $B\in H^k(\man,\subman;\integ)$, and let $\omega_B^{(m)}:\mathfrak{A}(\man,\subman)\rightarrow \co$ be a positive and normalised state. We say that $\omega_B^{(m)}$ is a $B$-\emph{relative magnetic flux state}, with magnetic flux $B$, if for all $\Delta\in H^{n-k}_{c,\subman}(\man;\unit)$
\begin{equation}
   \omega_B^{(m)}(\kappa(\Delta))=((-1)^k B\smile \Delta)(\mu,\mu^\partial).
\end{equation}
\end{definition}
The motivation behind this definition is simple: from \eqref{eq:pairing-flat-h}, observables of the form $\kappa(\Delta)\in \mathfrak{W}(\man,\subman)$ are the one measuring the magnetic flux sector of a configuration. Hence, these are states that are, roughly speaking, supported on the sector $\mathfrak{C}[B](\man,\subman)$, \cf \eqref{eq:def-sectors-fieldconfig}.

Now we define states of definite electric flux, which in \cite{Freed_2007} are understood as the eigenstates of flat symmetries. We rephrase this for algebraic states.
\begin{definition}[States of definite relative electric flux]
\label{def:state-definite-elec}
    Let $E\in H^{n-k}(\man,\partial\man\setminus \subman;\re)$, and let $\omega_E^{(e)}:\mathfrak{A}(\man,\subman)\rightarrow\co$ be a positive and normalised state. We say that $\omega_E^{(e)}$ is a $E$-\emph{relative electric flux state}, with electric flux $E$, if for all the symmetry operators $U_{t,w}^{(e)}$ defined in \eqref{eq:smearing-electric-charge},
    \begin{equation}
        \omega_E^{(e)}(U_{t,w}^{(e)})=\exp\left(2\pi i t\langle E,[w]\rangle \right),\quad t\in\re,
    \end{equation}
    where $\langle E,[w]\rangle$ is the pairing given by Lefschetz duality, \cf \eqref{eq:compactly-supp-lefschetz} with real coefficients.
\end{definition}

\section{Thickened gluing interface}
\label{sec:thickening}
From the point of view of relative differential cohomology, the subregion $\subman$ with respect to which we relativise is not restricted to be a subregion of the boundary $\partial\man$. This allows for implementing a ``thickening'' of the gluing subregion.
\begin{definition}[Thickening of $\subman$]
\label{def:thickening}
Let $\subman\subseteq\partial \man$. We say $\submant\subset \man$ is a \emph{thickening of $\subman$} if, topologically, $\submant\simeq \subman\times [0,1)$, \ie if $\submant$ is a collar neighborhood of $(\interior{\man},\subman)$. We define the embedding $i:\subman\rightarrow \submant$ as the map $\subman\ni p\mapsto i(p)\defeq (p,0)$. Moreover, we say that $\chi\in C^\infty(\man)$ is a \emph{cutoff function for $\submant$} if $\supp \chi\subset \submant$ closed in $\man$ and $\chi|_\subman=1$, \eg $\chi(y,r)=\rho(r)$ in collar coordinates $(y,r)\in\subman\times [0,1)$ with $\rho\in C^\infty_c([0,1))$, $\rho=1$ near $0$.
\end{definition}
\noindent Let $\submant$ be a thickening of $\subman$, and the space of field configurations be $\mathfrak{C}(\man,\submant)\defeq \widehat{H}^k(\man,\submant;\integ)$: we define the action 
\begin{equation}
\label{eq:thickened-action}
    \widetilde{S}_\chi(h)\defeq \frac{1}{2} \int_\man \curv h\wedge\ast\curv h+\frac{1}{2}c_\partial \int_\subman i^\ast \cov h\wedge \hodge{\subman} i^\ast \cov h+\frac{1}{2} c_\submant \int_\submant \chi^2\cov h \wedge\ast\cov h, 
\end{equation}
for $c_\submant,\,c_\partial\in\re$ coupling constants\footnote{From dimensional analysis, we get $[c_\submant]=[l]^{-2}$ and $[c_\partial]=[l]^{-1}$.}. 

Comparing this action with the one given in \eqref{eq:def-action}, we have an additional contribution on the subregion $\submant$: heuristically, by shrinking $\submant$ to an interface $\subman$, this contribution disappears.
The action \eqref{eq:thickened-action}, for topologically trivial fields, has the same form of the \emph{Stueckelberg action}, \cf \cite{RUEGG_2004}, which models a gauge-invariant mechanism to give mass to the $\unit$-gauge field. Physically, by allowing $\submant$ to be a subregion of $\man$, rather than of $\partial\man$, the edge mode degrees of freedom become a \emph{relative field theory} supported on $\submant$. This is tantamount to taking a $\unit$-charged field supported on $\submant$. For this reason, the action can be understood as a limiting case of \emph{scalar electrodynamics}.
\begin{remark}[Relation with scalar electrodynamics]
    For simplicity, we set $k=2$. Let $h\in\mathfrak{C}(\man,\submant)$ be an electromagnetic background coupled to a $\unit$-charged field on $\submant$, and let $\varphi_j\defeq \varphi|_{U_j}$ be the (thickened) edge mode degree of freedom of $h$ in a local trivialisation $\{U_j\}$, \ie $\cov h|_{U_j} = A|_{U_j}-\di \varphi_j$. Let $\chi\in C^\infty(\submant)$ be a scalar field supported on $\submant$, and let \begin{equation}
    \label{eq:def-psi}
        \psi_j(x)\defeq \chi(x) e^{-2\pi i\varphi_j(x)},\quad x\in U_j,
    \end{equation} which define a section of the associated line bundle over $\submant$; it is a well-defined function only in the local trivialisation $\{U_j\}$.
    
    The action for the (locally defined) Maxwell field $A\in\Omega^1(\man)$ minimally coupled with the scalar complex field $\psi$ has the renowned expression
    \begin{equation}
\label{eq:landau-ginzburg}
\begin{aligned} 
S(A,\psi)\defeq \frac{1}{2}\int_\man \di A\wedge\ast \di A+\frac{1}{2}c\int_\submant \overline{\di_A \psi}\wedge\ast \di_A \psi,
\end{aligned}
\end{equation}
where we have defined the \emph{covariant derivative} $\di_A\psi\defeq (\di+2\pi iA)\psi$.

Then, if $\iota[A,\varphi]$ is a local trivialisation for $h$, using the identity 
\begin{equation} \label{eq:identity-covariant-der} \di_A\psi=e^{-2\pi i\varphi}(\di\chi+2\pi i\chi\cov\iota[A,\varphi]), \end{equation}
we get that 
\begin{equation}
    S(A,\psi)=\frac{1}{2} \int_\man \curv h\wedge\ast\curv h+\frac{1}{2} c\int_\submant \di\chi\wedge \ast \di \chi+4\pi^2  \chi^2\cov h \wedge\ast\cov h.
\end{equation}
If we take $\chi$ to be non-dynamical, for $c_\submant=4\pi^2 c$ this matches the bulk term of \eqref{eq:thickened-action}. 
\end{remark}
Some physical insight is also achieved from the comparison of the action \eqref{eq:thickened-action} with the Lagrangian of the \emph{Ginzburg-Landau model for superconductivity}. Indeed, the usual explanation of superconductivity in terms of spontaneous symmetry breaking, for which we refer to \cite[\S 21.6]{Weinberg:1996kr}, uses the fact that the interaction of the electromagnetic field with a superconducting condensate gives mass to the gauge field, which leads to the renowned \emph{Meissner effect}, \ie the exclusion of the magnetic field lines from a superconductor. Our model involves a complex scalar field $\psi$ defined in \eqref{eq:def-psi}, which in the Ginzburg-Landau model is understood as the order parameter, \ie a measure of the local density of superconducting electrons. The phase $\varphi$ corresponds to the Goldstone mode for the broken symmetry, while we consider the modulus field $\chi$ as a fixed, non-dynamical background configuration, to which we assign the role of a cutoff function for $\submant$. In other words, we are working at a fixed order parameter.

    Taking the variation of the action \eqref{eq:thickened-action}, and defining the function $m_\chi^2\defeq c_\submant \chi^2\in C^\infty(\submant)$, we get the equations of motion:
\begin{equation}
\label{eq:eom-edgemodes-thickened} 
\left\{\begin{aligned}
    &\di\ast \curv h=(-1)^{k+1}m_\chi^2\ast\cov h\quad&\textnormal{in}\;\man,\\
    &\di(m_\chi^2\ast\cov h)=0\quad&\textnormal{in}\;\man,\\ 
   &c_\partial\di\hodge{\subman} i^\ast\cov h=(-1)^k c_\submant i^\ast\ast\cov h\quad &\textnormal{at}\;\subman,\\
    &i^\ast\ast \curv h + c_\partial \hodge{\subman} i^\ast\cov h=0\quad &\textnormal{at}\;\subman,        
    \end{aligned}\right.
\end{equation}
where the second equation follows from the first.
We interpret these equations as follows: the first is the Maxwell equation, coupled to a source (electric) current $j_\chi(h)\defeq m_\chi^2\ast\cov h\in \Omega^{n-k+1}(\submant)$\footnote{For $h$ topologically trivial and $k=2$, using the identity \eqref{eq:identity-covariant-der}, we get that $j_\chi(\iota[A,\varphi])=-ic_\submant/(4\pi)(\overline{\psi}\ast \di_A \psi-\psi\ast\overline{\di_A\psi})$, which is the scalar electrodynamics current.} supported on $\submant$. The second states that the current $j_\chi(h)$ is closed, \ie conserved. The third is the dynamics associated with the edge region $\subman$, while the fourth is a gauge invariant boundary condition on $\subman$. Taking the limit $c_\submant\rightarrow 0$, we recover the equations of motion \eqref{eq:eom} of the non-thickened case.

We can unravel the link with the Stueckelberg model by gauge-fixing. Restricting to topologically trivial configurations $h=\iota[A,\varphi]$, we get
\begin{equation}
\label{eq:eom-edgemodes-thickened-trivial} 
\left\{\begin{aligned}
    &\codi \di A=-m_\chi^2(A-\di\varphi)\quad&\textnormal{in}\;\man,\\
   &\codi(m_\chi^2(A-\di\varphi))=0\quad&\textnormal{in}\;\man,\\ 
   &c_\partial \codi_\subman i^\ast (A-\di\varphi)=-c_\submant \nor{\subman} (A-\di\varphi)\quad &\textnormal{at}\;\subman, \\
    &\nor{\subman} \di A+c_\partial i^\ast (A-\di\varphi)=0\quad &\textnormal{at}\;\subman.
    \end{aligned}\right.
\end{equation}
With a small gauge transformation, we gauge-fix this set of equations to the Lorenz gauge $\codi \underline{A}=0$ on $\man$ and the unitary gauge $\underline{\varphi}=0$ on $\subman$. The important point is that the unitary gauge fixing can't be achieved on the whole $\submant$ together with Lorenz gauge fixing of $A$. This way, defining the \emph{$\varphi$-current} $\underline{J_{\chi}}(\varphi)\defeq m_\chi^2 \di\underline{\varphi}\in \Omega^{k-1}(\submant)$.
\begin{equation}
\label{eq:eom-edgemodes-thickened-gaugefixed} 
\left\{\begin{aligned}
    &(\Box+m_\chi^2)\underline{A}=\underline{J_{\chi}}(\varphi)\quad&\textnormal{in}\;\man,\\
    &\codi(m_\chi^2 \underline{A})=\codi \underline{J_{\chi}}(\varphi)\quad&\textnormal{in}\;\man,\\
    &c_\partial \codi_\subman i^\ast \underline{A}=-c_\submant \nor{\subman}\underline{A}+\nor{\subman}\underline{J_{\chi}}(\varphi)\quad &\textnormal{at}\;\subman,\\
    &\nor{\subman} \di \underline{A}+c_\partial i^\ast \underline{A}=0\quad &\textnormal{at}\;\subman.   
    \end{aligned}\right.
\end{equation}
 The equations of motion are then recast in the nicer form of the \emph{Proca equation} with mass term $m_\chi^2$, coupled to the $\varphi$-current $\underline{J_{\chi}}(\varphi)$ and supplemented with a Robin $\Box$-normal boundary condition, \cf \cite[Def. 12]{Rubens_2020}. The price to pay is that the $\varphi$-current $\underline{J_{\chi}}(\varphi)$ is not conserved: indeed, it is an artefact of gauge fixing, and only the source current $j_\chi(h)$ defined above is conserved.

 Following slavishly the covariant phase-space techniques employed in Section \ref{sec:sympl-struct}, we derive the symplectic structure on the phase space of solutions to Equations \eqref{eq:eom-edgemodes-thickened} that satisfy PMC boundary conditions at $\Gamma\setminus\partial\submant$, \cf Remark \ref{rmk:PMC-PEC-bcs}, obtaining
\begin{equation}
\label{eq:sympl-structure-thickened}
    \begin{aligned}
       \widetilde{\Omega}_\chi=\Omega+\Omega_{\submant}=\int_\Sigma \delta A\wedge \ast \di\delta A-\int_{\partial\Sigma}\delta\varphi\wedge\ast \di \delta A -\int_\Sigma \delta\varphi\wedge\delta j_\chi(A,\varphi).
    \end{aligned}
\end{equation}
We comment on the breaking of the relative $k-1$-form symmetry at $\submant$, which is a consequence of the presence of $\unit$-charged matter fields, \ie the edge modes.
\begin{remark}[Flat transformations and conserved charges]
\label{rmk:flat-transf-sym-conservedcharge-thickened}
    Following the construction of Remark \ref{rmk:flat-transf-sym-conservedcharge}, for $\xi\in H^{k-1}(\man,\widetilde{\subman};\re)$ and a closed representative $(A_\xi,\varphi_\xi)\in\Omega^{k-1}(\man,\widetilde{\subman})$, Noether's theorem gives the conserved charge
    \begin{equation}
    \label{eq:conserved-charge-symplectic-thickened}
    \begin{aligned}
    \widetilde{Q}_\xi(h)\defeq \widetilde{\Theta}_h(\iota[A_\xi,\varphi_\xi])&=\int_\Sigma A_\xi\wedge\ast\curv h-\varphi_\xi \wedge j_\chi(h)-\int_{\partial\Sigma}\varphi_\xi\wedge \ast \curv h.\\&\equiv\int_\Sigma A_\xi\wedge \ast \curv h-\varphi_\xi \wedge j_\chi(h)+c_\partial \int_{\partial\Sigma}\varphi_\xi \wedge \hodge{\subman} \cov h.
    \end{aligned}
    \end{equation} 
    Since $j_\chi$ acts as a source term in the equations of motion and $\supp j_\chi\subset \submant$, the conserved charge $\widetilde{Q}^{(e)}_h(\mathcal{S},\mathcal{R})$ derived as in Remark \ref{rmk:flat-transf-sym-conservedcharge} is topological only on $\man\setminus \submant$, \ie on cycles $(\mathcal{S},\mathcal{R})$ that do not intersect $\submant$. 
\end{remark}

 Due to the hurdle of solving the equations \eqref{eq:eom-edgemodes-thickened-gaugefixed} explicitly, we don't attempt in this work the construction of an algebra of observables for the thickened theory. We provide in Appendix \ref{appendix:pontrdual-rel}, \cf Equations \ref{eq:pontryagin-pairing-thickened}, an adaptation of Pontryagin pairing which is compatible with the thickened case. 
 However, we highlight that the main results of the paper, \ie the gluing theorems for the field configurations (Theorem \ref{theo:gluing-fieldconfig}) and for the observables (Theorem \ref{theo:gluing-observables}), with a compatibility condition on the thickened gluing region, being off-shell, are expected to translate naturally for the thickened theory.

 \section{Conclusions and outlook}
 \label{sec:conclusions}

We have described electromagnetism, and its higher-degree generalisations, on globally hyperbolic spacetimes with timelike boundary and corners in terms of relative differential characters. Edge modes are then part of the geometric data of the gauge field, as its trivialisation over the interface $\subman$, and topologically non-trivial bundles are included from the start. If $H^k(\subman;\integ)=0$, both the field configurations and the generators of the algebra of observables on $\man=\man_1\cup_\subman\man_2$ can be recovered from compatible relative data on $\man_1$ and $\man_2$ (Theorems~\ref{theo:gluing-fieldconfig} and~\ref{theo:gluing-observables}). The remaining ambiguity in gluing field configurations is given by edge mode data on $\subman$. With rDEM boundary conditions the theory can be quantised, and its flat observables are central and give rise to superselection sectors labelled by relative magnetic fluxes.

Both gluing theorems are off-shell. An immediate open problem is their compatibility with the dynamics and with the Peierls bracket, which is needed to glue the quantised algebras. This also calls for Green operators with rDEM boundary conditions beyond the case treated in Appendix~\ref{appendix:propagators}. Moreover, we plan to construct an algebra of observables for the thickened theory and discuss the dynamics of edge modes on thickened regions. We conclude with three further directions.

\paragraph{Physical states and their gluing.} We have specified the expectation values of flux observables in states of definite flux, but we have not constructed such states. On finite Cauchy diamonds, Hadamard states for the semi-local algebra of \cite{semiloc-aqft} were obtained in \cite{fewster2026edgemodeshadamardstates} from states on a timelike tube with dynamical edge mode boundary conditions. It is natural to ask whether this construction extends to rDEM boundary conditions and general globally hyperbolic spacetimes with timelike boundary.
Recent results for the Klein-Gordon field with Dirichlet \cite{Contini2026} and Robin \cite{Costeri2026} boundary conditions may be useful here. One can then ask when states on $\mathfrak{A}(\man_1,\subman)$ and $\mathfrak{A}(\man_2,\subman)$ can be glued to a Hadamard state on $\mathfrak{A}(\man)$. A product state will not suffice, because the short-distance singularity of a Hadamard two-point function at $\subman$ requires correlations between the two sides. Instead, it may be possible to adapt gluing constructions of Hadamard states for scalar fields to gauge fields \cite{Gerard:2012wb} using thickened gluing interfaces on Cauchy surfaces to our setting.

\paragraph{Null and asymptotic boundaries.} The groups $\widehat{H}^k(\man,\subman;\integ)$ and the two gluing theorems make no reference to the causal character of $\subman$. The dynamics does: on a null hypersurface the induced metric is degenerate, so the edge mode term in \eqref{eq:def-action} has to be replaced. A description of electromagnetism on null surfaces by relative differential characters, and its quantisation, could be compared with \cite{Riello:2023ptb}, where soft symmetries and memory are derived from the reduction of the Gauss constraint. At asymptotic boundaries one must also specify the fall-off of the fields. There we expect soft modes to take the role of edge modes \cite{strominger2018lecturesinfraredstructuregravity, Araujo_Regado_2025}, and relative differential characters may allow infrared and topological sectors to be treated together.

\paragraph{Higher-form symmetries and Haag duality.} By the results of Section~\ref{sec:localisation}, observables are labelled, up to additive ones, by their characteristic class in the abelian group $H^{n-k+1}_{c,\subman}(\man;\integ)$. This is reminiscent of the recent generalisation of the Doplicher-Haag-Roberts theorem to higher-form symmetries \cite{casini2025generalizationdhrtheoremhigher}, in which violations of Haag duality for regions with non-trivial homotopy groups $\pi_i$, $0<i<n-2$, are shown to be associated with abelian groups. It would be interesting to make this connection precise, and to see whether it extends to regions that touch the interface $\subman$, where the relative higher-form symmetries of Remark~\ref{rmk:flat-transf-sym-conservedcharge} should play a role.

 \section*{Acknowledgements} 
The research of D.W.~Janssen and K.~Rejzner has been supported by the Engineering \& Physical Sciences Research Council grant \verb!EP/Y000099/1! to the University of York. Since 1 November 2026, D.W.~Janssen has been supported by the Research Foundation Flanders (FWO) postdoctoral fellowship grant 12AL227N. The research of F. Nava has been supported by a departmental studentship awarded by the Department of Mathematics at the University of York. The authors have also benefited from the activities of COST Action CA23115:
Relativistic Quantum Information, funded  by COST (European Cooperation
in Science and Technology), particularly via discussions with speakers at the COST-assisted EMS-IAMP Spring School
Symmetry and Measurement in Quantum Field Theory (York, April 2025). Support from the European Mathematical Society and International Association on Mathematical Physics is gratefully acknowledged. 

In particular, we thank Claudio Dappiaggi, Nicol\'o Drago, Chris Fewster, Laurent Freidel, Ben Graham, Aldo Riello,  Michele Schiavina and Micha\l\ Wrochna for sharing their insights.
F. Nava thanks Claudio Dappiaggi for useful discussions during the first stages of the work. 

For the purpose of open access a Creative Commons Attribution (CC BY) licence is applied to any Author Accepted Manuscript version arising from this submission. 

\paragraph{AI usage statement} We have made use of assistance from commercial LLMs (ChatGPT and Claude) in drafting Appendix B and C and in the proofreading and paraphrasing of the manuscript.
 
\appendix
\section{Pontryagin pairing for relative differential cohomology}
\label{appendix:pontrdual-rel}
\subsection{Module structure}
In \cite[Eq.~(5.19)]{diffchar-compactsupport} the authors define a pairing $\langle\cdot,\cdot\rangle$ between differential characters and compactly supported differential characters, valued in $\unit$, by means of the module product
\begin{equation}
\label{eq:module-product-nonrel}
\odot:\widehat{H}^k(\man;\integ)\times \widehat{H}^l_\sslash(\man,\man\setminus K;\integ)\rightarrow \widehat{H}^{k+l}_\sslash(\man,\man\setminus K;\integ),
\end{equation}
for $K\subset\interior{\man}$ compact. Explicitly,
\begin{equation}
\label{eq:pontr-pairing}
h\odot h'\defeq \exp\left(2\pi i\left(\widetilde{h}\smile\int_\bullet \curv h'+(-1)^k c_h\smile \widetilde{h'}+B(\curv h,\curv h')\right)\right),
\end{equation}
where $\widetilde{h}\in C^{k-1}(\man;\re)$ is a real lift of $h$, \ie $h(z)=\exp(2\pi i\widetilde{h}(z))$ for all $z\in Z_{k-1}(\man;\integ)$, $c_h\defeq\int_\bullet \curv h -\delta \widetilde{h} \in Z^{k}(\man;\integ)$, $\widetilde{h'}\in C^{l-1}_\sslash(\man,\man\setminus K;\re)$ is a real lift of $h'$, and $B:\Omega^p(\man)\times \Omega^q(\man)\rightarrow C^{p+q-1}(\man;\re)$ is a family of cochain homotopies between the wedge product of differential forms and the cup product of the corresponding cochains, natural with respect to smooth maps,
\begin{equation}
\label{eq:B-homotopy-absolute}
\delta B(\omega,\theta)+B(\di\omega,\theta)+(-1)^pB(\omega,\di\theta)=\int_\bullet\omega\wedge\theta-\int_\bullet\omega\smile\int_\bullet\theta,\qquad \omega\in\Omega^p(\man),
\end{equation}
see \cite[\S 3.3]{diffchar-compactsupport}\footnote{Unlike \cite{diffchar-compactsupport}, we don't require $B({\omega},{\theta})=(-1)^{p\,q}B({\theta},{\omega})$, as this cannot hold at the cochain level: for $({\omega},{\theta})$ of odd degree, it would force $\int({\omega},{\theta})\smile\int({\omega},{\theta})=0$. It is not needed in what follows.}. We use the family $B$ also on manifolds with boundary and on their open subsets. The pairing of $h\in\widehat{H}^k(\man;\integ)$ with $W\in\widehat{H}^{n-k+1}_c(\man;\integ)$ is $\langle h,W\rangle\defeq (h\odot \overline{W})(\mu)$, where $\overline{W}\in \widehat{H}^{n-k+1}_\sslash(\man,\man\setminus K;\integ)$ is a representative of $W$ in the colimit and $\mu\in H_n(\man,\man\setminus K;\integ)$ is the unique class which restricts to the orientation of $\man$ at each point of $K$, \cf \cite[Lemma 3.27]{hatcher}.
    
For the semi-local observables of Section \ref{sec:observables} we need a version of this construction in which the first factor is a relative differential character in the mapping cone model of Section \ref{sec:cheeger-simons}, \ie an element of $\widehat{H}^k(\man,\subman;\integ)$, and the support of the second factor may reach $\subman\subseteq\partial\man$.

Let $\man$ be a manifold, possibly with boundary, $\mathcal{A}\subseteq\man$ an embedded submanifold with embedding $i_{\mathcal{A}}$, and $\mathcal{B}\subseteq\man$ an open subset with inclusion $i_{\mathcal{B}}$. The case of interest is $\mathcal{A}=\subman\subseteq\partial\man$ and $\mathcal{B}=\man\setminus K$, and, for the thickened case, $\mathcal{A}=\submant$. 

We write $C_\bullet(\mathcal{A}\cap\mathcal{B};\integ)\subseteq C_\bullet(\mathcal{A};\integ)$ for the subgroup generated by the simplices in $\mathcal{A}$ with image in $\mathcal{B}$, and $\delta$ also for the coboundary of the mapping cone complex. Recall that, for $a=(\interior{a},a^\partial)\in C^p(\man,\mathcal{A};G)$, \begin{equation}\label{eq:cone-coboundary}
    \delta(\interior{a},a^\partial)=(\delta\interior{a},\,i_{\mathcal{A}}^\ast\interior{a}-\delta a^\partial).
\end{equation}
The map $(s,t)\mapsto(i_{\mathcal{B}\ast}s,t)$ identifies $C_k(\mathcal{B},\mathcal{A}\cap\mathcal{B};\integ)=C_k(\mathcal{B};\integ)\times C_{k-1}(\mathcal{A}\cap\mathcal{B};\integ)$ with a subgroup of $C_k(\man,\mathcal{A};\integ)$, which is preserved by $\partial$.

\begin{definition}[Mixed relative chains and forms]
\label{def:mixed-chains}
We define the complex of \emph{mixed relative chains}
\begin{equation}
    C_k(\man,\mathcal{A}|\mathcal{B};\integ)\defeq C_k(\man,\mathcal{A};\integ)\big/C_k(\mathcal{B},\mathcal{A}\cap\mathcal{B};\integ),
\end{equation}
with the differential induced by $\partial$, its cycles $Z_k(\man,\mathcal{A}|\mathcal{B};\integ)$ and its homology $H_k(\man,\mathcal{A}|\mathcal{B};\integ)$. For an abelian group $G$, the mixed cochains are
\begin{equation}
\begin{aligned}
    C^k(\man,\mathcal{A}|\mathcal{B};G)&\defeq\hom(C_k(\man,\mathcal{A}|\mathcal{B};\integ),G)\\
    &=\{(\interior{a},a^\partial)\in C^k(\man,\mathcal{A};G)\,|\,\interior{a}|_{C_k(\mathcal{B})}=0,\;a^\partial|_{C_{k-1}(\mathcal{A}\cap\mathcal{B})}=0\},
\end{aligned}
\end{equation}
with cohomology $H^k(\man,\mathcal{A}|\mathcal{B};G)$. The \emph{mixed relative forms} are
\begin{equation}
    \Omega^p(\man,\mathcal{A}|\mathcal{B})\defeq\{(\omega,\omega^\partial)\in\Omega^p(\man,\mathcal{A})\,|\,i_{\mathcal{B}}^\ast\omega=0,\;\omega^\partial|_{\mathcal{A}\cap\mathcal{B}}=0\}.
\end{equation}
\end{definition}
For $\mathcal{B}=\emptyset$ we recover the mapping cone complex of Section \ref{sec:cheeger-simons}, and for $\mathcal{A}=\emptyset$ the parallel complex $C_\bullet^\sslash(\man,\mathcal{B};\integ)$. The groups $C_k(\man,\mathcal{A}|\mathcal{B};\integ)$ are free, with a basis given by the simplices of $\man$ not contained in $\mathcal{B}$ and the simplices of $\mathcal{A}$ not contained in $\mathcal{B}$. Integration of relative forms descends to mixed chains, $\di$ preserves $\Omega^\bullet(\man,\mathcal{A}|\mathcal{B})$, and Stokes's formula $\int_{\partial c}(\omega,\omega^\partial)=\int_c\,{\di}(\omega,\omega^\partial)$ holds for $c\in C_{p+1}(\man,\mathcal{A}|\mathcal{B};\integ)$.

\begin{definition}[Mixed relative differential characters]
\label{def:mixed-diffchar}
For $p\geq 2$ we define
\begin{equation}
\begin{aligned}
    \widehat{H}^p(\man,\mathcal{A}|\mathcal{B};\integ)\defeq\big\{&f\in\hom\big(Z_{p-1}(\man,\mathcal{A}|\mathcal{B};\integ),\unit\big):\\
    &f\circ{\partial}\in\Omega^p(\man,\mathcal{A}|\mathcal{B})\big\},
\end{aligned}
\end{equation}
where the last condition means that there exists $(F,\eta)\in\Omega^p(\man,\mathcal{A}|\mathcal{B})$ such that
\begin{equation}
    f(\partial c)=\exp\left(2\pi i\int_c(F,\eta)\right)\quad\textnormal{for all }c\in C_p(\man,\mathcal{A}|\mathcal{B};\integ).
\end{equation}
We write $\curv f\defeq F$ and $\cov f\defeq\eta$\footnote{As for \eqref{eq:condition-curvature}, small chains determine $F$ on $\man\setminus\overline{\mathcal{B}}$ and $\eta$ on $\mathcal{A}\setminus\overline{\mathcal{A}\cap\mathcal{B}}$. Since $F$ vanishes on $\mathcal{B}$ and $\eta$ on $\mathcal{A}\cap\mathcal{B}$, by continuity they vanish on the closures, so $(F,\eta)$ is unique.}.
\end{definition}
For $\mathcal{B}=\emptyset$ this is $\widehat{H}^p(\man,\mathcal{A};\integ)$, and for $\mathcal{A}=\emptyset$ it is $\widehat{H}^p_\sslash(\man,\mathcal{B};\integ)$. As in Section \ref{sec:cheeger-simons} we have the maps $\iota[\rho](z)\defeq\exp(2\pi i\int_z\rho)$ for $\rho\in\Omega^{p-1}(\man,\mathcal{A}|\mathcal{B})$, $\kappa(\Phi)(z)\defeq\langle\Phi,[z]\rangle$ for $\Phi\in H^{p-1}(\man,\mathcal{A}|\mathcal{B};\unit)$, and $\charcl f\defeq[\int_\bullet(\curv f,\cov f)-\delta\widetilde{f}]\in H^p(\man,\mathcal{A}|\mathcal{B};\integ)$ for a real lift $\widetilde{f}\in C^{p-1}(\man,\mathcal{A}|\mathcal{B};\re)$ of $f$. We use them only to state Proposition \ref{prop:generalisation-identities}, and we do not need an analogue of the diagram \eqref{commutativediag-degreek-relative} for these groups.
\begin{lemma}[Module structure on cochains]
\label{lem:cone-cup}
For $a=(\interior{a},a^\partial)\in C^p(\man,\mathcal{A};\re)$ and $b\in C^q(\man;\re)$ set
\begin{equation}
\label{eq:cone-cup}
    a\smile b\defeq(\interior{a}\smile b,\;a^\partial\smile i_{\mathcal{A}}^\ast b)\in C^{p+q}(\man,\mathcal{A};\re).
\end{equation}
Then:
\begin{enumerate}
    \item[(i)] $\delta(a\smile b)=\delta a\smile b+(-1)^p a\smile\delta b$;
    \item[(ii)] if $b$ vanishes on $C_\bullet(\mathcal{B};\integ)$, then $a\smile b\in C^{p+q}(\man,\mathcal{A}|\mathcal{B};\re)$;
    \item[(iii)] the product is natural with respect to smooth maps $f:\man'\rightarrow\man$ with $f(\mathcal{A}')\subseteq\mathcal{A}$ and $f(\mathcal{B}')\subseteq\mathcal{B}$.
\end{enumerate}
The same holds for integer coefficients, and for $a$ with values in $\unit$ and $b$ with values in $\integ$.
\end{lemma}
\begin{proof}
(i) By \eqref{eq:cone-coboundary} and the Leibniz rule for absolute cochains, the second component of $\delta(a\smile b)$ is
\begin{equation}
    i_{\mathcal{A}}^\ast\interior{a}\smile i_{\mathcal{A}}^\ast b-\delta a^\partial\smile i_{\mathcal{A}}^\ast b-(-1)^{p-1}a^\partial\smile\delta i_{\mathcal{A}}^\ast b,
\end{equation}
since $a^\partial$ has degree $p-1$. This is the second component of $\delta a\smile b+(-1)^pa\smile\delta b$; the first components agree by the absolute Leibniz rule. (ii) The cup product of a simplex is evaluated on its front and back faces. The back face of a simplex in $\mathcal{B}$, or of a simplex of $\mathcal{A}$ in $\mathcal{A}\cap\mathcal{B}$, lies in $\mathcal{B}$, where $b$ vanishes. (iii) Cup products and pullbacks commute.
\end{proof}

\begin{lemma}[Relative cochain homotopy]
\label{lem:relative-B}
For $\overline{\omega}=(\omega,\omega^\partial)\in\Omega^p(\man,\mathcal{A})$ and $\theta\in\Omega^q(\man)$ set
\begin{equation}
\label{eq:definition-B-cochainhom-rel}
\begin{aligned}
    \overline{B}(\overline{\omega},\theta)&\defeq\big(B(\omega,\theta),\,-B(\omega^\partial,i_{\mathcal{A}}^\ast\theta)\big)\in C^{p+q-1}(\man,\mathcal{A};\re),\\\overline{\omega}\wedge\theta&\defeq(\omega\wedge\theta,\,\omega^\partial\wedge i^\ast_{\mathcal{A}}\theta)\in\Omega^{p+q}(\man,\mathcal{A}).
\end{aligned}
\end{equation}
Then:
\begin{enumerate}
    \item[(i)] $\delta\overline{B}(\overline{\omega},\theta)+\overline{B}({\di}\overline{\omega},\theta)+(-1)^p\overline{B}(\overline{\omega},\di\theta)=\int_\bullet\overline{\omega}\wedge\theta-\int_\bullet\overline{\omega}\smile\int_\bullet\theta$;
    \item[(ii)] if $i_{\mathcal{B}}^\ast\theta=0$, then $\overline{B}(\overline{\omega},\theta)\in C^{p+q-1}(\man,\mathcal{A}|\mathcal{B};\re)$ and $\overline{\omega}\wedge\theta\in\Omega^{p+q}(\man,\mathcal{A}|\mathcal{B})$;
    \item[(iii)] $\overline{B}$ is natural with respect to the maps of Lemma \ref{lem:cone-cup}(iii).
\end{enumerate}
\end{lemma}
\begin{proof}
(i) The first component is \eqref{eq:B-homotopy-absolute}. By \eqref{eq:cone-coboundary}, ${\di}\overline{\omega}=(\di\omega,i_{\mathcal{A}}^\ast\omega-\di\omega^\partial)$ and the naturality $i_{\mathcal{A}}^\ast B(\omega,\theta)=B(i_{\mathcal{A}}^\ast\omega,i_{\mathcal{A}}^\ast\theta)$, the second component of the left hand side is
\begin{equation}
    \delta B(\omega^\partial,i_{\mathcal{A}}^\ast\theta)+B(\di\omega^\partial,i_{\mathcal{A}}^\ast\theta)+(-1)^{p-1}B(\omega^\partial,\di i_{\mathcal{A}}^\ast\theta)=\int_\bullet\omega^\partial\wedge i_{\mathcal{A}}^\ast\theta-\int_\bullet\omega^\partial\smile\int_\bullet i_{\mathcal{A}}^\ast\theta,
\end{equation}
by \eqref{eq:B-homotopy-absolute} on $\mathcal{A}$ for the $(p-1)$-form $\omega^\partial$. This is the second component of the right hand side, \cf \eqref{eq:cone-cup}. (ii) For a simplex $\sigma$ in $\mathcal{B}$, naturality of $B$ for the open inclusion $i_{\mathcal{B}}$ gives $B(\omega,\theta)(\sigma)=B(i_{\mathcal{B}}^\ast\omega,i_{\mathcal{B}}^\ast\theta)(\sigma)=0$, by bilinearity. The same argument applies to the second component on simplices of $\mathcal{A}\cap\mathcal{B}$, since the pullback of $i_{\mathcal{A}}^\ast\theta$ to $\mathcal{A}\cap\mathcal{B}\subseteq\mathcal{B}$ vanishes. The statement on $\overline{\omega}\wedge\theta$ is immediate. (iii) follows from naturality of $B$.
\end{proof}
Let $k\geq2$, so that the covariant derivative of $h\in\widehat{H}^k(\man,\mathcal{A};\integ)$ is unique, and let $l\geq1$. For $h\in\widehat{H}^k(\man,\mathcal{A};\integ)$ we choose a real lift $\widetilde{h}\in C^{k-1}(\man,\mathcal{A};\re)$, \ie $h(z)=\exp(2\pi i\widetilde{h}(z))$ for all $z\in Z_{k-1}(\man,\mathcal{A};\integ)$, and set
\begin{equation}
    \overline{\omega}_h\defeq(\curv h,\cov h),\qquad c_h\defeq\int_\bullet\overline{\omega}_h-\delta\widetilde{h}\in Z^k(\man,\mathcal{A};\integ).
\end{equation}
For $W\in\widehat{H}^l_\sslash(\man,\mathcal{B};\integ)$ we choose a real lift $\widetilde{W}\in C^{l-1}_\sslash(\man,\mathcal{B};\re)$, which we regard as a cochain on $\man$ vanishing on $C_\bullet(\mathcal{B};\integ)$, and set
\begin{equation}
    \theta_W\defeq\curv W,\qquad c_W\defeq\int_\bullet\theta_W-\delta\widetilde{W}\in Z^l_\sslash(\man,\mathcal{B};\integ).
\end{equation}
The cochains $c_h$ and $c_W$ are integral by the argument of \eqref{eq:condition-curvature}, and closed since ${\di}\overline{\omega}_h=0$ and $\di\theta_W=0$. Note that $i_{\mathcal{B}}^\ast\theta_W=0$, so $\int_\bullet\theta_W$, $\widetilde{W}$ and $c_W$ all vanish on $C_\bullet(\mathcal{B};\integ)$.

\begin{definition}[Module product]
\label{def:module-product-relative}
For $h\in\widehat{H}^k(\man,\mathcal{A};\integ)$ and $W\in\widehat{H}^l_\sslash(\man,\mathcal{B};\integ)$ we define $h\odot W$ on $Z_{k+l-1}(\man,\mathcal{A}|\mathcal{B};\integ)$ by $(h\odot W)(z)\defeq\exp(2\pi i\,T_{h,W}(z))$, where
\begin{equation}
\label{eq:module-product-relative}
    T_{h,W}\defeq\widetilde{h}\smile\int_\bullet\theta_W+(-1)^kc_h\smile\widetilde{W}+\overline{B}(\overline{\omega}_h,\theta_W)\in C^{k+l-1}(\man,\mathcal{A};\re),
\end{equation}
with the cup product \eqref{eq:cone-cup} and the homotopy \eqref{eq:definition-B-cochainhom-rel}.
\end{definition}
Up to a coboundary which vanishes on mixed cycles, \cf Proposition \ref{prop:module-product-welldefined}(iii), $T_{h,W}$ can be replaced by
\begin{equation}
\label{eq:module-product-relative-alt}
    T'_{h,W}\defeq\widetilde{h}\smile c_W+(-1)^k\int_\bullet\overline{\omega}_h\smile\widetilde{W}+\overline{B}(\overline{\omega}_h,\theta_W).
\end{equation}
Both the cup product and $\overline{B}$ only involve the components on $\mathcal{A}$. This is possible because the second factor is parallel, and it is what makes the product well-defined. We now show that 
\begin{equation}
\label{eq:module-product-rel}
\odot:\widehat{H}^k(\man,\mathcal{A};\integ)\times \widehat{H}^l_\sslash(\man,\mathcal{B};\integ)\rightarrow \widehat{H}^{k+l}(\man,\mathcal{A}|\mathcal{B};\integ).
\end{equation}
\begin{proposition}[Module product]
\label{prop:module-product-welldefined}
Let $h\in\widehat{H}^k(\man,\mathcal{A};\integ)$ and $W\in\widehat{H}^l_\sslash(\man,\mathcal{B};\integ)$.
\begin{enumerate}
    \item[(i)] $T_{h,W}\in C^{k+l-1}(\man,\mathcal{A}|\mathcal{B};\re)$, so $h\odot W$ is a well-defined homomorphism $Z_{k+l-1}(\man,\mathcal{A}|\mathcal{B};\integ)\rightarrow\unit$.
    \item[(ii)] $\delta T_{h,W}=\int_\bullet\overline{\omega}_h\wedge\theta_W-c_h\smile c_W$. Consequently $h\odot W\in\widehat{H}^{k+l}(\man,\mathcal{A}|\mathcal{B};\integ)$, with
    \begin{equation}
        \curv(h\odot W)=\curv h\wedge\curv W,\qquad\cov(h\odot W)=\cov h\wedge i_{\mathcal{A}}^\ast\curv W.
    \end{equation}
    \item[(iii)] $h\odot W$ does not depend on the choice of the lifts $\widetilde{h}$ and $\widetilde{W}$, and $T'_{h,W}-T_{h,W}=(-1)^k\delta(\widetilde{h}\smile\widetilde{W})$ vanishes on $Z_{k+l-1}(\man,\mathcal{A}|\mathcal{B};\integ)$.
    \item[(iv)] $\odot$ is biadditive, \ie $(h_1\cdot h_2)\odot W=(h_1\odot W)\cdot (h_2\odot W)$ and $h\odot (W_1\cdot W_2)=(h\odot W_1)\cdot (h\odot W_2)$.
    \item[(v)] $\odot$ is natural: for a smooth map $f:\man'\rightarrow\man$ with $f(\mathcal{A}')\subseteq\mathcal{A}$ and $f(\mathcal{B}')\subseteq\mathcal{B}$, $f^\ast(h\odot W)=f^\ast h\odot f^\ast W$, where on the left $f^\ast$ is the pullback along the induced chain map $C_\bullet(\man',\mathcal{A}'|\mathcal{B}';\integ)\rightarrow C_\bullet(\man,\mathcal{A}|\mathcal{B};\integ)$.
    \item[(vi)] For $\mathcal{A}=\emptyset$ and $\mathcal{B}=\man\setminus K$ the product reduces to \eqref{eq:pontr-pairing}.
\end{enumerate}
\end{proposition}
\begin{proof}
(i) follows from Lemma \ref{lem:cone-cup}(ii) applied to $b=\int_\bullet\theta_W$ and $b=\widetilde{W}$, and from Lemma \ref{lem:relative-B}(ii).

(ii) Using Lemma \ref{lem:cone-cup}(i) with $\delta\int_\bullet\theta_W=0$, $\delta c_h=0$, and Lemma \ref{lem:relative-B}(i) with ${\di}\overline{\omega}_h=0$ and $\di\theta_W=0$,
\begin{equation}
\begin{aligned}
    \delta T_{h,W}&=\delta\widetilde{h}\smile\int_\bullet\theta_W+c_h\smile\delta\widetilde{W}+\int_\bullet\overline{\omega}_h\wedge\theta_W-\int_\bullet\overline{\omega}_h\smile\int_\bullet\theta_W\\
    &=\Big(\int_\bullet\overline{\omega}_h-c_h\Big)\smile\int_\bullet\theta_W+c_h\smile\Big(\int_\bullet\theta_W-c_W\Big)+\int_\bullet\overline{\omega}_h\wedge\theta_W-\int_\bullet\overline{\omega}_h\smile\int_\bullet\theta_W\\
    &=\int_\bullet\overline{\omega}_h\wedge\theta_W-c_h\smile c_W.
\end{aligned}
\end{equation}
Since $c_h\smile c_W$ is integral, $(h\odot W)(\partial c)=\exp(2\pi i\int_c\overline{\omega}_h\wedge\theta_W)$ for all $c\in C_{k+l}(\man,\mathcal{A}|\mathcal{B};\integ)$, and $\overline{\omega}_h\wedge\theta_W\in\Omega^{k+l}(\man,\mathcal{A}|\mathcal{B})$ by Lemma \ref{lem:relative-B}(ii).

(iii) The complex $C_\bullet(\man,\mathcal{A};\integ)$ consists of free groups and its cycles are direct summands, since the quotient by the cycles is isomorphic to the group of boundaries, which is free. Hence two real lifts of $h$ differ by $n+\delta x$, with $n\in C^{k-1}(\man,\mathcal{A};\integ)$ and $x\in C^{k-2}(\man,\mathcal{A};\re)$. In the same way, two real lifts of $W$ differ by $n'+\delta x'$, with $n'$ integral and $n',x'$ vanishing on $C_\bullet(\mathcal{B};\integ)$. By Lemma \ref{lem:cone-cup}(i), the two replacements change $T_{h,W}$ respectively by
\begin{equation}
    n\smile c_W+\delta\Big(x\smile\int_\bullet\theta_W-(-1)^kn\smile\widetilde{W}\Big),\qquad (-1)^kc_h\smile n'+\delta(c_h\smile x').
\end{equation}
The first terms are integral. The cochains inside $\delta$ lie in $C^\bullet(\man,\mathcal{A}|\mathcal{B};\re)$ by Lemma \ref{lem:cone-cup}(ii), so their coboundaries vanish on mixed cycles. The formula for $T'_{h,W}-T_{h,W}$ follows from Lemma \ref{lem:cone-cup}(i), with $\widetilde{h}\smile\widetilde{W}\in C^{k+l-2}(\man,\mathcal{A}|\mathcal{B};\re)$.

(iv) The lifts can be chosen additively, and $T_{h,W}$ is then additive in $h$ and in $W$.

(v) Cup products, integration and $\overline{B}$ are natural, and $f^\ast\widetilde{W}$ vanishes on $C_\bullet(\mathcal{B}';\integ)$ since $f(\mathcal{B}')\subseteq\mathcal{B}$.

(vi) is immediate from the definitions.
\end{proof}
\begin{proposition}[Generalisation of {\cite[Eqs. (3.31)]{diffchar-compactsupport}}]
\label{prop:generalisation-identities}
Let $h\in\widehat{H}^k(\man,\mathcal{A};\integ)$ and $W\in\widehat{H}^l_\sslash(\man,\mathcal{B};\integ)$. Let $(\alpha,\psi)\in\Omega^{k-1}(\man,\mathcal{A})$, let $w\in\Omega^{l-1}(\man)$ with $i_{\mathcal{B}}^\ast w=0$, and let $\phi\in H^{k-1}(\man,\mathcal{A};\unit)$ and $\phi'\in H^{l-1}_\sslash(\man,\mathcal{B};\unit)$. Then, with the cup products of Lemma \ref{lem:cone-cup} on cohomology,
\begin{align}
\label{eq:properties-diffchar-relative1}
    &\curv(h\odot W)=\curv h\wedge\curv W,\\
\label{eq:properties-diffchar-relative2}
    &\cov(h\odot W)=\cov h\wedge i_{\mathcal{A}}^\ast\curv W,\\
\label{eq:properties-diffchar-relative3}
    &\kappa(\phi)\odot W=\kappa(\phi\smile\charcl W),\\
\label{eq:properties-diffchar-relative4}
    &h\odot\kappa(\phi')=(-1)^k\kappa(\charcl h\smile\phi'),\\
\label{eq:properties-diffchar-relative5}
    &\iota[\alpha,\psi]\odot W=\iota[(\alpha\wedge\curv W,\;\psi\wedge i_{\mathcal{A}}^\ast\curv W)],\\
\label{eq:properties-diffchar-relative6}
    &h\odot\iota[w]=\iota[(-1)^k(\curv h\wedge w,\;\cov h\wedge i_{\mathcal{A}}^\ast w)],\\
\label{eq:properties-diffchar-relative7}
    &\charcl(h\odot W)=\charcl h\smile\charcl W.
\end{align}
\end{proposition}
\begin{proof}
\eqref{eq:properties-diffchar-relative1} and \eqref{eq:properties-diffchar-relative2} are Proposition \ref{prop:module-product-welldefined}(ii). In the remaining cases we evaluate $T_{h,W}$ for convenient lifts, and use repeatedly that coboundaries of mixed cochains vanish on mixed cycles.

\eqref{eq:properties-diffchar-relative3}: Choose a cocycle representing $\phi$ and a real lift $\widetilde{\phi}\in C^{k-1}(\man,\mathcal{A};\re)$ of it, so that $\delta\widetilde{\phi}$ is integral. Then $\widetilde{\phi}$ is a lift of $\kappa(\phi)$, with $c_{\kappa(\phi)}=-\delta\widetilde{\phi}$ and $\overline{\omega}_{\kappa(\phi)}=0$. By Lemma \ref{lem:cone-cup}(i),
\begin{equation}
    T_{\kappa(\phi),W}=\widetilde{\phi}\smile\int_\bullet\theta_W-(-1)^k\delta\widetilde{\phi}\smile\widetilde{W}=\widetilde{\phi}\smile c_W-(-1)^k\delta(\widetilde{\phi}\smile\widetilde{W}).
\end{equation}
Modulo $\integ$, $\widetilde{\phi}\smile c_W$ is a $\unit$-valued mixed cocycle representing $\phi\smile\charcl W$.

\eqref{eq:properties-diffchar-relative4}: In the same way, $\widetilde{W}\defeq\widetilde{\phi'}$ is a lift of $\kappa(\phi')$ vanishing on $C_\bullet(\mathcal{B};\integ)$, with $c_{\kappa(\phi')}=-\delta\widetilde{\phi'}$ and $\theta_{\kappa(\phi')}=0$. Hence $T_{h,\kappa(\phi')}=(-1)^kc_h\smile\widetilde{\phi'}$, which modulo $\integ$ represents $(-1)^k\charcl h\smile\phi'$.

\eqref{eq:properties-diffchar-relative5}: $\widetilde{h}\defeq\int_\bullet(\alpha,\psi)$ is a lift of $\iota[\alpha,\psi]$, with $\overline{\omega}_{\iota[\alpha,\psi]}={\di}(\alpha,\psi)$ and, by Stokes's formula, $c_{\iota[\alpha,\psi]}=0$. Lemma \ref{lem:relative-B}(i), applied to the $(k-1)$-form $(\alpha,\psi)$ with $\di\theta_W=0$, gives
\begin{equation}
    T_{\iota[\alpha,\psi],W}=\int_\bullet(\alpha,\psi)\smile\int_\bullet\theta_W+\overline{B}({\di}(\alpha,\psi),\theta_W)=\int_\bullet(\alpha,\psi)\wedge\theta_W-\delta\overline{B}((\alpha,\psi),\theta_W),
\end{equation}
and $\overline{B}((\alpha,\psi),\theta_W)$ is a mixed cochain by Lemma \ref{lem:relative-B}(ii).

\eqref{eq:properties-diffchar-relative6}: $\widetilde{W}\defeq\int_\bullet w$ is a lift of $\iota[w]$ vanishing on $C_\bullet(\mathcal{B};\integ)$, with $\theta_{\iota[w]}=\di w$ and $c_{\iota[w]}=0$. Using $\widetilde{h}\smile\int_\bullet\di w=(-1)^{k-1}\big(\delta(\widetilde{h}\smile\int_\bullet w)-\delta\widetilde{h}\smile\int_\bullet w\big)$ and Lemma \ref{lem:relative-B}(i) for $\overline{B}(\overline{\omega}_h,\di w)$, with ${\di}\overline{\omega}_h=0$, we get
\begin{equation}
    T_{h,\iota[w]}=(-1)^k\int_\bullet\overline{\omega}_h\wedge w+(-1)^{k-1}\delta\Big(\widetilde{h}\smile\int_\bullet w+\overline{B}(\overline{\omega}_h,w)\Big),
\end{equation}
and the cochain inside $\delta$ is mixed by Lemmas \ref{lem:cone-cup}(ii) and \ref{lem:relative-B}(ii).

\eqref{eq:properties-diffchar-relative7}: $T_{h,W}$ is a real lift of $h\odot W$, so by Proposition \ref{prop:module-product-welldefined}(ii) $\charcl(h\odot W)=[\int_\bullet\overline{\omega}_h\wedge\theta_W-\delta T_{h,W}]=[c_h\smile c_W]=\charcl h\smile\charcl W$.
\end{proof}
\subsection{Pontryagin pairing}
From now on $\man$ is oriented of dimension $n$, $\subman\subseteq\partial\man$ is a properly embedded submanifold of dimension $n-1$, and $K\subset\interior{\man}\cup\interior{\subman}$ is compact. We apply the results above with $\mathcal{A}=\subman$ and $\mathcal{B}=\man\setminus K$.
    Using the module structure, we aim to define a pairing
    \begin{equation}
        \langle\cdot,\cdot\rangle_\subman:\widehat{H}^k(\man,\subman;\integ)\times \widehat{H}^{n-k+1}_{c,\subman}(\man;\integ)\rightarrow \unit.
    \end{equation}
    \begin{definition}[Admissible neighbourhoods]
\label{def:admissible-nbhd}
An \emph{admissible neighbourhood} of $K$ is a compact $n$-dimensional submanifold with corners $N\subset\interior{\man}\cup\interior{\subman}$ of $\man$, such that $K$ is contained in the interior of $N$ as a subset of $\man$, and whose boundary decomposes as $\partial N=\partial_\subman N\cup\partial_{\textnormal{out}}N$, with $\partial_\subman N\defeq N\cap\subman$ and $\partial_{\textnormal{out}}N$ the closure of $\partial N\setminus\subman$, meeting along the corner $\partial_\subman N\cap\partial_{\textnormal{out}}N=\partial(\partial_\subman N)$.
\end{definition}
Admissible neighbourhoods exist: let $f\in C^\infty(\man;[0,1])$ have compact support in $\interior{\man}\cup\interior{\subman}$ and be equal to $1$ near $K$, and let $c\in(0,1)$ be a regular value of both $f$ and $f|_{\partial\man}$, which exists by Sard's theorem, \cf \cite[Thm. 6.10]{Lee2012}. Then $N\defeq f^{-1}([c,1])$ is admissible, with $\partial_{\textnormal{out}}N=f^{-1}(c)$. For any admissible $N$, $\partial_{\textnormal{out}}N\subset\man\setminus K$ and $\partial(\partial_\subman N)\subset\subman\setminus K$, as these sets do not meet the interior of $N$.
\begin{lemma}[Relative fundamental cycle]
\label{lem:fundamental-cycle}
Let $N$ be an admissible neighbourhood of $K$ and set $\nu_N\defeq-\mu_{\partial_\subman N}$. Then $(\mu_N,\nu_N)$ is a cycle of $C_n(\man,\subman|\man\setminus K;\integ)$, and its class $[N]_K\in H_n(\man,\subman|\man\setminus K;\integ)$ depends neither on the triangulation nor on $N$.
\end{lemma}
\begin{proof}
We have
\begin{equation}
    {\partial}(\mu_N,\nu_N)=(\partial\mu_N+i_{\subman\ast}\nu_N,\,-\partial\nu_N)=(\mu_{\partial_{\textnormal{out}}N},\,\partial\mu_{\partial_\subman N}),
\end{equation}
which lies in $C_{n-1}(\man\setminus K,\subman\setminus K;\integ)$, since $\partial\mu_{\partial_\subman N}$ is supported on $\partial(\partial_\subman N)\subset\subman\setminus K$.

\emph{Triangulation.} Write $\Gamma_N\defeq\partial(\partial_\subman N)$ and $Q_N\defeq C_\bullet(N,\partial_\subman N;\integ)/C_\bullet(\partial_{\textnormal{out}}N,\Gamma_N;\integ)$. The inclusions induce a chain map $Q_N\rightarrow C_\bullet(\man,\subman|\man\setminus K;\integ)$, and $(\mu_N,\nu_N)$ is a cycle of $Q_N$. The chain map $Q_N\rightarrow C_\bullet(N;\integ)/C_\bullet(\partial N;\integ)$, $[(s,t)]\mapsto[s]$, is a quasi-isomorphism. Indeed, the mapping cone complexes compute ordinary relative homology, and comparing the long exact sequence of $Q_N$ with that of the triple $(N,\partial N,\partial_\subman N)$, the five lemma reduces the claim to $H_\bullet(\partial_{\textnormal{out}}N,\Gamma_N;\integ)\cong H_\bullet(\partial N,\partial_\subman N;\integ)$. This is excision for the subcomplexes $\partial_\subman N$ and $\partial_{\textnormal{out}}N$ of $\partial N$. The quasi-isomorphism maps $(\mu_N,\nu_N)$ to the fundamental class $[N,\partial N]$, which does not depend on the triangulation.

\emph{Choice of $N$.} Let $N\subset N'$ be admissible, with $N$ contained in the interior of $N'$ as a subset of $\man$, and choose a triangulation of $N'$ in which $N$ and the faces of $N$ and of $N'$ are subcomplexes. Let $R$ be the closure of $N'\setminus N$. Then $(\mu_{N'},\nu_{N'})-(\mu_N,\nu_N)=(\mu_R,-\mu_{R\cap\subman})$, which lies in $C_n(\man\setminus K,\subman\setminus K;\integ)$ since $R$ does not meet $K$. So the two cycles agree in the mixed complex. Any two admissible neighbourhoods $N_1,N_2$ contain a third one $N_0$ in their interiors, obtained as above from a function $f$ supported in the interior of $N_1\cap N_2$.
\end{proof}
\begin{definition}[Pairing]
\label{def:pairing-boundary}
Let $h\in\widehat{H}^k(\man,\subman;\integ)$ and $W\in\widehat{H}^{n-k+1}_{c,\subman}(\man;\integ)$, and choose a representative $\overline{W}\in\widehat{H}^{n-k+1}_\sslash(\man,\man\setminus K;\integ)$ of $W$ in the colimit, with $K\subset\interior{\man}\cup\interior{\subman}$ compact. We define
\begin{equation}
\label{eq:pontryagin-pairing-boundary}
    \langle\cdot,\cdot\rangle_\subman:\widehat{H}^k(\man,\subman;\integ)\times \widehat{H}^{n-k+1}_{c,\subman}(\man;\integ)\rightarrow \unit,\qquad
    \langle h,W\rangle_\subman\defeq(h\odot\overline{W})([N]_K),
\end{equation}
for any admissible neighbourhood $N$ of $K$.
\end{definition}
Explicitly, writing $\widetilde{h}=(\interior{\widetilde{h}},\widetilde{h}^\partial)$, $c_h=(\interior{c}_h,c_h^\partial)$, $\theta=\curv\overline{W}$, and $\widetilde{W}$ for a real lift of $\overline{W}$ vanishing on $C_\bullet(\man\setminus K;\integ)$,
\begin{equation}
\label{eq:pairing-explicit}
\begin{aligned}
    \langle h,W\rangle_\subman=\exp 2\pi i\Big[&\Big(\interior{\widetilde{h}}\smile\int_\bullet\theta+(-1)^k\interior{c}_h\smile\widetilde{W}+B(\curv h,\theta)\Big)(\mu_N)\\
    -&\Big(\widetilde{h}^\partial\smile\int_\bullet i^\ast\theta+(-1)^kc^\partial_h\smile i^\ast\widetilde{W}-B(\cov h,i^\ast\theta)\Big)(\mu_{\partial_\subman N})\Big],
\end{aligned}
\end{equation}
where $\interior{c}_h=\int_\bullet\curv h-\delta\interior{\widetilde{h}}$ and $c_h^\partial=\int_\bullet\cov h-i^\ast\interior{\widetilde{h}}+\delta\widetilde{h}^\partial$, \cf \eqref{eq:cone-coboundary}.

\begin{proposition}[Well-definedness of the pairing]
\label{prop:pairing-welldefined}
The pairing \eqref{eq:pontryagin-pairing-boundary} is well-defined and biadditive. For $\subman=\emptyset$ it coincides with the pairing of \cite[Eq.~(5.19)]{diffchar-compactsupport}.
\end{proposition}
\begin{proof}
By Proposition \ref{prop:module-product-welldefined}(ii), $\curv(h\odot\overline{W})$ is an $(n+1)$-form on the $n$-manifold $\man$ and $\cov(h\odot\overline{W})$ is an $n$-form on the $(n-1)$-manifold $\subman$, so both vanish. Hence $h\odot\overline{W}$ is trivial on boundaries and descends to $H_n(\man,\subman|\man\setminus K;\integ)$, and by Lemma \ref{lem:fundamental-cycle} the value does not depend on $N$ or on the triangulation.

For compact $K\subseteq K'$, the structure map of the colimit sends $\overline{W}$ to $\overline{W}'\defeq\overline{W}\circ q$, where $q:C^\sslash_\bullet(\man,\man\setminus K';\integ)\rightarrow C^\sslash_\bullet(\man,\man\setminus K;\integ)$ is the projection. A real lift $\widetilde{W}$ of $\overline{W}$ vanishing on $C_\bullet(\man\setminus K;\integ)$ also vanishes on $C_\bullet(\man\setminus K';\integ)$ and is a lift of $\overline{W}'$, so $T_{h,\overline{W}}=T_{h,\overline{W}'}$ as cochains on $C_\bullet(\man,\subman;\integ)$. An admissible neighbourhood of $K'$ is admissible for $K$, so both representatives give the same value. Since the colimit is filtered, the pairing does not depend on the representative.

Biadditivity follows from Proposition \ref{prop:module-product-welldefined}(iv). For $\subman=\emptyset$, $\nu_N=0$, the product is \eqref{eq:pontr-pairing}, and $\mu_N$ represents the class $\mu\in H_n(\man,\man\setminus K;\integ)$ restricting to the orientation at each point of $K$.
\end{proof}

\begin{corollary}[Formulas of Proposition \ref{prop:properties-observables}]
\label{cor:properties-pairing}
Let $W\in\widehat{H}^{n-k+1}_{c,\subman}(\man;\integ)$ with representative $\overline{W}$ supported in $K$, and $(\mu,\mu^\partial)\defeq(\mu_N,\nu_N)$, representing $[N]_K$. Then the identities \eqref{eq:pairingW-flat}--\eqref{eq:pairingW-toptrivial} hold. In particular,
\begin{align}
    \langle\iota[A,\varphi],W\rangle_\subman&=\exp\left(2\pi i\left(\int_\man A\wedge\curv W-\int_\subman\varphi\wedge i^\ast\curv W\right)\right),\\
    \langle h,\iota[w]\rangle_\subman&=\exp\left(2\pi i(-1)^k\left(\int_\man\curv h\wedge w-\int_\subman\cov h\wedge i^\ast w\right)\right),\qquad \supp w\subseteq K.
\end{align}
\end{corollary}
\begin{proof}
\eqref{eq:pairingW-flat} and \eqref{eq:pairing-flat-h} follow from \eqref{eq:properties-diffchar-relative3} and \eqref{eq:properties-diffchar-relative4}. The displayed formulas follow from \eqref{eq:properties-diffchar-relative5} and \eqref{eq:properties-diffchar-relative6} evaluated on $(\mu_N,\nu_N)$: the forms $\curv W$ and $w$ vanish outside $K\subset N$, and $\nu_N=-\mu_{\partial_\subman N}$, where $\partial_\subman N$ carries the orientation of $\subman$ as part of $\partial\man$.
\end{proof}
    The following lemma is the factorisation used in the proof of Theorem \ref{theo:gluing-observables}.
\begin{lemma}[Splitting along an interface]
\label{lem:splitting-pairing}
Let $\man$ be oriented, $\man=\man_1\cup\man_2$ with $\man_1\cap\man_2=\subman$ a properly embedded hypersurface, $i_j:\man_j\rightarrow\man$ the inclusions, $K\subset\interior{\man}$ compact and $K_j\defeq K\cap\man_j$. Let $h\in\widehat{H}^k(\man,\subman;\integ)$ and $\overline{W}\in\widehat{H}^{n-k+1}_\sslash(\man,\man\setminus K;\integ)$. Then
\begin{equation}
\label{eq:splitting-pairing}
    (\breve{p}(h)\odot\overline{W})([N]_K)=(h\odot\overline{W})(\mu_N,0)=\prod_{j=1,2}(i_j^\ast h\odot i_j^\ast\overline{W})([N_j]_{K_j}),
\end{equation}
\ie $\langle\breve{p}(h),W\rangle=\prod_j\langle i_j^\ast h,i_j^\ast\overline{W}\rangle_\subman$, where $W$ is the class of $\overline{W}$.
\end{lemma}
\begin{proof}
Choose $N$ admissible for $K$ in $\man$, with $N\subset\interior{\man}$, obtained as above from a function $f$ such that $c$ is also a regular value of $f|_\subman$. Then $N_j\defeq N\cap\man_j$ is admissible for $K_j$ in $\man_j$, with $\partial_\subman N_j=N\cap\subman$ and $\partial_{\textnormal{out}}N_j=\partial N\cap\man_j\subset\man_j\setminus K_j$. Triangulate $N$ so that $N\cap\subman$ is a subcomplex. Then $\mu_N=i_{1\ast}\mu_{N_1}+i_{2\ast}\mu_{N_2}$ and, since $N\cap\subman$ carries opposite orientations as part of $\partial N_1$ and of $\partial N_2$, $\nu_{N_1}+\nu_{N_2}=0$. Hence $(\mu_N,0)=i_{1\ast}(\mu_{N_1},\nu_{N_1})+i_{2\ast}(\mu_{N_2},\nu_{N_2})$ in $C_n(\man,\subman|\man\setminus K;\integ)$. The inclusions $i_j:(\man_j,\subman,\man_j\setminus K_j)\rightarrow(\man,\subman,\man\setminus K)$ and the identity $(\man,\emptyset,\man\setminus K)\rightarrow(\man,\subman,\man\setminus K)$ are maps as in Proposition \ref{prop:module-product-welldefined}(v), and the identity pulls $h$ back to $\breve{p}(h)$. Naturality gives both equalities.
\end{proof}

\begin{remark}[Thickened interface]
\label{rmk:thickened-pairing}
Definition \ref{def:module-product-relative} and Proposition \ref{prop:generalisation-identities} apply verbatim to $\mathcal{A}=\submant$ and $\mathcal{B}=\man\setminus K$. For $W\in\widehat{H}^{n-k+1}_c(\man;\integ)$ with representative $\overline{W}\in\widehat{H}^{n-k+1}_\sslash(\man,\man\setminus K;\integ)$, $K\subset\interior{\man}$ compact, and an admissible neighbourhood $N\subset\interior{\man}$ of $K$, $(\mu_N,0)$ is a cycle of $C_n(\man,\submant|\man\setminus K;\integ)$, and we set
\begin{equation}
\label{eq:pontryagin-pairing-thickened}
    \langle\cdot,\cdot\rangle_\submant:\widehat{H}^k(\man,\submant;\integ)\times \widehat{H}^{n-k+1}_c(\man;\integ)\rightarrow \unit,\qquad\langle h,W\rangle_\submant\defeq(h\odot\overline{W})(\mu_N,0).
\end{equation}
Here $\cov(h\odot\overline{W})=\cov h\wedge i_{\submant}^\ast\curv\overline{W}$ is an $n$-form on the $n$-dimensional $\submant$ and need not vanish, so $h\odot\overline{W}$ is not trivial on all boundaries. The value is nevertheless independent of the choices. Two fundamental chains of $N$ differ by $\partial\rho+\sigma$, with $\rho\in C_{n+1}(N;\integ)$ and $\sigma\in C_n(\partial N;\integ)\subseteq C_n(\man\setminus K;\integ)$, and $(h\odot\overline{W})({\partial}(\rho,0))=\exp(2\pi i\int_\rho\curv h\wedge\curv\overline{W})=1$. Independence of $N$ and of the representative follows as in Lemma \ref{lem:fundamental-cycle} and Proposition \ref{prop:pairing-welldefined}.
\end{remark}

\section{Propagator for rDEM boundary conditions}
\label{appendix:propagators}
In this appendix we construct the propagators used in Section~\ref{sec:quantisation}
in the following case: forms of degree $1$ (\ie $k=2$), gluing interface
$\subman=\partial\man$ equal to the whole boundary, which is timelike, and constant
coupling $c_\partial>0$. In particular there are no spacelike boundary components
$\Sigma_\pm$, and the conditions on $\Sigma_\mp$ in
\eqref{eq:hamvec-edgemodes-gaugefixed} are replaced by a condition on the support.
We do not treat here the case $\subman\subsetneq\Gamma$, higher form degree, or
$c_\partial\le0$.

Let $(\man,g)$ be a smooth, time-oriented, globally hyperbolic spacetime of
dimension $m\ge2$ (denoted $n$ in the main text) with smooth timelike boundary and signature $(-,+,\ldots,+)$.
Write $\tr=i^*$, where $i:\partial \man\hookrightarrow \man$ is the inclusion, and
$\nor{}\defeq\nor{\partial\man}=i^*\iota_\nu$ for the normal component at
$\partial\man$, \cf \eqref{eq:def-normal-component} with
$\subman=\partial\man$. Here $\nu\defeq n$ is the outward unit normal of
$\partial\man$ and $\iota_\nu$ the interior product with it. We use
$(\codi F)_{\alpha_2\ldots\alpha_p}=-\nabla^\mu F_{\mu\alpha_2\ldots\alpha_p}$
for $p\ge1$, set $\codi=0$ on functions, and write
$\Box=\di\codi+\codi\di$. 

Operators with a subscript $\partial$ are those of
$\partial\man$: $\di_\partial$ is its exterior derivative, while $\codi_\partial$
and $\Box_\partial=\di_\partial\codi_\partial+\codi_\partial\di_\partial$ are
defined as above with respect to the induced metric $\gamma=i^*g$. Thus
$\codi_\partial$ is the operator denoted $\codi_\subman$ in the main text, for
$\subman=\partial\man$. 

Forms are real and smooth up to the boundary. The sets
$J^\pm$ are computed in $\man$, allowing causal curves along $\partial \man$.
Causal curves and the sets $J^\pm$ are understood in the $H^1$ sense of
\cite[Convention~2.23]{AkHau2020}, which is also the convention of
\cite{Contini2026}; the sets $I^\pm$ may equivalently be computed with
piecewise smooth timelike curves.

Fix a Cauchy temporal function $t$ increasing to the future with
$\nabla t$ tangent to $\partial \man$, \cf \cite[Thm. 1.1]{AkHau2020}.

\begin{theorem}\label{thm:main}
Let $c_\partial>0$ be constant and $j\in\Omega^1_c(\man)$ such that $\codi j=0$.
The Lorenz-gauge Maxwell problem
\begin{equation}\label{eq:maxwell}
  \Box A=j,\qquad \codi A=0\quad\text{in }\man,\qquad
  \nor{}\di A+c_\partial\,\tr A=0\quad\text{on }\partial \man
\end{equation}
has a unique solution $G^+j$ whose support is contained in $\{t\ge a\}$ for some $a\in\re$, and a unique solution $G^-j$ whose support is contained in $\{t\le a\}$ for some $a\in\re$. These are the retarded and the advanced solution, respectively: $\supp G^\pm j\subset J^\pm(\supp j)$. Moreover,
\begin{equation}\label{eq:conclusions}
    c_\partial\,\codi_\partial\tr G^\pm j=\nor{} j .
\end{equation}
Write $\Omega^1_{c,\codi}(\man)\defeq\{j\in\Omega^1_c(\man)\,|\,\codi j=0\}$ for the space of compactly supported conserved currents.
The operators $G^\pm:\Omega^1_{c,\codi}(\man)\rightarrow \Omega^1(\man)$ are linear, continuous in the smooth topology for
fixed compact source support, and formally adjoint to each other, \ie
$(j,G^-j')_{\man}=(G^+j,j')_{\man}$ for all $j,j'\in\Omega^1_{c,\codi}(\man)$, where
$(\,\cdot\,,\,\cdot\,)_{\man}$ is the integrated metric pairing. Moreover, $G^\pm\Box \alpha=\alpha$ for
every $\alpha\in\Omega^1_c(\man)$ satisfying $\codi \alpha=0$ and $\nor{}\di \alpha+c_\partial\,\tr \alpha=0$, \ie $G^\pm$  are the retarded and advanced propagators for \eqref{eq:maxwell}\footnote{The opposite labelling is used in \cite{Costeri2026}, where $G^+$ denotes the advanced and $G^-$ the retarded propagator.}.
\end{theorem}

The boundary divergence in \eqref{eq:conclusions} is already determined
by \eqref{eq:maxwell}. Indeed, $\codi\di A=j$ and the trace identity
$\codi_\partial\nor{}=-\nor{}\codi$ \cite[Eq. (5b)]{Rubens_2020} give
\begin{equation}\label{eq:div}
  c_\partial\,\codi_\partial\tr A=-\codi_\partial\nor{}\di A=\nor{} j .
\end{equation}

We prove Theorem \ref{thm:main} by making use of the following technical lemma. Write $A=C+\di\phi$, with $\Box\phi=0$. Setting $c_\partial\,\tr\phi=\nor{} C$
turns the boundary condition on $A$ into a Robin condition on the
tangential components of $C$. The normal component of $C$ then satisfies a wave
equation on the boundary. We choose the form of this boundary equation,
\eqref{eq:normal} below with $h=\nor{} j$, so that $\codi C$ satisfies
a homogeneous scalar Robin problem and hence vanishes. This amounts to a different gauge fixing for the system of Eq.~\eqref{eq:adv-ret-effects} with $\subman=\partial\man$ and $j_W=j$: once $\codi C=0$, the pair
$(\xi,\zeta)=(C,-c_\partial^{-1}\nor{} C)$ solves the bulk and boundary equations of that system. It is obtained from $(A,0)$ by the gauge
transformation with $\Lambda=-\phi$, and is the representative in the gauge
$\codi\xi=0$, $c_\partial\zeta=-\nor{}\xi$.

\begin{lemma}\label{lem:wave}
Let $c_\partial>0$, $f\in\Omega^1(\man)$ and $h\in C^\infty(\partial \man)$, and assume
that $\supp f\cup i(\supp h)\subset\{t> a\}$ for some $a\in\re$. The system $\Box C=f$ with $b=\nor{} C$ and
\begin{align}
   \nor{}\di C+c_\partial\,\tr C+\di_\partial b&=0, \label{eq:tangential}\\
   \Box_\partial b+c_\partial(\codi_\partial\tr C-\tr\codi C)&=h \label{eq:normal}
\end{align}
has a unique solution $C\in\Omega^1(\man)$ whose support is contained in $\{t\ge a'\}$ for
some $a'\in\re$. Its support is contained in $J^+(\supp f\cup i(\supp h))$. The same assertions hold for
the scalar wave $\Box u=f_0$ with either $\tr u=\sigma$ or
$(\partial_\nu+c_\partial)u=\sigma$, with $f$ and $h$ replaced by $f_0$
and $\sigma$.
\end{lemma}

\begin{proof}[Proof of Theorem~\ref{thm:main}]
Since $j$ has compact support, choose $a\in\re$ with
$\supp j\subset\{t>a\}$. Lemma~\ref{lem:wave}, applied with $f=j$ and
$h=\nor{} j$, gives a solution $C$ satisfying
\[
  \supp C\subset J^+(\supp j)\subset\{t>a\},
\]
since $i(\supp\nor{} j)\subset\supp j$. Thus $u=\codi C$ has zero Cauchy
data on $\{t=a\}$ and satisfies $\Box u=\codi j=0$.
Taking the normal trace of
$\Box C=j$ and using \eqref{eq:tangential} gives
\[
  \nor{} j=\partial_\nu u-\codi_\partial\nor{}\di C
       =\partial_\nu u+c_\partial\,\codi_\partial\tr C+\Box_\partial b .
\]
Subtracting \eqref{eq:normal} yields $(\partial_\nu+c_\partial)u=0$ on $\partial\man$.
Since $u$ is smooth with $\supp u\subset\{t>a\}$, the uniqueness
assertion of Lemma~\ref{lem:wave} for the scalar Robin problem gives $u=0$; see
also the causal propagation
estimate \cite[Prop.~3.4]{Costeri2026}. There the Robin condition is written as
$(\partial_{n_{\mathrm{in}}}+\kappa)u=0$ with $n_{\mathrm{in}}=-\nu$ the inward unit normal and $\kappa\in\re$, so that
$\kappa=-c_\partial$.
Now suppose $\phi\in\Omega^0(\man)$ solves the scalar
Dirichlet problem $\Box\phi=0$, $\tr\phi=b/c_\partial$. Then the $1$-form $A=C+\di\phi$
satisfies $\codi A=\codi C+\Box\phi=0$ and $\Box A=\Box C+\di\Box\phi=j$.
Moreover, $\di A=\di C$ and
$\tr\di\phi=\di_\partial\tr\phi=c_\partial^{-1}\di_\partial b$, so that
\[
  \nor{}\di A+c_\partial\,\tr A
  =\nor{}\di C+c_\partial\,\tr C+\di_\partial b=0
\]
by \eqref{eq:tangential}, \ie $A$ satisfies the Robin condition in
\eqref{eq:maxwell}.
Since $b=\nor{} C$, we have
$i(\supp b)\subset\supp C\subset J^+(\supp j)$, and $J^+(\supp j)\cap J^-(K)$
is compact for every compact $K\subset\man$. Given this past compact support property of $b$, \cite[Thm.~4.7]{Contini2026} guarantees the existence of a unique past-compactly supported $\phi\in\Omega^0(\man)$ solving the Dirichlet problem above, and this $\phi$ satisfies $\supp\phi\subset J^+(i(\supp b))$.
Hence
$\supp\phi\subset J^+(\supp j)$, and transitivity of
$J^+$ gives the desired support bound for the retarded solution  $G^+j\mathrel{\defeq} C+\di \phi$ to Eq.~\eqref{eq:maxwell}.

Conversely, let $A$ be any solution of \eqref{eq:maxwell} whose support is
contained in $\{t\ge a'\}$ for some $a'\in\re$. Decreasing $a$ if necessary, we may
assume that $\supp A\subset\{t\ge a\}$. We solve $\Box\phi=0$ with
$(\partial_\nu+c_\partial)\phi=\nor{} A$ on $\partial\man$, taking
the unique solution given by Lemma~\ref{lem:wave} whose support is contained
in $\{t\ge a'\}$ for some $a'\in\re$. It satisfies
$\supp\phi\subset J^+(i(\supp\nor{} A))\subset\{t\ge a\}$. For $C=A-\di\phi$ we have
$\Box C=\Box A-\di\Box\phi=j$ and $\codi C=\codi A-\Box\phi=0$. Since
$\nor{}\di\phi=\partial_\nu\phi$, the Robin condition for $\phi$ gives
\[
  b\defeq\nor{} C=\nor{} A-\partial_\nu\phi=c_\partial\,\tr\phi ,
\]
\ie the Robin boundary value of $\phi$ sourced by $A$ amounts to the
Dirichlet boundary value $\tr\phi=b/c_\partial$. Consequently
$\tr C=\tr A-c_\partial^{-1}\di_\partial b$ and $\nor{}\di C=\nor{}\di A$, so
the Robin condition on
$A$ gives \eqref{eq:tangential}, and
\[
  \Box_\partial b+c_\partial\,\codi_\partial\tr C
    =c_\partial\,\codi_\partial\tr A=\nor{} j
\]
gives \eqref{eq:normal}. Moreover,
$\supp C\subset\supp A\cup\supp\phi\subset\{t\ge a\}$, so the auxiliary
problem uniquely determines $C$  by Lemma~\ref{lem:wave}. Then $\phi$
solves $\Box\phi=0$, $\tr\phi=b/c_\partial$ with $\supp\phi\subset\{t\ge a\}$,
and $\{t\ge a\}\cap J^-(K)$ is compact for every compact $K\subset\man$ (see
the proof of Lemma~\ref{lem:wave}). Hence $\phi$ is uniquely determined by
$b$ \cite[Thm.~4.7]{Contini2026}, and so is $A=C+\di\phi$.
This proves
retarded uniqueness in the class of solutions supported in $\{t\ge a'\}$ for some $a'\in\re$. Reversing the time orientation gives the advanced result.

Linearity of $G^\pm$ follows from uniqueness. Every $\alpha$
in the last assertion of the
theorem solves \eqref{eq:maxwell} for $j=\Box \alpha$ and vanishes both before
and after its compact support, so that it belongs to both uniqueness classes of the theorem. Since $\codi\Box \alpha=\Box\codi \alpha=0$,
$G^\pm\Box \alpha=\alpha$. To prove continuity of $G^\pm$, note that for a fixed compact $K$ the smooth conserved currents
supported in $K$ form a closed Fr\'echet subspace of $\Omega^1(\man)$.
If $j_n\to j$ there and $G^\pm j_n\to A$ in $C^\infty_{\rm loc}$, then
$A$ satisfies \eqref{eq:maxwell} and is supported in the closed set
$J^\pm(K)$, on which $\pm t$ is bounded below. Uniqueness identifies $A=G^\pm j$, so continuity follows
from the closed graph theorem.

Finally, let $A=G^+j$ and $A'=G^-j'$ for compactly supported conserved currents $j,j'$. Then $A$ and $A'$ have
supports whose intersection lies in the compact set
$J^+(\supp j)\cap J^-(\supp j')$.
Writing $(\,\cdot\,,\,\cdot\,)_N$ for the integrated metric pairing on $N$,
Green's formula \cite[Eq. (28)]{Rubens_2020} gives
\[
  (j,A')_{\man}-(A,j')_{\man}
  =(\tr A,\nor{}\di A')_{\partial \man}-(\nor{}\di A,\tr A')_{\partial \man}=0
\]
by the two Robin conditions, proving formal adjointness of the retarded and advanced propagators.
\end{proof}
We now prove Lemma \ref{lem:wave}.
\begin{proof}[Proof of Lemma \ref{lem:wave}]
The scalar Dirichlet case is covered by \cite[Thm.~4.7]{Contini2026}. The scalar Robin case for homogeneous data (i.e.~$\sigma=0$) is covered by \cite[Props.~3.4 and 3.5, Thm.~3.6]{Costeri2026},
with $\kappa=-c_\partial$ as above. We will adapt their arguments to cover the inhomogeneous boundary data case, but first we prove existence, uniqueness and support properties of the system involving $(C,b)\in\Omega^1(\man)\times \Omega^0(\partial \man)$.

In order to prove existence and the required properties of retarded solutions of the system $\Box C=f$ and $b=nC$ with the boundary conditions \eqref{eq:tangential} and \eqref{eq:normal}, we proceed as follows. First we show existence of for spatially compact spacetimes with boundaries on compact time intervals. Following a convenient choice of coordinates, we show that a weak solution can be obtained using the Galerkin approximation method, which can be shown to converge to a solution that is smooth in time within an appropriate Hilbert space using energy estimates. We then establish spatial regularity of these solution using a Sobolev bootstrap argument, showing that the constructed solution is smooth and solves the boundary value problem strongly. We then proceed to prove the retarded support of the constructed solution, related to the finite propagation speed of solutions, which also proves uniqueness of the established solution provided vanishing initial data. Lastly, we show that our existence and uniqueness result can be extended to arbitrary globally hyperbolic manifolds with timelike boundary.

\smallskip\noindent\emph{Geometric preliminaries.}  First work on a compact time interval $I=[a,T]$ with compact Cauchy
surface $\Sigma$. By \cite[Thm.~1.1]{AkHau2020} we may choose a diffeomorphism
$\man\cong\re\times\Sigma$, with $t$ the projection onto the first factor (recall that $t$ was fixed such that $\nabla t$ tangent to $\partial\man$) such that the metric splits as 
$g=-\beta^2\di t^2+k_t$ for $k_t$ a smooth family of Riemannian metrics on $\Sigma$.
Set $\man_I\defeq t^{-1}(I)\cong I\times\Sigma$, with $a$ such that
$\supp f\cup i(\supp h)\subset \{t>a\}$, and write
$S=\partial\Sigma$, so that $I\times S$ is diffeomorphic to the timelike boundary of $\man_I$. By continuity of $t$ and the support assumptions of $f$ and $h$ we know that $f$ and $h$ vanish in a neighbourhood of $t^{-1}(a)$.

Upon identifying $\man_I=I\times \Sigma$ using the splitting above, we now modify the coordinates near $I\times S$ in a manner convenient for our analysis. For each $t\in I$, let $n_t$ be the outward unit normal of $S$ in
$(\Sigma,k_t)$, and let $E_t(r,y)\defeq\exp^{k_t}_y(rn_t)$, with $r\le0$ and
$y\in S$, be its normal collar. The velocity $\dot E_t\circ E_t^{-1}$
vanishes on $S$. After shrinking the collar, cut this velocity off to a
smooth family of vector fields $\{Y_t\}_{t\in I}$ supported near $S$, with
$|Y_t|_{k_t}<\min_{\man_I}\beta$. Its flow $\Phi_t$, with
$\Phi_a=\mathrm{id}$, satisfies $\Phi_t\circ E_a=E_t$ near $S$.
This provides an alternative identification $(t,x)\mapsto(t,\Phi_t(x))$ of $I\times\Sigma$
with $\man_I$, with $x=E_a(r,y)$ in the collar, which we will use in what follows. Here $X=\partial_t$
corresponds to $\partial_t+Y_t$ in the original splitting, hence
$g(X,X)=-\beta^2+|Y_t|^2_{k_t}<0$, where $Y_t$ vanishes on $S$. Furthermore, in a sufficiently small neighbourhood of $I\times S$ the collar coordinates are independent of $t$. 
 At $r=0$, we have
$\partial_r=n_t=\nu$ (and thus in particular the normal trace operator $C\mapsto C_r|_S$ is independent of $t$). Moreover, at $r=0$ the vector $\partial_r$ has unit length and is orthogonal to $TS$ and, since $Y_t$
vanishes on $S$, to $X$. Hence the metric at $r=0$ is
$-\beta^2\di t^2+\di r^2+k_t|_S$, so that
$g^{r\mu}=\delta^\mu_r$ and the induced boundary metric $\gamma$ satisfies $\gamma^{tB}=0$ on $I\times S$, where $B$ labels coordinates on $S$.

Write $C=C_r\di r+C_T$ in this collar, with the time component included in
$C_T$. At $r=0$ we have $b=C_r$ and
$\nor{}\di C=\partial_r C_T-\di_\partial b$. In
$\codi_\partial\tr C-\tr\codi C$ the tangential derivatives cancel,
leaving $\partial_r C_r$ and a term of order zero. Hence
\eqref{eq:tangential}--\eqref{eq:normal} become
\begin{equation}\label{eq:collar}
   (\partial_r+c_\partial)C_T=0,\qquad
   \Box_\partial b+c_\partial\,\partial_r C_r=h+\Pi(C|_{\partial \man}),
\end{equation}
where $\Pi$ is a smooth bundle map\footnote{Explicitly, $\Pi(C|_{\partial \man})\defeq c_\partial (C(\nabla_{\partial_r}\partial_r|_{r=0})-H\nor{}C)$, where $H$ is the mean curvature of the boundary, \ie the trace with respect to $\gamma$ of its second fundamental form $g(\nabla_{\,\cdot\,}\nu,\,\cdot\,)$. Since $g(\partial_r,\partial_r)=1$ in the collar, $\nabla_{\partial_r}\partial_r$ is orthogonal to $\partial_r$, so $\Pi$ involves only $C_T|_S$ and $b$.}.

\smallskip\noindent\emph{Existence of weak solutions on a compact slab.}
For each $t\in I$, the identification above lets us regard $C(t)$ as a
section of the vector bundle $E=\mathbb R\,\di t\oplus T^*\Sigma$ over
$\Sigma$. On $E$ fix a positive fibre metric and a compatible connection
$D$, both independent of $t$. In the collar we choose them of product type
with respect to the orthogonal splitting
$E=\mathbb R\,\di t\oplus\mathbb R\,\di r\oplus T^*S$, with $\di r$ of unit
length, so that $D_{\partial_r}$ acts as $\partial_r$ on the components of a section in the frame $\di t$, $\di r$, $\di y^B$. This choice
makes $\di r$ orthogonal to the subbundle
$\mathbb R\,\di t\oplus T^*S$ in which $C_T(t)$ takes values for every
$t$.
Take fixed densities
$\di x,\,\di S$ on $\Sigma$ and $S$ respectively with $\di x=|\di r|\,\di S$ on the collar neighbourhood. Denote the spacetime
volume densities on $\man_{I}$ and $I\times S$ by $\rho\,|\di t|\,\di x$ and
$\rho_\partial|\di t|\,\di S$, where $\rho$ and $\rho_\partial$ are
functions on $I\times\Sigma$ and $I\times S$. Since $g^{r\mu}=\delta^\mu_r$
at $r=0$, the metric there splits as $\di r^2+\gamma$, so that
$\rho(t,\cdot)|_S=\rho_\partial(t,\cdot)$ for every $t\in I$, \ie
$\rho=\rho_\partial$ on $I\times S$.
Use the spaces
\[
  \HH=L^2(\Sigma;E)\oplus L^2(S),\qquad
  \VV=\{(C,b)\in H^1(\Sigma;E)\oplus H^1(S):C_r|_S=b\},
\]
defined using the time-independent fibre metric and connection and volume densities.
The trace theorem, \cf \cite[\S 5.5, Thm. 1]{Evans2010} applied in local charts and trivialisations, ensures that $\VV$ is closed in $H^1\oplus H^1$, and thin collar
extensions give density of $\VV$ in $\HH$: given $(C,b)\in\HH$,
approximate $C$ in $L^2$ by a smooth section $C'$ compactly supported in the
interior of $\Sigma$, and $b$ in $L^2(S)$ by $b'\in C^\infty(S)$. Fix
$\chi\in C^\infty_c((-1,0])$ with $\chi(0)=1$. For small $\varepsilon>0$ the
pair $\bigl(C'+\chi(r/\varepsilon)\,b'\,\di r,\;b'\bigr)$ lies in $\VV$, and,
since $\di x=|\di r|\,\di S$ and $\di r$ has unit length,
\[
  \bigl\|\chi(r/\varepsilon)\,b'\,\di r\bigr\|_{L^2(\Sigma;E)}^2
  =\varepsilon\,\|\chi\|_{L^2}^2\,\|b'\|_{L^2(S)}^2\longrightarrow0
\]
as $\varepsilon\to0$. For scalar functions on a bounded domain in
$\re^N$ with $C^1$ boundary, the corresponding density statement is
proved in \cite[Lemma~2.1]{Vitillaro2017}.

For $U, V\in\VV$, with $U=(C,b)$, $V=(v,w)$, set
\begin{align}
  a_t(U,V)={}&(U,V)_{\HH}
     +\int_\Sigma \rho\,g^{ij}\langle D_i C,D_j v\rangle\,\di x\nonumber\\
     &+\int_S \rho_\partial
       \bigl(c_\partial^{-1}\gamma^{AB}\partial_A b\,\partial_B w
                         +c_\partial\langle C_T,v_T\rangle\bigr)\,\di S .\label{eq:a_t}
\end{align}
Here $i,j$ and $A,B$ are spatial indices on $\Sigma$ and $S$.
The spatial blocks of the inverse metrics are positive since $X$ is
timelike. Thus $a_t(U,U)$ is uniformly equivalent to $\|U\|_{\VV}^2$.

Let $C$ be a smooth solution of $\Box C=f$ satisfying
\eqref{eq:tangential}--\eqref{eq:normal}, and set
$U(t)=(C(t),b(t))$, where $b=\nor{} C=C_r|_S$. Then $U(t)\in\VV$.
For $V=(v,w)\in\VV$, test the bulk equation against $\rho v$ on $\Sigma$
and the second equation in \eqref{eq:collar} against
$\rho_\partial w/c_\partial$ on $S$. Integrating the spatial derivatives
by parts gives the spatial terms in $a_t$. In particular, since
$\rho|_S=\rho_\partial$, $v_r|_S=w$ and
$\partial_r C_T=-c_\partial C_T$, the boundary contributions combine as
\begin{align*}
 &-\int_S\rho_\partial\langle\partial_r C,v\rangle\,\di S
   +\int_S\rho_\partial\,\partial_r C_r\,w\,\di S\\
 &\qquad=-\int_S\rho_\partial\langle\partial_r C_T,v_T\rangle\,\di S
   =c_\partial\int_S\rho_\partial\langle C_T,v_T\rangle\,\di S .
\end{align*}
This is the boundary term in $a_t$. There are no further boundary terms:
$\partial S=\emptyset$, and the mixed time-space derivatives are not
integrated by parts.
Collecting the time derivatives and lower-order terms, we obtain, for
every $V\in\VV$,
\begin{equation}\label{eq:weak}
  (M_t\ddot U+P_t\dot U+R_t(U,\dot U),V)_{\HH}+a_t(U,V)=(F,V)_{\HH} ,
\end{equation}
Here $F=(\rho f,\rho_\partial h/c_\partial)$, and $M_t$ multiplies the
bulk and boundary components by $-\rho g^{tt}$ and
$-\rho_\partial\gamma^{tt}/c_\partial$, respectively; both are uniformly
positive. The operator $P_t:\VV\to\HH$ is the skew part of the mixed
time-space derivative operator
$-2\rho g^{ti}D_i$ acting on the bulk component. It has no boundary
component, because $\gamma^{tB}=0$ on $I\times S$.
Since $g^{tr}=0$ on $S$, \ie the bulk transport is tangent to $S$, integrating
$-2\rho g^{ti}D_i$ by parts produces no boundary term. Hence its symmetric part has order
zero and contributes to $R_t$, while $(P_t Z,Z)_{\HH}=0$ for $Z\in\VV$.

The remaining terms are linear and have the form
\[
  R_t(U,\dot U)=R^0_tU+R^1_t\dot U ,\qquad
  R^0_t\in\mathcal L(\VV,\HH),\quad R^1_t\in\mathcal L(\HH,\HH).
\]
Here $R^0_tU$ contains at most first spatial derivatives, the boundary
term involving $\Pi(C|_{\partial\man})$, and $-U$ to compensate for
$(U,V)_{\HH}$ in $a_t$. Its boundedness follows from smoothness of the
coefficients and the trace theorem. The term $R^1_t\dot U$ contains no
spatial derivatives of $\dot U$, so $R^1_t$ is bounded on $\HH$.
All coefficients are smooth in $t$.

For the Galerkin approximation, \cf \cite[\S 7.2.2(a)]{Evans2010},
choose linearly independent $e_k\in\VV$ such that the spaces
$\VV_N=\operatorname{span}\{e_1,\ldots,e_N\}$ have dense union in $\VV$. Set
$U_N(t)=\sum_{k=1}^N u^k(t)\,e_k$. Requiring \eqref{eq:weak} for
$V=e_1,\ldots,e_N$ gives the linear ODE for
$\mathbf u=(u^1,\ldots,u^N)$,
\[
  \mathbf M(t)\ddot{\mathbf u}+\mathbf B(t)\dot{\mathbf u}+\mathbf K(t)\mathbf u
  =\mathbf F(t),\qquad \mathbf u(a)=\dot{\mathbf u}(a)=0,
\]
where
\begin{align*}
  \mathbf M_{lk}&=(M_te_k,e_l)_{\HH}, &
  \mathbf B_{lk}&=\bigl((P_t+R^1_t)e_k,e_l\bigr)_{\HH},\\
  \mathbf K_{lk}&=a_t(e_k,e_l)+(R^0_te_k,e_l)_{\HH}, &
  \mathbf F_l&=(F,e_l)_{\HH}.
\end{align*}
The matrix $\mathbf M(t)$ is symmetric and positive definite because
$M_t$ is uniformly positive and the $e_k$ are linearly independent.
The coefficients are smooth, so this initial-value problem has a unique
solution on $I$.
For $W=\partial_t^j U_N$ use the energy
\[
  E_j=a_t(W,W)+(M_t\dot W,\dot W)_{\HH}.
\]
Since $a$ precedes the sources, the Galerkin ODE is homogeneous on an upper neighbourhood of $a$. Its zero initial data give $U_N=0$ there,
so $\partial_t^k U_N(a)=0$ for every $k\ge0$. Testing with $V=\dot U_N$ in \eqref{eq:weak}
gives $\dot E_0\le B_0(E_0+\|F\|_{\HH}^2)$ with $B_0$ independent of $N$, and Gronwall's inequality
bounds $E_0$ on $I$ independently of $N$.

Fix $j\ge1$ and suppose that $E_0,\ldots,E_{j-1}$ are uniformly bounded
on $I$. Differentiate the Galerkin equation $j$ times, test with $\dot W$,
and integrate from $a$ to $t$. In each term
$(\partial_t^\ell a_t)(\partial_t^{j-\ell}U_N,\dot W)$, $1\le\ell\le j$,
integrate by parts in time. The endpoint term at $a$ vanishes. At $t$,
boundedness of $\partial_t^\ell a_t$ and coercivity of $a_t$ give
\[
  \bigl|(\partial_t^\ell a_t)(\partial_t^{j-\ell}U_N,W)\bigr|
  \le C_j\sqrt{E_{j-\ell}(t)E_j(t)} .
\]
Since $j-\ell<j$, the sum of the endpoint terms is bounded in absolute
value by $K_j\sqrt{E_j(t)}$. The remaining integrands are bounded by
$C_j\sum_{k=0}^j(E_k+\|\partial_t^k F\|_{\HH}^2)$. The induction
hypothesis and smoothness of $F$ therefore give
\[
  E_j(t)\le K_j\sqrt{E_j(t)}+A_j+B_j\int_a^t E_j(s)\,\di s ,
\]
with $K_j,A_j,B_j$ independent of $N$. Using
$K_j\sqrt{E_j(t)}\le \tfrac12 E_j(t)+\tfrac12 K_j^2$ and subtracting
$\tfrac12 E_j(t)$ from both sides yields
\[
  E_j(t)\le 2A_j+K_j^2+2B_j\int_a^t E_j(s)\,\di s .
\]
Gronwall's inequality \cite[App.~B.2]{Evans2010} now gives
$\sup_I E_j\le(2A_j+K_j^2)e^{2B_j(T-a)}$, completing the induction. A diagonal weak-$*$ limit solves \eqref{eq:weak} by density of $\bigcup_N\VV_N$ in $\VV$.
All its time derivatives lie in $L^\infty(I;\VV)$, so $U\in C^\infty(I;\VV)$.

\smallskip\noindent\emph{Spatial regularity of weak solutions on a compact slab.} We fix $t\in I$ and define $L_t:\VV\to\VV'$ by $(L_tU)(V)=a_t(U,V)$ with $a_t$ as in Eq.~\eqref{eq:a_t}. We will use this operator to set up a Sobolev regularity bootstrap argument:
If $U\in\VV$ and $L_tU\in H^s(\Sigma;E)\oplus H^s(S)$ (identified as a subspace of $\VV'$ via the pairing in $\HH$) for $s\in\mathbb{N}_0$, then $U$ is in
$H^{s+2}$ componentwise. This is shown as follows. For $s=0$ we first test $L_tU$ with smooth $(w,0)\in \VV$ with $w$ compactly supported, $L_t U$ being $H^0$ componentwise entails that weakly
\begin{equation}
\label{eq:elliptic}
    (1+A_t)C\in H^0(\Sigma;E),
\end{equation}
where $A_t$ is an elliptic second order differential operator with principal symbol 
\begin{equation}
    \sigma_{A_t}(x,\xi)=\rho g^{ij}\xi_i\xi_j \mathrm{id}_{E_x}.
\end{equation}
Since $C\in  H^1(\Sigma;E)$ by the fact that $U\in \VV$, we find that $C$ has interior $H^2$ regularity, i.e.~$C\in H^2_{\textup{loc}}(\Sigma;E)$, having used \cite[\S 6.3.1, Thm.~1]{Evans2010} (componentwise and extended to arbitrary compact manifolds with boundaries $\Sigma$ using a partition of unity).
Testing for general smooth forms $(w,v)\in \VV$ yield additionally (weakly)
\begin{equation}\label{eq:boundary-relations}
    (\partial_r C_T+c_\partial C_T)=0,\qquad
    \frac{1}{\rho_\partial}\partial_A \rho_\partial \gamma^{AB}\partial_b b-c_\partial \partial_r C_r\restriction_{S}\in H^0(S),
\end{equation}
where $\partial_r C_r\restriction_{S}\in H^{-\frac{1}{2}}(S)$ since $C\in H^1(\Sigma;E)$ satisfies \eqref{eq:elliptic}. Indeed, Green's first identity then holds in weak form and defines the conormal derivative of $C$ with respect to $A_t$ as an element of $H^{-\frac{1}{2}}(S;E\restriction_S)$, \cf \cite[Lemma~4.3]{McLean2000} applied in local charts and trivialisations. Since $g^{rj}=\delta^j_r$ and $\rho=\rho_\partial$ on $S$, and $D_{\partial_r}$ acts as $\partial_r$ on components, this conormal derivative is $\rho_\partial\,\partial_r C\restriction_S$. Its $\di r$-component divided by $\rho_\partial$ is $\partial_r C_r\restriction_S$.
From here we conclude by elliptic regularity that $b=C_r\restriction_S\in H^{\frac{3}{2}}(S)$. Combining this boundary data for $C$ with Eq.~\eqref{eq:elliptic}, and noting that in the collar the elliptic equations for $C_T$ and $C_r$ decouple, we find $C\in H^2(\Sigma;E)$. In detail, work with the components of $C$ in the collar frame $\di t$, $\di r$, $\di y^B$ near $S$, and in local trivialisations away from $S$. By \eqref{eq:elliptic} and since $C\in H^1(\Sigma;E)$, each component $u$ solves a scalar second-order equation with principal symbol $\rho g^{ij}\xi_i\xi_j$ and right-hand side in $H^0$, once the lower-order couplings between the components are moved to the right-hand side. For $u=C_r$, the Dirichlet datum $b\in H^{\frac{3}{2}}(S)$ gives $C_r\in H^2$ near $S$ by \cite[Thm.~4.18(i)]{McLean2000}. By $(\partial_r+c_\partial)C_T\restriction_S=0$, the conormal derivative of each component $u$ of $C_T$ is $\rho_\partial\,\partial_r u\restriction_S=-\rho_\partial c_\partial\, u\restriction_S\in H^{\frac{1}{2}}(S)$ by the trace theorem, and $C_T\in H^2$ near $S$ by \cite[Thm.~4.18(ii)]{McLean2000}. Combined with the interior regularity of $C$ shown above, this yields $C\in H^2(\Sigma;E)$.
Using this, the trace theorem yields $\partial_rC_r\restriction_S\in H^{\frac{1}{2}}(S)$, and thus $b\in H^2(S)$ by elliptic regularity on $S$.
Inductively, at order $s\ge1$ we have from the $s-1$ case $C\in H^{s+1}(\Sigma;E)$ and $b\in H^{s+1}(S)$, and the same steps as above yield $b\in H^{s+3/2}$, and in turn $C\in H^{s+2}$ and
$b\in H^{s+2}$. Since the estimates used above depend only on the $t$-independent fibre metric and covariant derivatives, the collar coordinates and the the bounded geometry of $M_I$, the estimates can be chosen uniform on $I$. In short one finds that there exist for each $s\in \mathbb{N}_0$ a $\tilde{C}_s>0$ such that
\begin{equation}
\label{eq:Sob_bootstrap}
    \Vert U\Vert_{H^{s+2}}\leq \tilde{C}_s\Vert L_t U\Vert_{H^s},
\end{equation}
for all $U=(C,b)\in \VV$ with $(\partial_r+c_\partial) C_T\restriction_S=0$ and $L_tU$ of $H^s$-regularity for all $t\in I$, where 
\begin{equation}
    L_t(C,b)=((1+A_t)C,\rho_\partial\partial_r C_r+(1-c_\partial^{-1}\partial_A\rho_\partial \gamma^{AB}\partial_B) b).
\end{equation}

We now apply this regularity bootstrap to solutions to weak solutions of \eqref{eq:weak} and their time derivatives. Rewriting \eqref{eq:weak} for all $t\in I$ with $U(t)=(C(t),b(t))$ as
\begin{equation}
    L_tU(t)=F(t)-M_t\ddot{U}(t)-(P_t+R_t^1)\dot{U}(t)-R_t^0U(t),\qquad (\partial_r+c_\partial)C_T(t)\restriction_S=0.
\end{equation} If all
$\partial_t^jU$ are $H^k$-regular, we find that $\partial_t^jL_tU(t)$ are $H^{k-1}$-regular. Clearly the bootstrap of Eq.~\eqref{eq:Sob_bootstrap} then yields $H^{k+1}$ regularity of $U(t)$ for all $t\in I$. Furthermore, since the Robin boundary condition for $C_T$ (in the chosen collar coordinates) is $t$-independent, i.e.~$(\partial_r+c_\partial)\partial_t^jC_T(t)\restriction_S=0$ for all $j\in\mathbb{N}_0$, we may inductively apply the regularity boostrap to $L_t\partial_t^j U(t)=[L_t,\partial_t^j]U(t)+\partial_t^jL_tU(t)$, where we note that $[L_t,\partial_t^j]U(t)$ can be written as a linear combination of second order differential operators acting on $\partial_t^i U(t)$ for $i<j$. We thus find that $\partial_t^j U(t)$ is of $H^{k+1}$-regularity for all $j\in\mathbb{N}_0$. Since for fixed $j$ the estimates involved can be chosen uniform in $t\in I$, one thus finds that for all $j,k\in\mathbb{N}_0$ $\partial_j\in U \in L^\infty(I,H^k(\Sigma;E)\oplus H^k(S))$. 
 Hence
each $\partial_t^jU$ is Lipschitz in $t$ with values in $H^k$, so that
$U\in C^\infty(I;H^k)$ for every $k$. This proves
smoothness up to the boundary by Sobolev embedding.

\smallskip\noindent\emph{Existence of smooth strong solutions on a compact slab.} The smooth solution $U=(C,b)$ of \eqref{eq:weak} is a classical solution.
Indeed, reversing the integrations by parts above, \eqref{eq:weak} with
$V=(v,0)$ and $v$ compactly supported in the interior of $\Sigma$ gives
$\Box C=f$. For general $V=(v,w)\in\VV$ only boundary integrals remain. They
vanish for all $v_T|_S$ and all $w$, which can be prescribed independently, and
this gives the two equations in \eqref{eq:collar}, \ie
\eqref{eq:tangential}--\eqref{eq:normal}, with $b=\nor{} C$ because $U(t)\in\VV$. Since all time derivatives of $U_N$
vanish (uniformly) on a neighbourhood of $t=a$, so do those of $U$.

\smallskip\noindent\emph{Finite propagation speed.}
We follow an adaption of the strategy for the scalar Dirichlet case as in \cite[Thm.~4.12]{Contini2026} and the scalar Robin case as in \cite[Prop.~3.4]{Costeri2026}. Extend $D$ to a connection on $T^*M_I$ over $M_I$ by $D_X=\partial_t$. For a section $\psi$ of $T^*M_I$ use the wave stress tensor
\[
  T_{\mu\lambda}[\psi]=\langle D_\mu \psi,D_\lambda \psi\rangle
      -\tfrac12 g_{\mu\lambda}
       \bigl(g^{\alpha\beta}\langle D_\alpha \psi,D_\beta \psi\rangle+|\psi|^2\bigr)
\]
and its scalar analogue $T_\gamma$ on the boundary. Define
\[
  J=-T[C](X,\cdot)^{\sharp_g},\qquad
  J_\partial=-c_\partial^{-1}T_\gamma[b](X,\cdot)^{\sharp_\gamma}
                        +\tfrac{c_\partial}{2}|C_T|^2X .
\]
Both currents are future causal wherever
nonzero. Indeed, choosing at each point in $M_I$ a tuple of orthonormal spacelike vectors $(e_1,...,e_{m-1})$ orthogonal to $e_0=\frac{1}{\sqrt{-g(X,X)}}X$, we compute for the bulk current
\begin{align*}
    g(J,X)&=\frac{1}{2}g_{tt}\left(\sum_{i=0}^{m-1}\vert D_{e_i} C\vert^2+|C|^2\right)<0,\\
    g(J,J)&=g_{tt}\left(\frac{1}{4}\left(\sum_{i=0}^{m-1}\vert D_{e_i} C\vert^2+|C|^2\right)^2-\sum_{i=1}^{m-1}\langle D_{e_0}C,D_{e_i}C\rangle^2\right)\leq 0,
\end{align*}
having used Cauchy-Schwartz in the latter estimate. For the boundary current, we may choose without loss of generality $e_{m-1}=\partial_r$ and we similarly have (given $c_\partial>0$)
\begin{align}
    \gamma(J_\partial,X)&=\frac{1}{2}\gamma_{tt}c_\partial^{-1}\left(\sum_{i=0}^{m-2}\vert e_i(b)\vert^2+b^2+c_\partial^2\vert C_T\vert^2\right)<0,\\
    \gamma(J_\partial,X)&=\gamma_{tt}c_\partial^{-2}\left(\frac{1}{4}\left(\sum_{i=0}^{m-2}\vert e_i(b)\vert^2+b^2+c_\partial^2\vert C_T\vert^2\right)^2-\sum_{i=1}^{m-2}\langle e_0(b),e_i(b)\rangle^2\right)\leq 0.
\end{align}
Integrating the densities $Z=g_{tt}^{-1}\rho g(J,X)$ over $\Sigma$ and $z=\gamma_{tt}^{-1}\rho_\partial\gamma(J_\partial,X)$ over $S$ controls the $H^1$ Sobolev norm of $C$ and the sum of the $H^1$ norm of $b$ and the $L^2$ norm of $C_T\restriction_{\partial_S}$ respectively. Noting that we may write
\begin{equation}
     \operatorname{div} J=-\langle g^{\alpha\beta}D_{\alpha}D_{\beta}C,\partial_tC\rangle+\text{lower orders},
\end{equation} 
where the lower order terms contain only up to first-order derivatives of $C$, we may use the equation of motion $\Box C=f$ to uniformly bound $\vert \operatorname{div} J\vert\leq \tilde{B}(Z+\vert f\vert^2)$. To give a similar estimate for $J_\partial$, note first that 
\begin{equation}
    g(J,e_3)\restriction_S=-\langle\partial_r C,\partial_t C\rangle\restriction_{S}=-(\partial_r C_r)\restriction_S\partial_t b+\frac{c_\partial}{2}\partial_t \vert C_T\vert^2\restriction_S,
\end{equation}
having used the Robin boundary condition for $C_T$. It follows that we may write
\begin{equation}
    \operatorname{div}_\partial J_\partial-g(J,e_3)\restriction_{S}=\left(c_\partial^{-1} \Box b+(\partial_r C_r)\restriction_S\right)\partial_t b+\text{lower orders},
\end{equation}
and using the boundary equation of motion $\Box b+c_\partial(\partial_r C_r)\restriction_S=h+\Pi(C\restriction_S)$, where $\Pi(C\restriction_S)$ only contains terms depending linearly on $C_T$ and $b$ (without any derivatives), we may uniformly estimate $\vert \operatorname{div}_\partial J_\partial-g(J,e_3)\restriction_{S}\vert\leq \tilde{b}(z+\vert h\vert^2)$. Integrating $\operatorname{div} J$ over compact subset $K\subset M_I$ with Lipschitz boundary $\partial K$ and $\operatorname{div}_\partial J_\partial-g(J,e_3)\restriction_{S}$ over $K_S=I\times S\cap K$ yields by the divergence theorem \cite[Thm.~3.34]{McLean2000}
\begin{equation}
\label{eq:div_int}
    \int_{K} \operatorname{div} J\operatorname{dVol}_g+\int_{K_S} (\operatorname{div}_\partial J-g(J,\partial_r)\restriction_S)\operatorname{dVol}_{\gamma}=\int_{\partial K\setminus K_S} \textup{n}(J)\operatorname{dVol}_{\partial K}+\int_{\partial K_S} \textup{n}_\partial(J_\partial)\operatorname{dVol}_{\partial K_S},
\end{equation}
where $\textup{n}$ and $\textup{n}_\partial$ the outward pointing normal co-vectors at $\partial K$ and $\partial K_S$ respectively and $\operatorname{dVol}_{\partial K}$ and $\operatorname{dVol}_{\partial K_S}$ the induced boundary volume forms from $\operatorname{dVol}_{g}$ and $\operatorname{dVol}_{\gamma}$ respectively.

We now take for each $q\in M_I\setminus J^+(\supp(f)\cup \supp(h))$ and $s<t(q)$ the Lipschitz integration domain (see \cite[Lem.~4.11]{Contini2026})
\begin{equation}
    K_{q,s}=J^-(q)\cap [a,s]\times \Sigma,
\end{equation}
and it's intersection with $\partial\man$ (itself being a past set in $\partial\man$, thus also Lipschitz by \cite[Lem.~4.11]{Contini2026}. Since $f$ and $h$ vanish on $K_{q,s}$, we may use the upper bounds on the divergences of the currents derived above to estimate the left hand side of Eq.~\eqref{eq:div_int}
\begin{equation}
    \left\vert\int_{K_{q,s}} \operatorname{div} J\operatorname{dVol}_g+\int_{K_{q,s,S}} (\operatorname{div}_\partial J-g(J,\partial_r)\restriction_S)\operatorname{dVol}_{\gamma}\right\vert\leq \tilde{C}\int_a^s \mathcal{E}(t)\,\di t,
\end{equation}
where
\begin{equation}
    \mathcal{E}(t)=\int_{K_{q,s}\cap\{t\}\times \Sigma} Z\di x+\int_{K_{q,s,S}\cap\{t\}\times S} z\di S.
\end{equation}
and $\tilde{C}>0$ depending only on the geometry of $I^{-1}(q)\cap\{t>a\}$. To estimate the right-hand side of Eq.~\eqref{eq:div_int}, we use future directedness of $J$ to conclude that the boundary integrands $\textup{n}(J)$ and $\textup{n}_\partial(J_\partial)$ over the achronal Lipschitz boundaries of $K_{g,s}$ are positive semi-definite, whereas the spacelike boundary contributions are of the form $\mathcal{E}(t)-\mathcal{E}(a)$ and thus
\[
   \mathcal E(s)\le \mathcal E(a)+\tilde{C}\int_a^s\mathcal E(t)\,\di t.
\]
By Gr\"onwall's inequality, we have that if $\mathcal{E}(a)=0$ then $\mathcal{E}(t)=0$ for all $a\leq t<s$. We conclude that for the solution $U=(C,b)$ on $M_I$ constructed above we have $C\restriction K_{q,s}=0$ and $b\restriction_{K_{q,s,S}}=0$ for all $q\in M_I\setminus J^+(\supp(f)\cup \supp(h))$, it follows that $\supp C\subset  M_I\cap J^+(\supp(f)\cup \supp(h))$ and $\supp b\subset (I\times S)\cap J^+(\supp(f)\cup \supp(h))$.
This proves uniqueness and the claimed domain of dependence; in particular, the solutions constructed on $[a,T]$ for different $T$ agree.

\smallskip\noindent\emph{Globalization.}
For every compact $K\subset \man$, the set $K_a=J^-(K)\cap\{t\ge a\}$ is
compact. Otherwise the limit-curve theorem would give a past-inextendible
causal curve from $K$ staying above $a$, contrary to the Cauchy property, \cf
\cite[Prop. 2.17 and Thm. 3.8]{AkHau2020}. In the original orthogonal splitting
choose a compact smooth spatial subdomain agreeing with $\Sigma$ near the
projection of $K_a$, by truncating an exhaustion and rounding corners away
from that projection. Its cylindrical boundary is timelike and
$\nabla t$ is tangent to it, so the truncated spacetime is of the type treated
in the compact-slab step. Use data
agreeing near $K_a$ and cut off before the artificial wall.
On the artificial wall impose the same boundary conditions
\eqref{eq:tangential}--\eqref{eq:normal}, with vanishing datum; any other
choice covered by the compact-slab step would do. The compact-slab
construction and the cone estimate on $K_a$ make the solution
on the interior of $K$ independent of the cutoff and the artificial wall.
Indeed, for $q$ in the interior of $K$ the set
$I^-(q)\cap\{t\ge a\}$ is contained in $K_a$ and is the same whether computed
in $\man$ or in the truncated spacetime, so the cone estimate never reaches
the wall.
These solutions agree on overlaps and hence give a global solution.
Uniqueness among solutions supported in $\{t\ge a'\}$ for some
$a'\in\re$ follows in the same way: after decreasing $a$ below $a'$, the
difference of two such solutions has zero data on $t^{-1}(a)$, and the cone
estimate, applied in a truncated spacetime containing $K_a$, shows that it
vanishes on the interior of $K$.
For the closed data support $K_0$, bounded below in $t$, $J^+(K_0)$ is
closed by the same compactness and closedness of the causal relation.
If $p\notin J^+(K_0)$, choose $q\in I^+(p)\setminus J^+(K_0)$.
The cone estimate gives vanishing on $I^-(q)$, a neighbourhood of $p$.

\smallskip\noindent\emph{Scalar Robin with inhomogeneous boundary data.} It remains to prove that the scalar wave equation $\Box u=0$ with boundary data $(\partial_\nu+c_\partial)u=\sigma$ has a unique solution whose support is contained in $\{t\geq a'\}$ for some $a'\in\mathbb{R}$ when the support of $\sigma$ is contained in $\{t > a'\}$. Uniqueness of this solution follows from uniqueness of such solutions to the homogeneous boundary data problem (i.e.~$\sigma=0$) proven in \cite[Prop.~3.5]{Costeri2026}. Applying this uniqueness result to the manifold $I^-(q)$ for $q\in M\setminus J^+(\supp(\sigma))$ yields that this solution $u$ necessarily vanishes on such $I^-(q)$ (see also the estimates of \cite[Apx.~A]{Costeri2026}) and thus if $u$ as above exists we have $\supp(u)\subset J^+(\supp(\sigma))$. To show existence of this boundary value problem, let $u_1\in C^\infty(\man)$ be a function with $\supp(u_1)\subset \{t>a'\}$ $(\partial_\nu+C_\partial)u_1\restriction_{\partial\man}=\sigma$ (constructable in local coordinates using a partition of unity). Then solve $\Box u_2=-\Box  u_1$ with $(\partial_\nu+c_\partial)u_2\restriction_{\partial\man}=0$ such that $\supp(u_2)\subset \{t\geq a'\}$ (using \cite[Thm.~3.6]{Costeri2026}). Then $u=u_1+u_2$ solves the inhomogeneous boundary problem above with the required support properties.

\end{proof}

\section{Notation}
\label{appendix:notation}
{\small
\renewcommand{\arraystretch}{1.2}
\setlength{\LTpre}{8pt}\setlength{\LTpost}{8pt}
\begin{longtable}{@{}>{\raggedright\arraybackslash}p{0.28\linewidth}%
                    >{\raggedright\arraybackslash}p{0.44\linewidth}%
                    >{\raggedright\arraybackslash}p{0.22\linewidth}@{}}
\caption{Main notation used in the paper. The last column gives the place where each object is defined or first introduced.}\label{tab:notation}\\
\toprule
Symbol & Meaning & Defined in\\
\midrule
\endfirsthead
\multicolumn{3}{@{}l}{\textit{Table~\ref{tab:notation}, continued}}\\
\toprule
Symbol & Meaning & Defined in\\
\midrule
\endhead
\midrule
\multicolumn{3}{r@{}}{\textit{continued on next page}}\\
\endfoot
\bottomrule
\endlastfoot
%
\multicolumn{3}{@{}l}{\textbf{Conventions and geometry}}\\
\cmidrule{1-3}
$\approx$ & on-shell equality & \S\ref{sec:sympl-struct}\\
$\man$ & spacetime & \S\ref{sec:diffchar}, \S\ref{sec:action}\\
$\subman$, $i$, $\subman'$ & gluing interface; its embedding; its complement in $\partial\man$ & \S\ref{sec:rel-diffchar}, \S\ref{sec:action}\\
$\man_1\cup_\subman\man_2$, $i_j$ & decomposition of $\man$ along $\subman$; inclusions of the pieces & Thm.~\ref{theo:gluing-fieldconfig}\\
$\codi$; $\codi_\subman$, $\hodge{\subman}$ & codifferential; codifferential and Hodge star on $\subman$ & Eqs.~\eqref{eq:def-action}, \eqref{eq:eom}\\
$\nor{\subman}$ & normal component at $\subman$ (likewise $\nor{\partial\subman}$, $\nor{\Gamma}$) & Eq.~\eqref{eq:def-normal-component}\\
$\Sigma$, $\Gamma$, $\subman_\Sigma$ & Cauchy surface; timelike boundary; corner & \S\ref{sec:sympl-struct}\\
$\submant$, $\chi$ & thickened interface; cutoff function & Def.~\ref{def:thickening}\\
%
\addlinespace[6pt]
\multicolumn{3}{@{}l}{\textbf{(Co)homology and differential forms}}\\
\cmidrule{1-3}
$C_k$, $Z_k$, $H_k$; $C^k$, $H^k$ & singular chains, cycles, homology; cochains, cohomology & \S\ref{sec:diffchar}\\
$H^k_{\textnormal{tor}}$, $H^k_{\textnormal{free}}$ & torsion and torsion-free parts of integral cohomology & \S\ref{sec:diffchar}\\
$\Omega^k_\integ(\man)$; $\Omega^k_c$, $\Omega^k_{c,\integ}$ & forms with integer periods; compactly supported versions & \S\ref{sec:diffchar}\\
$\mathscr{I}$ & de Rham isomorphism & Eqs.~\eqref{eq:derham-homom}, \eqref{eq:derham-homom-rel}\\
$C_k(\man,\subman;\integ)$, $(\interior{c},c^\partial)$ & relative chains; their bulk and boundary components & Eq.~\eqref{eq:def-relative-chains}\\
$H_k(\man,\subman;\integ)$, $H^k(\man,\subman;G)$ & relative homology and cohomology & \S\ref{sec:rel-diffchar}\\
$\Omega^k(\man,\subman)$ & relative differential forms & Eq.~\eqref{eq:def-relative-forms}\\
$\Omega^k_\integ(\man,\subman)$ & relative forms with integer periods & Diag.~\eqref{commutativediag-degreek-relative}\\
$C^\sslash_k$, $H^\sslash_k$, $H^k_\sslash$; $\Omega^k_\sslash$ & parallel relative chains, homology, cohomology; parallel relative forms & Eqs.~\eqref{eq:def-parallel-chains}, \eqref{eq:def-parallel-forms}\\
$H^k_c(\man;G)$, $H^k_c(\man,\subman;G)$ $H^k_{c,\subman}(\man;G)$& compactly supported (relative) cohomology (supported on $\subman$) & Eqs.~\eqref{eq:def-compactly-supp-cohom}, \eqref{eq:def-compactly-supp-cohom-rel}, \eqref{eq:compactly-supp-cohom-rel-excision}\\
%
\addlinespace[6pt]
\multicolumn{3}{@{}l}{\textbf{Differential characters}}\\
\cmidrule{1-3}
$\widehat{H}^k(\man;\integ)$ & Cheeger--Simons differential characters & Def.~\ref{def:diffchar}\\
$\curv$ & curvature & Def.~\ref{def:diffchar}\\
$\kappa$ & flat characters & Eq.~\eqref{eq:exactseq-kappa}\\
$\charcl$ & characteristic class & Eq.~\eqref{eq:def-charclass}\\
$\iota$ & topologically trivial characters & Eq.~\eqref{eq:exactseq-iota}\\
$\widehat{H}^k(\man,\subman;\integ)$ & relative differential characters & Def.~\ref{def:rel-diffchar}, Rmk.~\ref{rmk:phys-role-rel-diffchar}\\
$\cov$ & covariant derivative & Def.~\ref{def:rel-diffchar}\\
$\widehat{H}^k_\sslash(\man,\subman;\integ)$ & parallel relative differential characters & Def.~\ref{def:parallel-rel-diffchar}\\
$\widehat{H}^l_c(\man;\integ)$ & compactly supported differential characters & Def.~\ref{def:compact-diffchar}\\
$\widehat{H}^l_{c,\subman}(\man;\integ)$, $\widehat{H}^l_{c,\subman}(\man;\integ|U)$ & compactly supported differential characters with support meeting $\subman$; with support in $U$ & Def.~\ref{def:compact-diffchar-X}, Eq.~\eqref{eq:def-compactsupp-U}\\
$\breve{i}$, $\breve{p}$ & maps in the exact sequence of relative differential characters & Eq.~\eqref{eq:exactseq-proofgluing}\\
%
\addlinespace[6pt]
\multicolumn{3}{@{}l}{\textbf{Field configurations and dynamics}}\\
\cmidrule{1-3}
$\mathfrak{C}(\man)$, $\mathfrak{C}(\man,\subman)$, $\mathfrak{C}[c](\man)$ & off-shell field configurations; topological sectors & Def.~\ref{def:fieldconfigs}, Eq.~\eqref{eq:def-sectors-fieldconfig}\\
$\mathfrak{C}_{\textnormal{rDEM}}$, $\mathfrak{C}_{sol}$ & configurations with rDEM boundary conditions; on-shell configurations & Def.~\ref{def:fieldconfigs}\\
$A$, $\varphi$ & gauge potential; edge mode & Rmk.~\ref{rmk:edgemodes-trivialisation}\\
$S(h)$, $c_\partial$ & action; edge-mode coupling constant & Eq.~\eqref{eq:def-action}\\
rDEM, PMC, PEC & relative dynamical edge mode, perfectly magnetic and perfectly electric conducting boundary conditions & Eq.~\eqref{eq:eom}, Rmk.~\ref{rmk:PMC-PEC-bcs}\\
$\Theta$, $\Omega$ & presymplectic potential; presymplectic form & Eqs.~\eqref{eq:presymplectic-potential}, \eqref{eq:symplecticform}\\
$Q_\xi$, $Q^{(e)}_h$, $Q^{(m)}_h$ & Noether charge of flat symmetries; relative electric and magnetic charges & Eqs.~\eqref{eq:conserved-charge-symplectic}, \eqref{eq:conserved-charge-poinc-dual}, \eqref{eq:conserved-charge-U(1)U(1)-magnetic}\\
$\mathfrak{C}_{\glue}(\man,\subman)$, $\glue$ & compatible field configurations; gluing map & Thm.~\ref{theo:gluing-fieldconfig}, Eqs.~\eqref{eq:def-gluingconfig}, \eqref{eq:def-gluingmap-obs}\\
$\widetilde{S}_\chi$, $c_\submant$, $j_\chi$ & action, coupling constant and source current for the thickened interface & Eqs.~\eqref{eq:thickened-action}, \eqref{eq:eom-edgemodes-thickened}\\
%
\addlinespace[6pt]
\multicolumn{3}{@{}l}{\textbf{Observables and quantisation}}\\
\cmidrule{1-3}
$\langle\cdot,\cdot\rangle$, $\langle\cdot,\cdot\rangle_\subman$ & Pontryagin pairing; relative Pontryagin pairing & Eqs.~\eqref{eq:pontryagin-pairing-absolute}, \eqref{eq:pontryagin-pairing-relative}\\
$\mathfrak{W}(\man)$, $\mathfrak{W}(\man,\subman)$ & exponentiated local and semi-local observables & Defs.~\ref{def:semilocal-obs}, \ref{def:semilocal-relativeobs}\\
$\mathfrak{A}(\man,\subman)$ & algebra of semi-local observables & Def.~\ref{def:class-alg-A}, Eq.~\eqref{eq:starprod}\\
$\mathfrak{W}_{\glue}(\man,\subman)$ & compatible observables & Thm.~\ref{theo:gluing-observables}\\
$\mathfrak{W}(\man,\subman|U)$, $\mathfrak{W}_{add}$, $\mathfrak{W}_{triv}$ & observables localised in $U$; additive observables; topologically trivial observables & Eqs.~\eqref{eq:def-additive-subalg}, \eqref{eq:def-topologically-triv-obs}\\
$\mathfrak{W}_S(\man,\subman)$ & flat (central) observables & Rmk.~\ref{rmk:superselection-sectors}\\
$G^\pm_\Gamma$, $G_\Gamma$, $j_W$ & retarded/advanced Green operators; Pauli--Jordan operator; current of $W$ & Eqs.~\eqref{eq:def-green-operators}, \eqref{eq:def-pauli-jordan}, \eqref{eq:adv-ret-effects}\\
$\{\cdot,\cdot\}$, $\star$ & Peierls bracket; quantum product & Eqs.~\eqref{eq:peierls-bracket}, \eqref{eq:starprod}\\
$U^{(m)}_{t,a}$, $U^{(e)}_{t,w}$ & magnetic and electric symmetry operators & Rmks.~\ref{rmk:superselection-highersym}, \ref{rmk:flat-sym-operator}\\
$\omega^{(m)}_B$, $\omega^{(e)}_E$ & states of definite relative magnetic and electric flux & Defs.~\ref{def:state-definite-mag}, \ref{def:state-definite-elec}\\
\end{longtable}
}

\printbibliography 
\end{document}